\documentclass[10pt,a4paper]{article}
\usepackage[utf8]{inputenc}
\usepackage[british]{babel}

\usepackage{amsmath}
\usepackage{amsfonts}
\usepackage{amssymb}

\usepackage[left=2cm,right=2cm,top=2cm,bottom=2cm]{geometry}

\usepackage{authblk}
\usepackage{graphicx}

\usepackage[colorlinks=true,citecolor=blue,urlcolor=blue,linkcolor=blue]{hyperref}
\hypersetup{pdftitle={Landscape of Advanced Quantum Field Theory},pdfauthor={Boris Latosh}}

\DeclareMathOperator{\diag}{diag}

\newcommand{\ii}{\mathrm{i}}
\newcommand{\ee}{\mathrm{e}}
\newcommand{\dd}{\mathop{}\!\mathrm{d}}

\newcommand{\Order}[1]{\mathcal{O}\!\left(#1\right)}

\newcommand{\mpl}{M_{\mathrm{P}}}

\newcommand{\bra}[1]{\left\langle #1 \right\rvert}
\newcommand{\ket}[1]{\left\lvert #1 \right\rangle}
\newcommand{\braket}[2]{ \left\langle #1 \middle| #2 \right\rangle}
\newcommand{\mel}[3]{ \left\langle #1 \middle| #2 \middle| #3 \right\rangle }
\newcommand{\vev}[1]{\left\langle #1 \right\rangle}
\newcommand{\comm}[2]{\left[ #1, #2 \right]}

\newcommand{\spket}[1]{\lvert #1\rangle}
\newcommand{\spbra}[1]{\langle #1\rvert}
\newcommand{\sqket}[1]{\lvert #1]}
\newcommand{\sqbra}[1]{[#1\rvert}
\newcommand{\spaa}[2]{\langle #1\,#2\rangle}
\newcommand{\spbb}[2]{[#1\,#2]}

\title{Landscape of Advanced Quantum Field Theory}
\author[1,2]{\href{https://orcid.org/0000-0001-7099-0861}{Boris Latosh} \thanks{ \href{mailto:latosh@theor.jinr.ru}{latosh@theor.jinr.ru} } }
\affil[1]{Bogoliubov Laboratory of Theoretical Physics, JINR, Dubna, 141980, Russia}
\affil[2]{Dubna State University, Universitetskaya str. 19, Dubna 141982, Russia}
\date{22 December 2026}

\begin{document}

\maketitle

\begin{abstract}
  We review how quantum field theory connects the classification of relativistic particles to predictions for their interactions. Poincar\'e symmetry characterises one-particle states independently of the fields chosen to describe them. Colombeau generalised functions provide a setting for multiplying embedded distributions, and perturbative examples show how local subtractions yield renormalised distributions while leaving finite couplings to be fixed. Effective field theory and renormalisation-group flow place renormalisable and non-renormalisable models in a common theory space, where power counting explains why finitely many inputs suffice at a given order in the low-energy expansion. For both massive and massless particles, spinor-helicity variables make the symmetry constraints on scattering explicit, while locality and factorisation relate amplitudes to lower-point interactions. We apply these ideas to gravity, where quantum field theory gives controlled predictions for low-energy graviton scattering. Quadratic gravity and string theory illustrate what further information a predictive ultraviolet description must supply about the physical spectrum and its interactions.
\end{abstract}

\section{Introduction}
\label{sec:introduction}

A physicist entering academia at the birth of quantum field theory (QFT) could have completed an entire career before several principles central to its present interpretation had emerged. Let us take Dirac's 1927 treatment of the emission and absorption of radiation~\cite{Dirac:1927dy} as a starting point. A researcher who began that year at twenty-five could have retired at sixty-five in 1967. The renormalisation of spontaneously broken Yang--Mills theories~(1971)~\cite{tHooft:1971qjg}, Wilson's renormalisation-group account of critical phenomena (1971)~\cite{Wilson:1971bg}, and Weinberg's systematic use of effective Lagrangians (1979)~\cite{Weinberg:1978kz} would still lie ahead. Several of the ideas we now use together to decide what a field theory predicts were developed decades apart, in response to different physical problems.

Researchers in modified gravity routinely draw on these developments. In cosmology, for instance, the effective field theory (EFT) of dark energy organises perturbations in a broad class of modified-gravity models~\cite{Gubitosi:2012hu}. Adding a curvature invariant to a classical gravitational action raises two questions. Does the new term change graviton scattering? Does it introduce a new propagating state?

We review the most advanced methods of QFT and then show why they are relevant for gravity and how one can use them. Around flat spacetime, the particle spectrum and scattering amplitudes give us a way to compare gravitational theories even when their actions are written in different field variables. We show how symmetry and consistency constrain the interactions of these particles, and how renormalisation and effective field theory identify the independent couplings that must be fixed by measurement or matching at a given order in the low-energy expansion.

Section~\ref{sec:states_fields} begins with the role of quantum fields. QFT was developed as a theory of quantised fields, yet the kinematic labels of one-particle states in Minkowski spacetime follow from Poincar\'e symmetry independently of the fields chosen to describe them. Local, perturbatively invertible redefinitions can give different field descriptions of the same on-shell scattering amplitudes~\cite{Kamefuchi:1961sb}. In this sense, \emph{the choice of coordinates on the space of field configurations is redundant}. Fields remain useful for constructing local observables and specifying the interactions that the one-particle classification leaves undetermined.

Section~\ref{sec:singular_products} asks how singular products in perturbation theory give rise to finite predictions. Colombeau generalised functions allow us to multiply embedded distributions~\cite{Colombeau:1984NewGeneralizedFunctions}, complementing renormalisation by extension of distributions~\cite{Brunetti:1999jn}. Below the two-particle threshold, the dimensionally regularised one-loop scalar bubble defines a generalised function despite its $1/\varepsilon$ pole. After a local subtraction the regularised family converges in the sense of distributions to its \emph{associated distribution}. A finite change of subtraction shifts the quartic coupling required to satisfy the same physical normalisation condition.

Section~\ref{sec:theory_space} uses renormalisation-group (RG) flow to place renormalisable and non-renormalisable models in a common EFT framework. With controlled power counting, both admit predictions from finitely many inputs at a specified low-energy accuracy. In a perturbatively renormalisable family, the same finite set of independent parameters suffices as the loop order increases. In a generic EFT, improving the accuracy of the low-energy expansion brings in further independent coefficients. At fixed external momenta, varying the subtraction scale $\mu$ changes the renormalised parameters while preserving the physical prediction. Varying an external momentum probes the energy dependence of the amplitude.

Section~\ref{sec:spinor_helicity} turns to the spinor-helicity formalism~\cite{Arkani-Hamed:2017jhn}. The Lorentz transformations that preserve a momentum form its little group. Spinor-helicity variables make its action on each external particle explicit through a change of spin basis for a massive particle or a phase for a massless particle of definite helicity. We reconstruct two tree amplitudes, retaining a spin index on each massive leg in $e^-e^+\to\mu^-\mu^+$ and assigning a definite helicity to each leg in four-gluon scattering. At leading derivative order in the gluon example, helicity weights constrain the numerator and power counting excludes an independent local contact amplitude. Factorisation then fixes the normalisation in terms of the three-gluon coupling~\cite{Parke:1986gb}.

Section~\ref{sec:gravity} answers the opening questions for a curvature-cubed interaction. In four-dimensional pure Einstein gravity the first on-shell ultraviolet divergence, at two loops, requires a counterterm of this form~\cite{Goroff:1985th}. Varying its finite coefficient at a fixed subtraction prescription changes graviton scattering. Because the interaction begins at cubic order about flat spacetime, the quadratic action still propagates only the two graviton helicities~$\pm2$. At two-derivative order these helicities constrain the three-graviton amplitudes, and factorisation fixes the pole residues in four-graviton scattering. In quadratic gravity we examine what the one-loop RG flow can tell us about the additional spin-two pole of the tree-level propagator~\cite{Stelle:1976gc,Buccio:2024hys}. A bimetric example shows how treating a finite derivative expansion as exact can produce a spurious pole outside its range of validity~\cite{Hassan:2013pca}. In string theory the residues at the massive poles of a tree-level graviton amplitude factorise through states whose spectrum is known independently~\cite{Kawai:1985xq}. The open question is which high-energy states and interactions describe gravity in our Universe.

\section{States, observables, and field descriptions}
\label{sec:states_fields}

What can we say about a relativistic particle before choosing a quantum field to describe it? We work in four-dimensional Minkowski spacetime and assume that both the dynamics and the vacuum are invariant under the proper orthochronous Poincar\'e group $\operatorname{ISO}^+(1,3)$. The operators $\widehat{P}_\mu$ generate spacetime translations, while the antisymmetric operators $\widehat{M}_{\mu\nu}=-\widehat{M}_{\nu\mu}$ generate rotations and boosts. To include half-integer spin, we consider unitary representations of its double cover, $\mathbb{R}^{1,3}\rtimes\operatorname{SL}(2,\mathbb{C})$. For textbook derivations, see Section~2.4 of Weinberg~\cite{Weinberg:1995mt} and Section~2 of Srednicki~\cite{Srednicki:2007qs}. With $\eta_{\mu\nu}=\diag(1,-1,-1,-1)$ and $\hbar=c=1$, the Poincar\'e algebra reads
\begin{align}
  \begin{split}
    \comm{\widehat{P}_\mu}{\widehat{P}_\nu} &= 0 \, , \\
    \comm{\widehat{P}_\mu}{\widehat{M}_{\alpha\beta}} &= -\ii\left(\eta_{\mu\alpha}\widehat{P}_\beta-\eta_{\mu\beta}\widehat{P}_\alpha\right) \, ,\\
    \comm{\widehat{M}_{\mu\nu}}{\widehat{M}_{\alpha\beta}} &= \ii\left(\eta_{\mu\alpha}\widehat{M}_{\nu\beta}-\eta_{\mu\beta}\widehat{M}_{\nu\alpha} +\eta_{\nu\beta}\widehat{M}_{\mu\alpha}-\eta_{\nu\alpha}\widehat{M}_{\mu\beta}\right) \, .
  \end{split}
  \label{eq:poincare_algebra}
\end{align}
The generator signs correspond to the infinitesimal convention\footnote{Signs must be compared together with the metric signature and the definition of the infinitesimal transformation. For example, Srednicki~\cite{Srednicki:2007qs} uses $g_{\mu\nu}=-\eta_{\mu\nu}$ and writes $U=1+\frac{\ii}{2}\omega^{\mathrm{S}}_{\mu\nu}M_{\mathrm{S}}^{\mu\nu}-\ii\varepsilon^{\mathrm{S}}_\mu P_{\mathrm{S}}^\mu+\cdots$. For the same $\Lambda^\mu{}_\nu$ and translation vector, lowering an index gives $\omega^{\mathrm{S}}_{\mu\nu}=-\omega_{\mu\nu}$ and $\varepsilon^{\mathrm{S}}_\mu=-\varepsilon_\mu$. Thus our convention is obtained with $\widehat{P}^\mu=P_{\mathrm{S}}^\mu$ and $\widehat{M}^{\mu\nu}=-M_{\mathrm{S}}^{\mu\nu}$. The physical angular momentum is unchanged, since the corresponding definition of $\widehat{J}^{(3)}_i$ below also changes sign.}
\begin{align}
  \widehat{U}(\Lambda,\varepsilon) &=1+\tfrac{\ii}{2}\omega_{\mu\nu}\widehat{M}^{\mu\nu}+\ii\,\varepsilon_\mu\widehat{P}^\mu+\cdots \, .
  \label{eq:infinitesimal_poincare}
\end{align}
Here $\omega^\mu{}_\nu$ parametrises an infinitesimal Lorentz transformation, $\Lambda^\mu{}_\nu=\delta^\mu_\nu+\omega^\mu{}_\nu+\cdots$. In four dimensions, this algebra has two independent Casimir operators, which commute with all its generators~\cite{Bekaert:2006py}. Within a unitary irreducible representation, they act as multiples of the identity, so their eigenvalues provide invariant labels. Wigner's classification organises the unitary irreducible representations of the covering group and thereby the possible relativistic one-particle sectors~\cite{Wigner:1939cj}. The full state space of a QFT is generally reducible, and the Casimir eigenvalues alone need not completely distinguish its particle representations.

The two Casimir operators of the Poincar\'e group are
\begin{align}
  \widehat{C}_1 &= \widehat{P}_\mu \widehat{P}^\mu \, , &
  \widehat{C}_2 &= \widehat{W}_\mu \widehat{W}^\mu \, ,
  \label{eq:poincare_casimirs}
\end{align}
where $\widehat{W}^\mu$ is the Pauli--Lubanski vector
\begin{align}
  \widehat{W}^\mu &= \frac{1}{2}\,\varepsilon^{\mu\nu\rho\sigma}\widehat{P}_\nu\widehat{M}_{\rho\sigma}\, ,
  & \varepsilon^{0123} &= +1 \, .
  \label{eq:pauli_lubanski}
\end{align}
We consider representations with positive energy and non-negative mass squared, excluding the vacuum sector at zero four-momentum. The first Casimir operator measures mass squared. If it acts on states $\ket{\psi}$ in a representation as
\begin{align}
  \widehat{C}_1 \ket{\psi} &= m^2 \ket{\psi}\,, & m^2 &>0\,,
  \label{eq:mass_casimir}
\end{align}
then the representation describes a particle of mass $m$. A representation with zero eigenvalue describes a massless particle.

For a massive particle, the eigenvalue of the second Casimir operator determines its spin $s$ through
\begin{align}
  \widehat{C}_2 \ket{\psi} &= -m^2 s(s+1)\ket{\psi}\,, & s &=0,\tfrac{1}{2},1,\ldots\,.
  \label{eq:spin_casimir}
\end{align}
Here $s$ is the usual angular-momentum quantum number in the particle's rest frame.

For ordinary massless finite-helicity representations, both Casimir eigenvalues vanish. However, the Pauli--Lubanski vector is proportional to the four-momentum within each irreducible representation:
\begin{align}
  \widehat{C}_1\ket{\psi} &= \widehat{C}_2\ket{\psi}=0\,, &
  \widehat{W}^\mu\ket{\psi} &= h\,\widehat{P}^\mu\ket{\psi}\,.
  \label{eq:massless_helicity}
\end{align}
The proportionality coefficient $h$ is the helicity, the angular-momentum projection along the direction of motion. With the conventions above, $\widehat{W}^0=\widehat{J}^{(3)}_i\widehat{P}^{(3)}_i$, where $\widehat{P}^{(3)}_i=\widehat{P}^i$ are the Cartesian spatial momentum components and
\begin{align}
  \widehat{J}^{(3)}_n &= -\frac12\,\varepsilon^{(3)}_{ijn}\widehat{M}^{ij}\,, &
  \varepsilon^{(3)}_{ijk} &= \varepsilon^{0ijk}\,, & \varepsilon^{(3)}_{123} &= +1\,.
  \label{eq:spatial_angular_momentum}
\end{align}
On quantities marked $(3)$ we write Cartesian spatial indices as subscripts and contract them with the Euclidean metric $\delta_{ij}$. This convention gives
\begin{align}
  \comm{\widehat{J}^{(3)}_i}{\widehat{J}^{(3)}_j} &= \ii\,\varepsilon^{(3)}_{ijk}\widehat{J}^{(3)}_k\,.
\end{align}

A further possibility is a massless \emph{continuous-spin} representation, also called an \emph{infinite-spin} representation. In our conventions it satisfies
\begin{align}
  \widehat{C}_1\ket{\psi} &= 0\,, &
  \widehat{C}_2\ket{\psi} &= -\rho^2\ket{\psi}\,, & \rho &>0\,.
  \label{eq:continuous_spin}
\end{align}
Such a representation contains infinitely many helicities~\cite{Schuster:2013pxj}. Thus, vanishing mass does not by itself imply vanishing $\widehat{C}_2$. In what follows, we consider massive particles of finite spin and massless particles of definite helicity.

These results form part of Wigner's exhaustive classification of one-particle representations. Under the positive-energy restrictions above, consider irreducible unitary representations of the double cover with finitely many polarisation states at fixed momentum\footnote{At fixed momentum, a massive spin-$s$ particle has $2s+1$ spin states. A massless irreducible representation of definite helicity has one polarisation state.}. We assume that the transformations act continuously on each Hilbert-space vector. In the massive case, the representation is fixed by the mass and spin. In the massless case, it is fixed by the helicity. In both cases, uniqueness means uniqueness up to a unitary change of basis. Conversely, each allowed choice defines a corresponding representation~\cite{Wigner:1939cj,Bekaert:2006py}. Several particle species can carry the same spacetime representation and may also have internal quantum numbers. Most importantly, the one-particle Hilbert space, its scalar product, and its transformation under spacetime symmetries can therefore be constructed {\it without introducing quantum fields}.

To establish which of these particles occur in a given theory, we must examine its spectrum. For example, two spinless scattering particles of equal mass $m$ in an $s$-wave have total angular momentum zero. The pair's invariant mass is the square root of its $\widehat{C}_1$ eigenvalue. In the centre-of-mass frame, where the spatial momenta are $\vec{k}$ and $-\vec{k}$, it equals $2\sqrt{\vec{k}^{\,2}+m^2}$. As $|\vec{k}|$ varies, this mass ranges continuously from $2m$ upwards. A single stable particle can have the same total angular momentum $J=0$ as the pair, and all its momentum states have one fixed invariant mass $M$~\cite{Collins:2019ozc}. If $M$ is separated from the rest of the mass spectrum, the two-point function of any field that can create this particle from the vacuum has a simple pole at $p^2=M^2$.

To describe a system of interacting particles in Minkowski spacetime, we begin with its Hilbert space of states and the operators acting on it. Each Poincar\'e transformation is represented by a unitary operator~$\widehat{U}(\Lambda,\varepsilon)$ on this space. The representation on the full state space is generally reducible. Time translations in this representation govern the evolution of the state. With the convention in \eqref{eq:infinitesimal_poincare}, forward evolution through a time interval $t$ is represented by $\widehat{T}(t)=\widehat{U}(1,\varepsilon)$ with $\varepsilon^\mu=(-t,0,0,0)$. In the Schr\"odinger picture the generator of this evolution is the Hamiltonian,
\begin{align}
  \ii\partial_t\ket{\Psi(t)} &= \widehat{H}\ket{\Psi(t)}\,, & \widehat{H} &= \widehat{P}^0\,, \label{eq:qft_schrodinger} \\
  \ket{\Psi(t)} &= \widehat{T}(t)\ket{\Psi(0)}\,, & \widehat{T}(t) &= \ee^{-\ii t\widehat{H}}\,. \nonumber
\end{align}
In \eqref{eq:qft_schrodinger}, $\ii\partial_t$ differentiates the state as a function of time. The operator $\widehat{P}^0$ acts on the state at a given instant. The Schr\"odinger equation equates the two actions and, once the Hamiltonian is specified, determines the evolution from a given initial state.

Conversely, suppose we already know how every Poincar\'e transformation acts on the full Hilbert space. We then know the finite time translations $\widehat{T}(t)$ themselves. Assuming strong continuity, we recover their self-adjoint generator by differentiating the translated state. For any vector $\ket{\psi}$ in its domain,
\begin{align}
  \widehat{H}\ket{\psi} &= \left.\ii\frac{\dd}{\dd t}\bigl(\widehat{T}(t)\ket{\psi}\bigr)\right|_{t=0}\,.
  \label{eq:hamiltonian_from_translations}
\end{align}
A fully specified representation therefore already includes the Hamiltonian. The Poincar\'e algebra constrains how interactions enter this representation. In particular, \eqref{eq:poincare_algebra} gives
\begin{align}
  \comm{\widehat{M}^{0i}}{\widehat{P}^{j}}=\ii\delta^{ij}\widehat{H} \,.
\end{align}
If we change the Hamiltonian while keeping the spatial momentum operators fixed, the boost generators must change with it. The masses and spins of the individual particles still leave open how the Hamiltonian acts on an interacting multiparticle state.

Within a massive one-particle representation, the action of the Hamiltonian is fixed. For a momentum eigenstate with spin projection $\sigma$, its action reads
\begin{align}
  \widehat{H}\ket{p,s,\sigma} &= \sqrt{\vec{p}^{\,2}+m^2}\,\ket{p,s,\sigma}\,.
  \label{eq:one_particle_energy}
\end{align}
We can extend this construction by taking tensor products of the one-particle representations and letting the particles transform independently. We symmetrise or antisymmetrise the states of identical particles according to their statistics. On a free basis state $\ket{\alpha}$ containing $n_\alpha$ particles, the energies add up:
\begin{align}
  \begin{split}
    \widehat{H}_0\ket{\alpha} &= E_\alpha^{(0)}\ket{\alpha}\,, \\
    E_\alpha^{(0)} &= \sum_{r=1}^{n_\alpha}\sqrt{\vec{p}_r^{\,2}+m_r^2}\,.
  \end{split}
  \label{eq:free_multiparticle_energy}
\end{align}
Here we have set the free vacuum energy to zero.

Once the particle species, their one-particle representations and their statistics are specified, we can construct the free multiparticle Hilbert space and its time evolution \emph{without introducing quantum fields}. To describe interactions, we must supply further dynamical information.

Now consider an interacting system in which the free and interacting dynamics act on a common Hilbert space. Using a time-independent orthonormal basis of free multiparticle states, write
\begin{align}
  \widehat{H} &= \widehat{H}_0+\widehat{V}\,, & \ket{\Psi(t)} &= \sum_\alpha c_\alpha(t)\ket{\alpha}\,.
  \label{eq:reference_hamiltonian}
\end{align}
The Schr\"odinger equation then becomes
\begin{align}
  \ii\dot{c}_\alpha(t) &= E_\alpha^{(0)}c_\alpha(t)+\sum_\beta V_{\alpha\beta}c_\beta(t)\,, &   V_{\alpha\beta} &= \mel{\alpha}{\widehat{V}}{\beta}\,.
  \label{eq:interaction_matrix_evolution}
\end{align}
Sums over continuous basis labels denote integrals. The free energies in \eqref{eq:free_multiparticle_energy} follow from the one-particle data. At fixed total spatial momentum, the interaction matrix elements $V_{\alpha\beta}$ can connect states with different individual particle momenta and, where allowed, different particle numbers. In non-relativistic mechanics, the potential supplies the corresponding matrix elements.

The states $\ket{\alpha}$ are eigenstates of the reference Hamiltonian $\widehat{H}_0$. A finite spatial box and an ultraviolet regulator can permit the common-space description in \eqref{eq:reference_hamiltonian}. The box breaks continuous boost symmetry. Once the regulators are removed, the interacting Hamiltonian and boosts must together satisfy \eqref{eq:poincare_algebra}, which restricts the admissible $V_{\alpha\beta}$. Under the usual assumptions of relativistic local QFT, Haag's theorem obstructs the unitary identification of a genuinely interacting field with a free field at a fixed time in this limit~\cite{Haag:1955ev,Collins:2019ozc}.

Scattering uses asymptotic states of the interacting theory. Widely separated particle wave packets specify an in-state in the distant past or an out-state in the distant future. Where such states exist, the particles propagate asymptotically with their physical masses~\cite{Collins:2019ozc}. The operator $\widehat{T}(t)$ evolves a state through a finite time interval. The scattering operator $\widehat{S}$ compares the incoming and outgoing descriptions after accounting for free asymptotic propagation~\cite{Bogolyubov:1959bfo,Collins:2019ozc}. Its matrix elements are
\begin{align}
  S_{fi} &= \braket{f,\mathrm{out}}{i,\mathrm{in}} = \mel{f}{\widehat{S}}{i}\,,
  \label{eq:scattering_matrix}
\end{align}
where $\ket{i}$ and $\ket{f}$ on the right belong to the reference space of asymptotic particle states. For momentum eigenstates, we define the connected invariant amplitude by
\begin{align}
  S_{fi}^{\mathrm{conn}} &= \ii(2\pi)^4\delta^{(4)}(P_f-P_i)\,\mathcal{M}_{fi}\,,
  \label{eq:invariant_amplitude}
\end{align}
where $P_i$ and $P_f$ are the total incoming and outgoing four-momenta.

Consider a real scalar with quartic interaction density $\mathcal{L}_{\mathrm{int}}=-\lambda\phi^4/4!$. We can vary its dimensionless coupling $\lambda$ while imposing the same physical one-particle mass $m$. The connected four-scalar tree amplitude is $\mathcal{M}=-\lambda$. The free theory at $\lambda=0$ and an interacting theory at $\lambda>0$ therefore give different scattering predictions for the same one-particle representation. Even after the one-particle mass and spin are fixed, \emph{Poincar\'e symmetry leaves the quartic coupling $\lambda$ undetermined}. Section~\ref{sec:spinor_helicity} examines the further restrictions on interactions imposed by locality, unitarity, and suitable analyticity assumptions.

To predict how a local probe responds, we must also specify which observable it measures. Algebraic QFT expresses this requirement by assigning an algebra of observables $\mathcal{A}(\mathcal{O})$ to each spacetime region~$\mathcal{O}$, together with states and compatibility conditions such as covariance and commutativity of observables in spacelike-separated regions~\cite{Fewster:2019ixc}. Particular field variables need not be fundamental in this formulation. The local observable structure supplies information beyond the particle classification.

For a class of massive theories in $1+1$ dimensions, Lechner constructs local observable algebras from the particle mass and a prescribed two-particle scattering function satisfying suitable analyticity conditions~\cite{Lechner:2006kb}. Multiparticle scattering in these models factorises into two-particle processes, so the scattering function supplies the interaction data missing from the one-particle description.

A description based on scattering presupposes that suitable asymptotic states exist. Whether they span the physical Hilbert space is the separate question of asymptotic completeness. An unstable resonance cannot serve as an ordinary stable external particle. On a general curved background the usual Minkowski in- and out-state construction may also be unavailable~\cite{Collins:2019ozc,Birrell:1982ix}.

Even a stable charge in QED requires care because it carries a long-range electric field. By Gauss' law, the electric flux through a distant closed surface measures the charge it encloses. Buchholz showed that, when measurements of the asymptotic field have limiting expectation values and bounded fluctuations, a state carrying a non-zero charge detectable in this way cannot be an eigenstate of the mass-squared operator $\widehat C_1$~\cite{Buchholz:1986uj}. Such a charged excitation is called an \emph{infraparticle}. Kulish and Faddeev incorporate the accompanying soft photons into their construction of charged asymptotic states~\cite{Kulish:1970ut}.

The main role of quantum fields is to provide a systematic way to construct local observables and encode interactions. A field can be useful in a calculation even when it is \emph{neither directly observable nor fundamental}. Once we choose a field description, we need to establish its relation to particle states and scattering amplitudes.

Choose a real scalar field $\widehat{\Phi}(x)$ with non-zero overlap with a stable spin-zero particle of mass $m$. With relativistic state normalisation and a suitable choice of phase, we write
\begin{align}
  \braket{p'}{p} &= 2E_{\vec{p}}(2\pi)^3\delta^{(3)}(\vec{p}'-\vec{p})\,,  & E_{\vec{p}} &= \sqrt{\vec{p}^{\,2}+m^2}\,,
  \label{eq:particle_normalisation}\\
  \mel{0}{\widehat{\Phi}(0)}{p} &= \sqrt{Z_\Phi}\,, & Z_\Phi &>0\,. \notag
\end{align}
Subtract any vacuum expectation value from $\widehat{\Phi}$. For a scalar field and a scalar particle, Lorentz covariance makes the vacuum-to-one-particle matrix element independent of the momentum along the positive-energy mass shell. Translation covariance then determines its spacetime dependence:
\begin{align}
  \mel{0}{\widehat{\Phi}(x)}{p} &= \sqrt{Z_\Phi}\,\ee^{-\ii p\cdot x}\,, & p^2 &= m^2\,, & p^0 &>0\,.
  \label{eq:interpolating_translation}
\end{align}
The overlap at the origin is $\sqrt{Z_\Phi}$. Its squared modulus $Z_\Phi$ is the one-particle spectral weight, whose value the transformation law leaves undetermined.

To isolate the contribution of the chosen scalar particle, let $\widehat{\Pi}_1$ project onto its one-particle sector. The state normalisation in \eqref{eq:particle_normalisation} gives
\begin{align}
  \widehat{\Pi}_1 &= \int\frac{\dd^3k}{(2\pi)^3\,2E_{\vec{k}}}\,\ket{k}\bra{k}\,,
  & k^0 &= E_{\vec{k}}=\sqrt{\vec{k}^{\,2}+m^2}\,.
\end{align}
Since $\widehat{\Phi}$ is Hermitian, taking the complex conjugate of \eqref{eq:interpolating_translation} gives $\mel{k}{\widehat{\Phi}(x)}{0}=\sqrt{Z_\Phi}\,\ee^{\ii k\cdot x}$. We can therefore write explicitly the one-particle component created by the field at the spacetime origin and at a general point~$x$,
\begin{align}
  \begin{split}
    \widehat{\Pi}_1\widehat{\Phi}(0)\ket{0} &= \sqrt{Z_\Phi}\int\frac{\dd^3k}{(2\pi)^3\,2E_{\vec{k}}}\,\ket{k}\,, \\
    \widehat{\Pi}_1\widehat{\Phi}(x)\ket{0} &= \sqrt{Z_\Phi}\int\frac{\dd^3k}{(2\pi)^3\,2E_{\vec{k}}}\, \ee^{\ii k\cdot x}\ket{k}\,.
  \end{split}
\end{align}
A field inserted at a point thus creates a one-particle component spread over the entire positive-energy mass shell. To select a particular three-momentum $\vec{p}$, we take the spatial Fourier transform of this component at~$t=0$. We choose the sign so that $\vec{p}$ is the momentum of the resulting ket,
\begin{align}
  \widehat{\Pi}_1\widehat{\Phi}(\vec{p})\ket{0} &\equiv \int\dd^3x\,\ee^{\ii\vec{p}\cdot\vec{x}}\, \widehat{\Pi}_1\widehat{\Phi}(0,\vec{x})\ket{0} = \frac{\sqrt{Z_\Phi}}{2E_{\vec{p}}}\,\ket{p}\,, & p^0 &= E_{\vec{p}}\,. 
\end{align}
Indeed, at $t=0$ the phase in the projected ket is $\ee^{-\ii\vec{k}\cdot\vec{x}}$, so the spatial integral gives $(2\pi)^3\delta^{(3)}(\vec{p}-\vec{k})$. Reversing the Fourier sign selects the state with three-momentum $-\vec{p}$. These expressions are understood in the sense of distributions. Smearing the projected field with a smooth test function of compact support gives a normalisable one-particle wave packet.

To obtain the one-particle contribution to the two-point function, we take the scalar product of the projected states at $x$ and at the origin. Taking the adjoint of the projected ket at~$x$ conjugates its phase. Using~\mbox{$\widehat{\Pi}_1^\dagger=\widehat{\Pi}_1=\widehat{\Pi}_1^2$}, we find
\begin{align}
  W_{\Phi,1}(x) &\equiv \mel{0}{\widehat{\Phi}(x)\widehat{\Pi}_1\widehat{\Phi}(0)}{0}
  = Z_\Phi\int\frac{\dd^3k}{(2\pi)^3\,2E_{\vec{k}}}\,\ee^{-\ii k\cdot x}\,.
  \label{eq:one_particle_correlator}
\end{align}
The spacetime dependence follows from the scalar transformation law, the Lorentz-invariant integration measure and the one-particle dispersion relation. The choice of interpolating field enters through the spectral weight $Z_\Phi$. This reasoning applies equally to an interacting field and gives the one-particle term in the K\"all\'en--Lehmann spectral representation~\cite{Kallen:1952zz,Lehmann:1954xi,Collins:2019ozc}.

Time ordering combines $W_{\Phi,1}(x)$ for $x^0>0$ with $W_{\Phi,1}(-x)$ for $x^0<0$. Fourier transformation produces the denominator $p^2-m^2+\ii 0$. The boundary prescription follows from vacuum time ordering and the positive-energy spectrum. Lorentz covariance alone would not distinguish this prescription from those associated with other Green functions. If the one-particle mass shell is isolated, the other intermediate states contribute a term regular near $p^2=m^2$. The full time-ordered two-point function then takes the form
\begin{align}
  G_\Phi(p) &= \int \dd^4x\,\ee^{\ii p\cdot x}\vev{T\widehat{\Phi}(x)\widehat{\Phi}(0)} = \frac{\ii Z_\Phi}{p^2-m^2+\ii 0}+G_{\Phi,\mathrm{reg}}(p)\,,
  \label{eq:interpolating_pole}
\end{align}
where $G_{\Phi,\mathrm{reg}}$ collects these other contributions and may contain further poles and multiparticle thresholds elsewhere. The isolated pole comes from discrete spectral weight $Z_\Phi$ at mass squared $m^2$. Multiparticle states that couple to $\widehat{\Phi}$ contribute continuous spectral weight above their thresholds. Once the stable particle and its mass are specified, symmetry fixes the momentum dependence of its contribution to this time-ordered function up to the spectral weight $Z_\Phi$. The value of $Z_\Phi$ and the rest of the spectral weight depend on the field and the dynamics. The appearance of a free-particle denominator therefore does not imply that the field, or the theory, is free.

This universal pole structure allows scattering amplitudes to be extracted from different interpolating fields. Under the assumptions of scattering theory, the Lehmann--Symanzik--Zimmermann (LSZ) reduction formula isolates the external particle poles in time-ordered correlation functions and compensates for their field-dependent overlaps by including a factor $Z_\Phi^{-1/2}$ for each scalar external leg~\cite{Lehmann:1954rq,Collins:2019ozc}.

A field operator must therefore be distinguished from a particle state. Acting on the vacuum with a smeared interacting field generally produces multiparticle components as well as a one-particle component. Conversely, different operators can have non-zero overlap with the same particle. Even a rescaling $\widehat{\Phi}\to c\,\widehat{\Phi}$, with $c>0$, changes $Z_\Phi$ to $c^2Z_\Phi$, while the LSZ normalisation compensates for this change in scattering amplitudes. Field correlation functions retain information about the chosen operators, and their numerical values need not be invariant under a change of interpolating fields.

The interaction specified by the matrix elements $V_{\alpha\beta}$ in \eqref{eq:interaction_matrix_evolution} can also be encoded in a field action. For the scalar models considered here, the Hamiltonian $\widehat{H}=\widehat{H}_0+\widehat{V}$ admits a local canonical description in terms of a field $\phi$, its conjugate momentum $\pi$, and a Hamiltonian density $\mathcal{H}(\phi,\pi,\nabla\phi)$. We can solve $\partial_t\phi=\partial\mathcal{H}/\partial\pi$ for $\pi$ and obtain the field action by a Legendre transform,
\begin{align}
  \mathcal{L}(\phi,\partial_\mu\phi) &= \pi\,\partial_t\phi-\mathcal{H}(\phi,\pi,\nabla\phi)\,, & S[\phi] &= \int\dd^4x\,\mathcal{L}(\phi,\partial_\mu\phi)\,.
\end{align}
The functional integral with weight $\ee^{\ii S[\phi]}$ and the measure inherited from the Hamiltonian formulation then gives the time-ordered correlation functions. To extract a scattering amplitude, we must still identify the external particles. For $n$ external scalar particles interpolated by $\widehat{\Phi}$, the coefficient of the simultaneous one-particle poles in the connected $n$-point function contains one overlap $\sqrt{Z_\Phi}$ per leg. LSZ reduction multiplies this coefficient by $Z_\Phi^{-n/2}$, cancelling the $n$ overlap factors~\cite{Lehmann:1954rq,Collins:2019ozc}. The price of describing scattering through an action is that we must choose field variables and specify interaction vertices even when the momenta entering them lie off shell. These vertices can depend on the choice of field variables even when the resulting on-shell amplitudes agree~\cite{Kamefuchi:1961sb,Criado:2018sdb}.

Choosing a different interpolating operator leaves the action in place. What if we change the field variable in the action itself? The quartic coupling $\lambda$ above changes the scattering amplitude at fixed mass. To see whether every quartic vertex has that significance, start with a free real scalar in four spacetime dimensions,
\begin{align}
  \mathcal{L}_0 [\phi] &= \frac12\partial_\mu\phi\,\partial^\mu\phi-\frac12m^2\phi^2\,,
  \label{eq:free_scalar_lagrangian}
\end{align}
and make the local change of variables
\begin{align}
  \phi &= \chi+\frac{a}{\Lambda^2}\chi^3\,.
  \label{eq:scalar_field_redefinition}
\end{align}
Here $a$ is dimensionless, and $\Lambda$ is a fixed mass scale introduced to balance dimensions. It does not represent a new physical threshold in this free theory. The transformation is invertible perturbatively about $a=0$ and has unit linear part about the vacuum. Working to first order in $a$ at fixed $\Lambda$, substitution gives
\begin{align}
  \mathcal{L}[\chi] &= \frac12\partial_\mu\chi\,\partial^\mu\chi-\frac12m^2\chi^2
  +\frac{3a}{\Lambda^2}\chi^2\partial_\mu\chi\,\partial^\mu\chi
  -\frac{am^2}{\Lambda^2}\chi^4+\Order{a^2}\,.
  \label{eq:redefined_scalar_lagrangian}
\end{align}
The redefinition preserves the quadratic action and hence the tree-level propagator and its pole residue. At first order in $a$ it generates two quartic vertices whose contributions must be added.

To extract the connected $2\to2$ amplitude, take all four vertex momenta $k_1,\ldots,k_4$ as incoming, reversing the outgoing physical momenta. Momentum conservation holds at the vertex. For scattering we also impose the external mass-shell conditions, giving
\begin{align}
  \sum_{r=1}^{4}k_r &= 0\,, & k_r^2 &= m^2\,.
  \label{eq:scalar_vertex_kinematics}
\end{align}
With Fourier modes $\ee^{-\ii k\cdot x}$, two differentiated fields supply a factor $-k_r\cdot k_s$. Each unordered pair of differentiated external legs occurs $2!\,2!=4$ times, accounting for permutations of the two differentiated and two undifferentiated fields. The quartic term proportional to $m^2$ gives $4!$ identical contractions. Let $\ii\mathcal V_\chi^{(a)}$ denote the amputated four-point vertex at first order in $a$, with the momentum-conserving delta distribution removed. The derivative and mass terms give
\begin{align}
  \ii\mathcal V_{\mathrm{der}}^{(a)} &= -\frac{12\ii a}{\Lambda^2}\sum_{1\leq r<s\leq4}k_r\cdot k_s\,,
  \label{eq:derivative_contact_amplitude}\\
  \ii\mathcal V_{\mathrm{mass}}^{(a)} &= -\frac{24\ii a m^2}{\Lambda^2}\,.
  \label{eq:mass_contact_amplitude}
\end{align}
There are no cubic vertices and hence no exchange diagrams at this order. Momentum conservation gives
\begin{align}
  \sum_{1\leq r<s\leq4}k_r\cdot k_s &= -\frac12\sum_{r=1}^{4}k_r^2\,,
  \label{eq:vertex_momentum_identity}
\end{align}
so the general vertex and its on-shell value are
\begin{align}
  \begin{split}
    \ii\mathcal V_\chi^{(a)}(k_1,\ldots,k_4) &= \ii\mathcal V_{\mathrm{der}}^{(a)}+\ii\mathcal V_{\mathrm{mass}}^{(a)} = \frac{6\ii a}{\Lambda^2}\sum_{r=1}^4(k_r^2-m^2)\,, \\
    \ii\mathcal{M}_{2\to2}^{(a)} &= \left.\ii\mathcal V_\chi^{(a)}\right|_{k_r^2=m^2} = \frac{24\ii a m^2}{\Lambda^2}-\frac{24\ii a m^2}{\Lambda^2}=0\,.
    \label{eq:field_redefinition_cancellation}
  \end{split}
\end{align}
The off-shell vertex depends on $a$. Its two contributions cancel when the external legs represent particles of mass $m$, as required for scattering in the original free theory.

The cancellation also has a direct explanation at the level of the action. The induced terms satisfy
\begin{align}
  3\chi^2\partial_\mu\chi\,\partial^\mu\chi-m^2\chi^4
    &= \partial_\mu(\chi^3\partial^\mu\chi)-\chi^3(\Box+m^2)\chi\,.
  \label{eq:field_redefinition_eom}
\end{align}
Up to a total derivative, the first-order change is proportional to the free equation of motion. This observation explains the first-order cancellation, but it does not justify omitting terms induced at higher orders when calculating to those orders.

The equivalence theorem extends this result to the on-shell scattering matrix. Local, perturbatively invertible field redefinitions preserve it when the external states are properly identified and all induced terms are retained consistently~\cite{Kamefuchi:1961sb,Criado:2018sdb}. Beyond tree level the change of variables also enters through the functional measure, $\mathcal{D}\phi=\mathcal{J}[\chi]\mathcal{D}\chi$. In the four-dimensional cubic example \eqref{eq:scalar_field_redefinition}, $\phi(x)$ depends only on $\chi(x)$, so the ordinary Jacobian at each spacetime point is $1+3a\chi^2(x)/\Lambda^2$.

For several real fields, write a change of variables without derivatives as $\phi^A(x)=f^A(\chi(x))$. Its Jacobian at $x$ is the matrix $M^A{}_B(x)=\partial f^A/\partial\chi^B$. The functional Jacobian is formally the product of the determinants $\det M(x)$ over all spacetime points. Taking its logarithm turns this product into a trace. In $D=4-2\varepsilon$ dimensions we obtain
\begin{align}
  \begin{split}
    \frac{\delta\phi^A(x)}{\delta\chi^B(y)} &= M^A{}_B(x)\,\delta^{(D)}(x-y)\,, \\
    \ln\mathcal{J}[\chi] &= \int\dd^Dx\,\ln\det M(x)\int\frac{\dd^Dk}{(2\pi)^D}\,1\,.
  \end{split}
\end{align}
The momentum integral is what the formal symbol $\delta^{(D)}(0)$ denotes in this trace. In the cubic example the scale $\Lambda$ enters only through $M(x)$. The momentum integral itself has no scale and vanishes in dimensional regularisation, giving $\mathcal{J}=1$.

Now consider a redefinition $\phi^A=\chi^A+aF^A(\chi,\partial\chi,\ldots)$ with finitely many derivatives at each order in $a$. A derivative of $\chi^B$ in $F^A$ gives a derivative of the variation $\delta\chi^B$. Writing the linearised change as $\delta\phi=(1+aK)\delta\chi$, we have
\begin{align}
  \begin{split}
    (K\,\delta\chi)^A  &= \frac{\partial F^A}{\partial\chi^B}\,\delta\chi^B  +\frac{\partial F^A}{\partial(\partial_\mu\chi^B)}\,\partial_\mu\delta\chi^B+\cdots\,, \\
    \ln\mathcal{J}[\chi] &= \operatorname{Tr}\ln(1+aK) = a\operatorname{Tr}K-\frac{a^2}{2}\operatorname{Tr}(K^2)+\cdots\,.
  \end{split}
\end{align}
Each power of $K$ is again a differential operator. A derivative acting on one of its coefficients gives another local coefficient, while a derivative acting on a Fourier mode supplies a power of the loop momentum. For example, two derivative insertions with momentum $p$ transferred between them can give
\begin{align}
  \int\frac{\dd^Dk}{(2\pi)^D}\,k_\mu(k+p)_\nu &= \int\frac{\dd^Dk}{(2\pi)^D}\,k_\mu k_\nu +p_\nu\int\frac{\dd^Dk}{(2\pi)^D}\,k_\mu = 0\,.
\end{align}
The external momentum $p_\nu$ appears as a prefactor only in the second term. Both loop integrals are scaleless and vanish in dimensional regularisation. Expanding in $a$ before integrating reduces every trace to a sum of such integrals. Hence $\mathcal{J}=1$ order by order in this prescription~\cite{Criado:2018sdb}.

This simplification concerns the measure. All vertices generated by the change of variables in the action must still be included. A momentum cutoff supplies a scale to the integral of unity, so a cutoff calculation must account for the regulated measure. As Tyutin emphasises, different choices of independent finite counterterms can yield physically inequivalent theories~\cite{Tyutin:2000ht}. Comparing field descriptions therefore requires matching the same physical normalisation conditions.

What must we hold fixed when comparing a local measurement in the two descriptions? Suppose a prescribed smooth source $J(x)$, supported in the measurement region $\mathcal{O}$, couples through $J(x)\phi(x)$. Under \eqref{eq:scalar_field_redefinition}, the same probe couples through $J(x)[\chi(x)+a\chi^3(x)/\Lambda^2]$. Differentiating the generating functional with respect to $J(x)$ inserts the same local observable expressed in the two sets of field coordinates. Keeping only $J(x)\chi(x)$ would couple the probe to a different operator~\cite{Criado:2018sdb}.

The change of variables from $\phi$ to $\chi$ preserves both the scalar particle pole and the on-shell scattering amplitudes. We now change the kinetic operator itself. A single scalar variable can then carry several propagating modes, even at the free level. Consider the fourth-order scalar Lagrangian~\cite{Pais:1950za,Gibbons:2019lmj}
\begin{align}
  \mathcal{L}_4 &= -\frac12\phi(\Box+m^2)\left[1+\frac{\Box+m^2}{M^2}\right]\phi\,,
  \label{eq:four_derivative_scalar}
\end{align}
where $\Box=\partial_\mu\partial^\mu$, $m^2>0$, and $M^2>0$. With the Fourier convention $\ee^{-\ii p\cdot x}$, the quadratic kinetic operator is
\begin{align}
  K_4(p^2) &= (p^2-m^2)\left[1-\frac{p^2-m^2}{M^2}\right]\,.
  \label{eq:four_derivative_kernel}
\end{align}
We choose the positive-energy Feynman prescription for both modes, putting $+\ii 0$ in each mass denominator. With this choice the propagator has the partial-fraction decomposition
\begin{align}
  D_4(p) &= \frac{\ii}{p^2-m^2+\ii 0}-\frac{\ii}{p^2-m^2-M^2+\ii 0}\,.
  \label{eq:four_derivative_propagator}
\end{align}
The two poles correspond to scalar modes of masses $m_1=m$ and $m_2=\sqrt{m^2+M^2}$. This is a field-theoretic version of the non-degenerate Pais--Uhlenbeck system. Up to an overall normalisation, it is the factorised fourth-order scalar model with masses $m_1$ and $m_2$ studied in Section~3 of Gibbons, Pope, and Solodukhin~\cite{Gibbons:2019lmj}, expressed here with the opposite metric signature.

At the level of the Poincar\'e algebra, both modes have the familiar massive scalar labels:
\begin{align}
  \widehat{C}_1\ket{p,a} &= m_a^2\ket{p,a}\,, &
  \widehat{C}_2\ket{p,a} &= 0\,, & a&=1,2\,.
  \label{eq:four_derivative_casimirs}
\end{align}
The second mode has the mass and spin labels of an ordinary scalar. The two pole coefficients in \eqref{eq:four_derivative_propagator}, however, have opposite signs. For a Hermitian scalar operator on a positive-definite Hilbert space with a positive-energy spectrum, an isolated particle contributes non-negative spectral weight, equal to the squared modulus of the overlap in \eqref{eq:interpolating_translation} at $x=0$. The negative weight of the second pole violates this positivity condition. We call this propagating scalar mode with the wrong kinetic sign a \emph{ghost}. In the positive-energy quantisation used in \eqref{eq:four_derivative_propagator}, its one-particle states have negative norm. If we retain a positive inner product, exciting this mode lowers the energy without bound~\cite{Gibbons:2019lmj}. In the positive-norm quantisation the free Pais--Uhlenbeck Hamiltonian can still generate unitary time evolution despite the absence of a ground state~\cite{Smilga:2008pr}.

This example separates the algebraic labels from the conditions required for a physical particle interpretation. Casimir eigenvalues determine neither the sign of the scalar product nor the choice of positive-energy sector. Wigner's classification assumes a unitary representation on a positive-definite Hilbert space, together with the spectral restrictions imposed above. A negative-norm ghost violates that assumption and cannot be added as another physical particle sector merely because its mass and spin have admissible values.

The interpretation of the extra pole also depends on whether \eqref{eq:four_derivative_scalar} is an exact theory or a finite approximation. If this Lagrangian defines the exact free theory, the negative-residue pole is a genuine feature of its spectrum in the conventional quantisation. If it approximates a more general kinetic operator, inverting the truncated expression exactly can introduce poles outside the range in which the approximation is controlled. Such poles may be artefacts of the derivative expansion~\cite{Platania:2020knd}.

To exhibit this possibility, consider a scalar kinetic operator containing infinitely many derivatives,
\begin{align}
  K_\infty(p^2) &= (p^2-m^2)\ee^{-z}\,, & z&=\frac{p^2-m^2}{M^2}\,.
  \label{eq:infinite_derivative_kernel}
\end{align}
In position space, the corresponding formal quadratic Lagrangian is $\mathcal{L}_\infty=-\frac12\phi(\Box+m^2)\ee^{(\Box+m^2)/M^2}\phi$. The derivative expansion of its kinetic operator reads
\begin{align}
  K_\infty(p^2) &= (p^2-m^2)\left[1-z+\frac{z^2}{2}+\Order{z^3}\right]\,.
  \label{eq:infinite_derivative_expansion}
\end{align}
Keeping only $1-z$ gives precisely \eqref{eq:four_derivative_kernel}. The untruncated inverse, however, has the formal momentum-space form
\begin{align}
  D_\infty(p) &= \frac{\ii\ee^{z}}{p^2-m^2+\ii 0}\,.
  \label{eq:infinite_derivative_propagator}
\end{align}
The exponential never vanishes, so the kinetic operator has only the original zero at $p^2=m^2$, and its inverse has one simple pole with the same residue as the Klein--Gordon propagator. Exponentials of entire functions provide a class of such zero-free factors~\cite{Buoninfante:2018mre}. Being entire alone would not suffice, since an entire function may have zeros. Thus, infinitely many derivatives need not introduce additional particle poles.

The additional pole of \eqref{eq:four_derivative_propagator} occurs at $z=1$. There the truncated factor $1-z$ vanishes, while the exact factor $\ee^{-z}$ equals $\ee^{-1}$. The truncation in \eqref{eq:infinite_derivative_expansion} is controlled for $|z|\ll1$. Expanding the inverse consistently in that regime gives
\begin{align}
  D_4(p) &= \frac{\ii}{p^2-m^2+\ii 0}+\frac{\ii}{M^2}+\Order{\frac{p^2-m^2}{M^4}}\,.
  \label{eq:derivative_expansion_propagator}
\end{align}
Only the original particle pole occurs at the displayed order. The regular terms do not describe additional asymptotic particles. The ghost pole obtained by treating the polynomial approximation as exact is absent from the chosen exponential model. This construction demonstrates a possible truncation artefact, but the first few coefficients do not uniquely determine the full kinetic operator or establish that every higher-derivative ghost disappears upon completion.

The single-pole statement concerns the quadratic operator about the chosen vacuum. A definition of the nonlocal theory also requires a domain for its infinite-order operators and a prescription for its Green functions. In particular, the inverse kinetic operator $D_\infty$ must not automatically be identified with the ordinary time-ordered operator correlator used in \eqref{eq:interpolating_pole}. Time derivatives of arbitrarily high order can modify the relation between the inverse kinetic operator and the time-ordered two-point function~\cite{Buoninfante:2018mre}. The free poles alone do not determine the analytic structure after quantum corrections or establish locality and unitarity of the interacting theory. Earlier nonlocal scalar constructions were developed by Efimov~\cite{Efimov:1967pjn}. Alebastrov and Efimov subsequently established perturbative S-matrix unitarity for a specified class of nonlocal scalar interactions with entire form factors~\cite{Alebastrov:1972dxn}. Their result relies on the interaction and regularisation prescriptions, and is not a general consequence of a zero-free kinetic factor. Within these limits, the examples show why particle content must be inferred from the full kinetic and spectral structure, rather than from the number of field variables or the derivative order of a truncated action.

All these distinctions become essential in gravity. Linearised Einstein gravity about Minkowski spacetime has two physical graviton helicities, $\pm2$. Gauge-related metric perturbations describe the same physical configuration. Consistency strongly constrains the leading graviton interactions, although the particle labels do not determine a complete gravitational theory~\cite{Weinberg:1964ew}. Ogievetsky and Polubarinov derived the nonlinear Einstein equations within a local massless tensor-field formulation by imposing compatibility with constraints excluding spin-one components and assuming minimal interactions~\cite{Ogievetsky:1965zcd}. Higher-curvature terms can change the spectrum encoded by the same metric variable, making it necessary to distinguish genuine additional modes from poles introduced by a truncated derivative expansion~\cite{Platania:2020knd}. Suitable infinite-derivative kinetic operators can instead retain the original graviton pole around this background~\cite{Biswas:2013kla}. Local, perturbatively invertible changes of metric variables can also reorganise the action while preserving on-shell scattering under the equivalence theorem's assumptions.

Gravity brings a further complication because the metric itself determines spacetime geometry. The definition of local observables and the availability of asymptotic particle states therefore require particular care. Diffeomorphism-invariant observables, for example, generally require more than evaluating a field at a fixed coordinate point~\cite{Donnelly:2015hta}. In Section~\ref{sec:gravity} we use graviton scattering in asymptotically flat spacetime to examine which features of the spectrum and interactions survive changes of field variables.

String theory has a special place in this discussion. In its perturbative formulation about suitable backgrounds, it supplies both a spectrum containing the graviton and an infinite tower of massive states, and amplitudes describing their interactions. The spectrum can therefore be compared with the information retained in an effective field description~\cite{Sen:2024nfd}.

Establishing positivity of the inner product on physical string states requires a further argument. Covariant string quantisation initially introduces a state space containing negative-norm excitations associated with timelike oscillators. This auxiliary space is larger than the physical state space. The worldsheet constraints and their gauge equivalences must also be imposed. In Becchi--Rouet--Stora--Tyutin (BRST) quantisation, developed originally for gauge theories~\cite{Becchi:1974xu,Becchi:1974md,Becchi:1975nq,Tyutin:1975qk}, these are encoded by a charge $\widehat{Q}_{\mathrm{B}}$ satisfying
\begin{align}
  \widehat{Q}_{\mathrm{B}}^2 &= 0\,, &
  \widehat{Q}_{\mathrm{B}}\ket{\psi} &= 0\,, &
  \ket{\psi} &\sim \ket{\psi}+\widehat{Q}_{\mathrm{B}}\ket{\chi}\,.
  \label{eq:string_brst_conditions}
\end{align}
The physical states are represented by the cohomology
\begin{align}
  \mathcal{H}_{\mathrm{phys}} &\simeq
  \frac{\ker\widehat{Q}_{\mathrm{B}}}{\operatorname{im}\widehat{Q}_{\mathrm{B}}}\,.
  \label{eq:string_physical_cohomology}
\end{align}
Here the kernel and image are taken in the appropriate BRST complex at the required ghost number, with the additional sector restrictions, including closed-string level matching, understood. Nilpotency ensures that an exact state $\widehat{Q}_{\mathrm{B}}\ket{\chi}$ is also closed, so the quotient is well defined~\cite{Kato:1982im}.

Nilpotency alone does not establish positivity. The no-ghost theorem states that no negative-norm state survives in the physical quotient. Under its hypotheses the induced scalar product is positive definite~\cite{Goddard:1972iy,Brower:1972wj}. For the standard critical strings in flat spacetime, physical states at non-zero momentum can be represented by transverse oscillator excitations. Extensions to other backgrounds require their own hypotheses~\cite{Kato:1982im,Asano:2003jn}. The ghost variables in the BRST construction implement the gauge constraints. To decide which excitations can propagate as physical particles, one must examine the spectrum and the scalar product on the quotient. The theorem also distinguishes positivity from stability, since the bosonic string has a positive-norm tachyon with negative mass squared. It does not provide a way to discard the second scalar mode in \eqref{eq:four_derivative_propagator}, whose exact free theory has no corresponding gauge equivalence removing that mode.

String theory also makes the distinction between fields and particles more explicit. The worldsheet formulation constructs states and amplitudes without first assigning a separate spacetime field to every particle species, although it still employs worldsheet fields. An off-shell description is supplied by string field theory. Schematically, a string field in $D$-dimensional flat spacetime can be expanded as
\begin{align}
  \ket{\Psi_{\mathrm{str}}} &=
  \sum_I\int\frac{\dd^D p}{(2\pi)^D}\,\Phi_I(p)\ket{I;p}\,.
  \label{eq:string_field_components}
\end{align}
The label $I$ runs over an appropriate oscillator and ghost basis, and the coefficients $\Phi_I(p)$ are spacetime component fields. A single string field thus contains infinitely many components, including physical, gauge, and auxiliary ones. The particle spectrum follows from the linearised equations and gauge equivalences, rather than from counting these coefficients~\cite{Sen:2024nfd}. Fradkin and Tseytlin's covariant construction of effective spacetime actions from quantised strings provides another route from string dynamics to field descriptions~\cite{Fradkin:1984pq}.

Conversely, massive string fields can be integrated out to obtain an effective action for the light fields. Their effects are then encoded in the effective interactions, which reproduce light-state amplitudes when treated consistently~\cite{Sen:2016qap}. Below the massive thresholds, a derivative expansion organises these interactions. Removing massive fields from the list of explicit variables does not remove their physical effects or show that their states were redundant.

This gives two complementary criteria for identifying a genuine massive excitation. It must belong to the physical constrained spectrum, and, whenever it couples to the chosen external states, it must participate in the factorisation of their amplitudes. At tree level, a four-point amplitude near such an exchanged state has the form
\begin{align}
  \mathcal{M}(s,t) &= \frac{R_n(t)}{s-M_n^2}
  +\mathcal{M}_{\mathrm{reg}}(s,t)\,,
  \label{eq:string_amplitude_pole}
\end{align}
where $s$ is the squared centre-of-mass energy, $t$ is the momentum-transfer invariant, and $\mathcal{M}_{\mathrm{reg}}$ is regular at the pole. The residue $R_n$ factorises into products of lower-point amplitudes, summed over physical intermediate states of mass $M_n$~\cite{Sen:2024nfd}. The no-ghost theorem ensures that this sum uses positive-norm states. It does not require every polarisation-dependent residue to be a positive scalar. These are poles of a physical scattering amplitude, not necessarily poles visible in a chosen metric two-point function.

For a concrete example, consider the first massive level of the type-II closed string in ten-dimensional Minkowski spacetime. Its mass squared is $M_1^2=4/\alpha'$, where $\alpha'$ has dimensions of length squared and fixes the string tension $1/(2\pi\alpha')$. For generic external polarisations, the tree-level four-graviton amplitude has a pole at~$s=M_1^2$. Its residue factorises through the physical states at that level that couple to two gravitons~\cite{Kawai:1985xq,Broedel:2009nsh}. This comparison is made at tree level since many massive string states become unstable at non-zero coupling~\cite{Sen:2016gqt}. In Section~\ref{sec:gravity} we use the full amplitude \eqref{eq:gravity_string_factor} to derive the sequence of massive poles and its low-energy curvature corrections.

A finite derivative expansion can conceal a genuine massive state or produce a spurious pole when its truncated kinetic operator is inverted exactly. In the string example the independently known spectrum and the factorisation of the full amplitude establish the particle interpretation. If only a truncated action is available, a pole beyond its range of validity remains inconclusive, even when its location moves as further terms are included.

Poincar\'e symmetry fixes the kinematics of a specified one-particle sector. A theory must also specify which sectors occur, how the particles interact, and which operators couple to local probes. At fixed one-particle mass, varying the quartic coupling $\lambda$ changes the scattering amplitude. In the free scalar example, varying the field-redefinition parameter $a$ changes the individual vertices, whose contributions at first order in $a$ cancel on shell. A fixed local probe also gives the same response once we express its coupling in the new variables.

The quartic interaction also exposes the next difficulty. In the one-loop four-point function, two internal lines joining vertices at $x$ and $y$ give a contribution proportional to the square of the free Feynman propagator between them. To obtain a scattering prediction, we must specify how to extend this distribution to coincident vertices, $x=y$.

\section{Singular products and renormalisation}
\label{sec:singular_products}

The problem of infinities is almost as old as quantum field theory itself. In 1930, Oppenheimer found that the interaction of a bound electron with the quantised electromagnetic field gave a divergent correction to its energy~\cite{Oppenheimer:1930zz}. In modern perturbation theory, we encounter such ultraviolet divergences in loop integrals. Consider the one-loop scalar bubble in four dimensions. For a scalar of mass $m>0$ and spacelike external momentum, the integral is infrared finite. At large Euclidean loop momentum of magnitude $q$, however, each of the two propagators falls as $1/q^2$. Together with the radial measure $q^3\dd q$, their product gives a logarithmically divergent integral of the form $\int^\infty\dd q/q$. Having constructed the loop integral from the propagators and vertices, we would ordinarily now choose a prescription for regularising it.

We can also introduce the regulator one step earlier, when we specify the propagators and vertices themselves. A smooth momentum cutoff on each internal line amounts in position space to smearing its propagator over a short distance. The two lines of the bubble join the same vertices $x$ and $y$, so we can now square the smoothed propagator even at $x=y$, and the loop integral is finite at fixed cutoff. If we give each leg of a local vertex its own coordinate, we can likewise smear the delta functions that bring the legs to the same point. For the bubble, one coordinate per vertex already enforces this condition. The Colombeau algebra gives this procedure a precise mathematical form. The whole family of smooth products, indexed by the regulator $\varepsilon>0$, represents a single generalised function~\cite{Colombeau:1984NewGeneralizedFunctions,Colombeau:2008cb}. For the bubble to approach an ordinary distribution as $\varepsilon\to0$, we still need a local subtraction~\cite{Brunetti:1999jn}. With the same subtraction at zero momentum, we recover the same spacelike amplitude as in dimensional regularisation.

We begin with scalar distributions on $\mathbb{R}^d$, where $d$ counts the coordinate variables. A kernel depending on several spacetime points is a distribution in all of their coordinates together. The spaces used to test such a kernel are defined independently of the metric signature, so the same definitions apply in Minkowski spacetime~$\mathbb{R}^{1,d-1}$~\cite{Schwartz:1997TheorieDesDistributions,Bogolyubov:1975ps}.

The space $\mathcal{D}=C_c^\infty(\mathbb{R}^d)$ contains the smooth functions with compact support. The support is the closure of the region where a function is non-zero. Such a test function probes a bounded region, for example a neighbourhood of the coinciding vertices. We shall use these probes to decide whether a regularised product approaches a distribution. A sequence converges in $\mathcal{D}$ when all its members and its limit have support in one compact set and the functions and every derivative converge uniformly there.

The space $\mathcal{E}=C^\infty(\mathbb{R}^d)$ contains all smooth functions. Convergence of the functions and every derivative is required on each compact set, uniformly there, with no condition at infinity. Its continuous dual will give us the compactly supported distributions. These are the first distributions we shall embed in the algebra by smoothing them.

The Schwartz space $\mathcal{S}$ contains smooth functions that, together with every derivative, decrease at infinity faster than any inverse power of the coordinate distance. For a fixed length $\ell>0$, a familiar example is the Gaussian
\begin{align}
  g_\ell(x) &= \ee^{-|x|_{\mathrm E}^2/\ell^2},
  \label{eq:schwartz_gaussian}
\end{align}
where $|x|_{\mathrm E}$ denotes an auxiliary Euclidean norm in the coordinate space. Every derivative is a polynomial in the coordinates times the same Gaussian, so $g_\ell\in\mathcal{S}$. Since it is non-zero everywhere, its support is the whole space and $g_\ell\notin\mathcal{D}$.

Convergence in $\mathcal{S}$ also controls this decrease: multiplying the difference from the limiting function, or any derivative of that difference, by any polynomial in the coordinates must still give a function that tends uniformly to zero over the whole space. The Fourier transform maps $\mathcal{S}$ onto itself. We shall use this property to turn a smooth momentum cutoff into a position-space smoothing kernel. These definitions give
\begin{align}
  \mathcal{D} &\subset \mathcal{S} \subset \mathcal{E}.
  \label{eq:test_function_spaces}
\end{align}
The invariant interval in Minkowski spacetime vanishes along null directions. The auxiliary norm controls decay in those directions as well, and Lorentz transformations preserve $\mathcal{S}$ and its notion of convergence.

A distribution is a continuous linear rule that assigns a number to each test function. We denote the action of a distribution $T$ on a test function $\varphi$ by $\langle T,\varphi\rangle$. Continuity means that convergent test functions give convergent values of $\langle T,\varphi\rangle$, with convergence understood in the chosen function space. The corresponding spaces of continuous linear functionals are called continuous dual spaces and are denoted by a prime. In particular, $\mathcal{D}'$ is the space of distributions acting on compactly supported test functions. For complex-valued functions, our pairing is linear in $\varphi$ and does not include complex conjugation.

Ordinary functions enter this framework through integration. If $f$ is locally integrable, meaning that its absolute value has a finite integral on every compact region, it defines a distribution $T_f$ by
\begin{align}
  \langle T_f,\varphi\rangle &= \int \dd^d x\,f(x)\varphi(x).
  \label{eq:regular_distribution}
\end{align}
The compact support of $\varphi$ makes this expression insensitive to the behaviour of $f$ at infinity. Distributions also include objects that cannot be represented by locally integrable functions. The Dirac delta is the standard example, defined by $\langle\delta,\varphi\rangle=\varphi(0)$.

The dual space $\mathcal{S}'$ consists of tempered distributions. They act continuously on all Schwartz functions, including those without compact support. This imposes a restriction on their behaviour at infinity, while still allowing singular objects such as the delta distribution. The Fourier transform extends to $\mathcal{S}'$, which is why tempered distributions are natural objects in momentum-space QFT.

The dual space $\mathcal{E}'$ consists precisely of compactly supported distributions. This may initially seem surprising because $\mathcal{E}$ itself contains functions without any support restriction. However, continuity on $\mathcal{E}$ requires the functional to be controlled by finitely many derivatives in some fixed compact region. A test function supported outside that region must therefore give zero. Conversely, a compactly supported distribution can act on any smooth function by first multiplying it by a smooth cutoff equal to one near the distribution's support. Its action is independent of how the cutoff is chosen away from that support.

The inclusions between the dual spaces run in the reverse direction to \eqref{eq:test_function_spaces}:
\begin{align}
  \mathcal{E}' &\subset \mathcal{S}' \subset \mathcal{D}'.
  \label{eq:distribution_spaces}
\end{align}
Requiring a distribution to act continuously on a larger class of functions restricts the allowed distributions. The delta distribution belongs to $\mathcal{E}'$. A plane wave with real momentum $p\in\mathbb{R}^d$ defines a tempered distribution by
\begin{align}
  \langle T_p,\varphi\rangle
  &= \int\dd^d x\,\ee^{-\ii p\cdot x}\varphi(x), &
  \varphi &\in\mathcal{S}.
  \label{eq:plane_wave_distribution}
\end{align}
The exponential has unit modulus, and the rapid decrease of $\varphi$ makes the integral absolutely convergent and defines a continuous functional on $\mathcal{S}$. The plane wave never vanishes, so its distributional support is the whole space. Thus $T_p\in\mathcal{S}'$ but $T_p\notin\mathcal{E}'$.

In one dimension, $f(x)=\ee^{x^2/\ell^2}$, with a fixed length $\ell>0$, is smooth and locally integrable but grows too rapidly to define a tempered distribution. It nevertheless defines an element of $\mathcal{D}'$, because it is paired with compactly supported test functions. These examples distinguish compact support, controlled growth at infinity, and the general distributional setting needed to specify the embedding.

We shall need only a brief reminder of the familiar distributional operations. Integration by parts defines differentiation through $\langle\partial_\mu T,\varphi\rangle=-\langle T,\partial_\mu\varphi\rangle$, while multiplication by a smooth function is defined by \linebreak$\langle fT,\varphi\rangle=\langle T,f\varphi\rangle$. These operations do not supply a product of two arbitrary distributions, which is precisely where the enlarged algebra is needed.

The \emph{Schwartz impossibility theorem} states that no enlarged space can simultaneously satisfy all the following requirements~\cite{Schwartz:1997TheorieDesDistributions,Steinbauer:2006qi}:
\begin{itemize}
  \item It is an associative, commutative algebra.
  \item All distributions embed into it linearly and injectively.
  \item The constant function $1$ is mapped to the multiplicative unit.
  \item Linear differentiation extends distributional differentiation and satisfies the Leibniz rule.
  \item The product of any two embedded continuous functions equals the image of their ordinary pointwise product.
\end{itemize}
The Colombeau construction changes the last requirement. It preserves the ordinary product exactly for smooth functions, while products of embedded continuous functions recover their ordinary products only through a weaker limiting relation. We shall define this relation, called \emph{association}, after constructing the algebra~\cite{Nigsch:2019tgl}.

We now construct this enlarged differential algebra. Begin with the space $\mathcal{E}_{\mathrm M}$ of moderate families of smooth functions $u_\varepsilon(x)$ on $\mathbb{R}^d$, with $0<\varepsilon\leq1$. These include regularisations of distributions such as the Dirac delta. Moderateness requires the functions and each of their derivatives to grow no faster than some inverse power of~$\varepsilon$ as $\varepsilon\to0^+$, uniformly on each compact region. Let $\Omega$ denote such a region and $D_x$ any finite-order coordinate derivative, including the identity when no derivative is taken. In mathematical notation, the definition reads
\begin{align}
  \mathcal{E}_{\mathrm M}
  &= \left\{(u_\varepsilon)\,\middle|\,
    \begin{aligned}
      &\text{for every }\Omega\text{ and }D_x\text{, there is an integer }N\geq0\text{ such that}\\
      &\sup_{x\in\Omega}|D_xu_\varepsilon(x)|=\Order{\varepsilon^{-N}}
    \end{aligned}
  \right\}.
  \label{eq:colombeau_moderate}
\end{align}
The exponent and the implicit bound may depend on $\Omega$ and $D_x$, but not on $\varepsilon$. The parameter labels the regularisation and is not differentiated. The following one-dimensional examples, with $x$ measured in fixed reference units, illustrate the distinction.
\begin{center}
  \renewcommand{\arraystretch}{1.25}
  \begin{tabular}{@{}llp{0.60\linewidth}@{}}
    \hline
    Family $u_\varepsilon(x)$ & Moderate? & Reason \\
    \hline
    $\varepsilon^{-2}$ & Yes & Its growth is a fixed inverse power of $\varepsilon$. \\
    $\log\varepsilon$ & Yes & Logarithmic growth is bounded by an inverse power of $\varepsilon$. \\
    $\sin(x/\varepsilon)$ & Yes & A derivative of order $r$ is bounded by $\varepsilon^{-r}$. \\
    $\ee^{1/\varepsilon}$ & No & It grows faster than every inverse power of $\varepsilon$. \\
    $\sin(x\ee^{1/\varepsilon})$ & No & Its first derivative at $x=0$ equals $\ee^{1/\varepsilon}$. \\
    \hline
  \end{tabular}
\end{center}
The last two examples show why control of both the functions and their derivatives is essential. A bounded family can fail to be moderate if its oscillations become too rapid.

Within $\mathcal{E}_{\mathrm M}$, we identify the negligible families $\mathcal{N}$, whose functions and derivatives approach zero faster than every positive power of $\varepsilon$, uniformly on compact regions. In mathematical notation,
\begin{align}
  \mathcal{N}
  &= \left\{(u_\varepsilon)\in\mathcal{E}_{\mathrm M}\,\middle|\,
  \begin{aligned}
    &\text{for every }\Omega\text{, }D_x\text{ and positive integer }q,\\
    &\sup_{x\in\Omega}|D_xu_\varepsilon(x)|=\Order{\varepsilon^q}
  \end{aligned}
  \right\}.
  \label{eq:colombeau_negligible}
\end{align}
The bound and the range of sufficiently small $\varepsilon$ may depend on $q$, $\Omega$ and $D_x$. Among the moderate families below, the first two are negligible~\cite{Colombeau:1984NewGeneralizedFunctions,Nigsch:2019tgl}.
\begin{center}
  \renewcommand{\arraystretch}{1.25}
  \begin{tabular}{@{}llp{0.60\linewidth}@{}}
    \hline
    Family $u_\varepsilon(x)$ & Negligible? & Reason \\
    \hline
    $\ee^{-1/\varepsilon}$ & Yes & Exponential decay is faster than every positive power of $\varepsilon$. \\
    $\ee^{-1/\varepsilon}\sin(x/\varepsilon)$ & Yes & Every coordinate derivative introduces only a finite inverse power. \\
    $\varepsilon$ & No & It tends to zero, but is not bounded by a constant times $\varepsilon^2$. \\
    $\sin(x/\varepsilon)$ & No & Its supremum on any fixed interval of non-zero length does not tend to zero. \\
    \hline
  \end{tabular}
\end{center}
Negligibility is therefore substantially stronger than ordinary convergence to zero. In particular, the small positive powers of a regulator that are usually dropped in a limiting calculation need not be negligible in this sense.

Products of moderate families remain moderate because their growth exponents add, and the Leibniz rule gives the corresponding bounds for derivatives. Multiplying a negligible family by a moderate one leaves it negligible: its decay can absorb any fixed inverse power of $\varepsilon$. Differentiation also preserves both classes. Consequently, $\mathcal{N}$ is a differential ideal in $\mathcal{E}_{\mathrm M}$, and the quotient
\begin{align}
  \mathcal{G} &= \mathcal{E}_{\mathrm M}/\mathcal{N}
  \label{eq:special_colombeau_algebra}
\end{align}
is the special Colombeau algebra. We write $[u_\varepsilon]$ for an equivalence class. Addition, multiplication, and differentiation are performed on representatives, for example $[u_\varepsilon][v_\varepsilon]=[u_\varepsilon v_\varepsilon]$ and $\partial_\mu[u_\varepsilon]=[\partial_\mu u_\varepsilon]$. Changing either representative by a negligible family changes the result only by a negligible family, so these operations are well defined. An ordinary smooth function $f$ has the canonical image $[f]$, represented by the family independent~of~$\varepsilon$. This map is injective and preserves the ordinary product and derivatives.

The price of this generalisation is that not every algebra element can be traced back to an ordinary function or even to a distribution. We express the relation to distributional limits through \emph{association}, denoted by $\approx$. Two elements $U=[u_\varepsilon]$ and $V=[v_\varepsilon]$ are associated if
\begin{align}
  U\approx V
  &\Longleftrightarrow
  \lim_{\varepsilon\to0^+}\int\dd^d x\,
  \bigl(u_\varepsilon(x)-v_\varepsilon(x)\bigr)\varphi(x)=0
  \label{eq:colombeau_mutual_association}
\end{align}
for every smooth compactly supported test function $\varphi$. Likewise, $U$ is associated with a distribution $T$ if
\begin{align}
  U\approx T
  &\Longleftrightarrow
  \lim_{\varepsilon\to0^+}\int\dd^d x\,u_\varepsilon(x)\varphi(x)
  =\langle T,\varphi\rangle
  \label{eq:colombeau_association}
\end{align}
for every such $\varphi$. Negligible changes of representative do not affect these limits, and the associated distribution, when it exists, is unique. The terms \emph{associated distribution} and \emph{distributional shadow} mean the same thing. Two elements can be associated with each other without either having an associated distribution, since only their difference must tend to zero. Association provides a way to recover familiar physical quantities in many applications, but membership of $\mathcal{G}$ alone does not specify a physical observable, especially when no associated distribution exists~\cite{Steinbauer:2006qi,Nigsch:2019tgl}.

Association is preserved by differentiation and multiplication by a fixed smooth function~\cite{Steinbauer:2006qi,Nigsch:2019tgl}. To see what happens when two generalised functions are multiplied, take the oscillatory family from the tables above. In one dimension, with $x$ measured in fixed reference units,
\begin{align}
  [\sin(x/\varepsilon)] &\approx0, &
  [\sin^2(x/\varepsilon)] &\approx\frac12.
  \label{eq:colombeau_oscillatory_association}
\end{align}
Integration against a test function suppresses the rapidly oscillating sine and cosine terms, while the identity $\sin^2 z=(1-\cos2z)/2$ leaves the constant contribution. Squaring the associated distribution would give zero. To obtain the distribution associated with a nonlinear expression, we must first form the product of representatives and then test its limit.

The quotient $\mathcal{G}=\mathcal{E}_{\mathrm M}/\mathcal{N}$ supplies the differential algebra. It remains to specify an embedding of distributions that has the properties described above. We first use convolution regularisation for a compactly supported distribution $T\in\mathcal{E}'$, with the prescription
\begin{align}
  T_\varepsilon &= T*\rho_\varepsilon, &
  \rho_\varepsilon(x) &= \varepsilon^{-d}\rho(x/\varepsilon).
  \label{eq:colombeau_convolution_regularisation}
\end{align}
Here $\rho$ is the smoothing kernel, whose properties must be chosen so that the embedding is compatible with the canonical image of smooth functions. Choose a real, even Schwartz function $\rho$ satisfying
\begin{align}
  \int \dd^d x\,P(x)\rho(x) &= P(0)
  \label{eq:colombeau_kernel_moments}
\end{align}
for every polynomial $P$. Taking $P=1$ normalises its integral to one, while monomials of positive degree show that every higher moment vanishes. Such kernels exist and necessarily change sign. The momentum-space construction in \eqref{eq:colombeau_cutoff_kernel} will provide such a kernel as the inverse Fourier transform of a smooth cutoff. At the same time, the Gaussian in \eqref{eq:schwartz_gaussian} has non-zero second moments and therefore cannot serve as $\rho$ under these conditions.

For a compactly supported distribution $T$, convolution with this kernel gives
\begin{align}
  \iota_\rho(T) &= [T*\rho_\varepsilon], &
  (T*\rho_\varepsilon)(x) &= \langle T(y),\rho_\varepsilon(x-y)\rangle.
  \label{eq:colombeau_distribution_embedding}
\end{align}
The compact support of $T$ makes its action on the smooth kernel well defined. Differentiating the kernel shows that the resulting function is smooth. Continuity of $T$ bounds its action by finitely many derivatives of that kernel, which gives moderateness. Convolution is linear and commutes with differentiation, and $T*\rho_\varepsilon$ tends to $T$ distributionally. This last property makes the embedding injective: if its image were negligible, its distributional limit would be zero, so $T$ itself would have to vanish.

An arbitrary distribution in $\mathcal{D}'$ need not admit a global convolution with a Schwartz kernel. We therefore localise it with a smooth cutoff that equals one on a neighbourhood of the region under consideration, apply~\eqref{eq:colombeau_distribution_embedding}, and combine the local constructions. Different cutoffs that agree near that region change the result there only by a negligible family, because the rapidly decreasing tail of $\rho_\varepsilon$ suppresses contributions from outside the neighbourhood. This gives an embedding of all distributions, with the same linearity and differentiation properties~\cite{Delcroix:2005Embeddings}.

The higher-moment condition ensures compatibility with the canonical image of smooth functions. For a compactly supported smooth $f$, expand $f(x-\varepsilon y)$ to any desired order in the convolution integral. Condition~\eqref{eq:colombeau_kernel_moments} removes every non-constant Taylor term. The remainder is bounded by an arbitrarily high power of $\varepsilon$ on each compact region, and the same reasoning applies after differentiation. Hence $f*\rho_\varepsilon-f$ is negligible. Localisation extends this result to all smooth functions, giving $\iota_\rho(T_f)=[f]$. For continuous functions the corresponding products still tend distributionally to their ordinary products, but the difference need not be negligible. This is exactly the distinction required by the Schwartz theorem.

\begin{figure}[htbp]
  \centering
  \includegraphics[width=\linewidth]{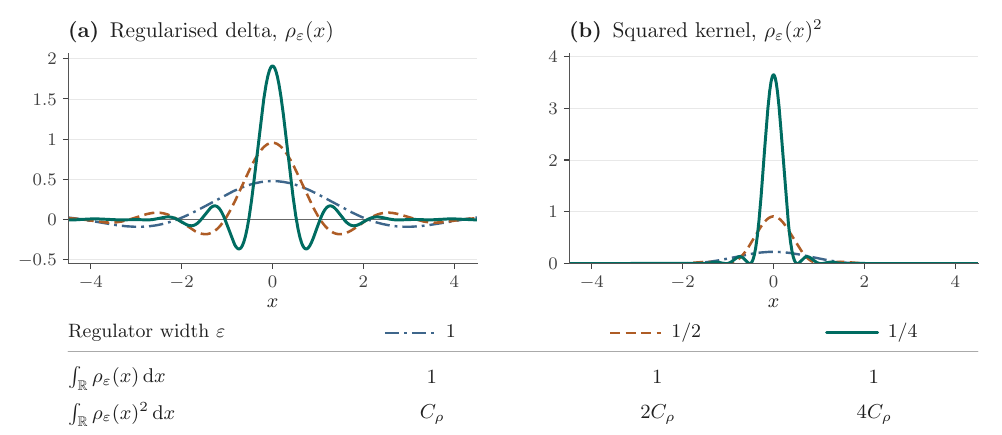}
  \caption{The regularised delta $\rho_\varepsilon$ (a) and its square (b) in fixed reference units. The table gives their integrals over the full real line. Halving $\varepsilon$ preserves the unit signed area in (a) and doubles the area in (b), whose value at $\varepsilon=1$ is $C_\rho$. The kernel is the inverse Fourier transform \eqref{eq:colombeau_cutoff_kernel} of the smooth cutoff \eqref{eq:colombeau_plot_cutoff} and satisfies the moment conditions \eqref{eq:colombeau_kernel_moments}.}
  \label{fig:colombeau_delta_square}
\end{figure}

For the delta distribution, convolution gives $\delta*\rho_\varepsilon=\rho_\varepsilon$, so its embedding is
\begin{align}
  \iota_\rho(\delta) &= [\delta*\rho_\varepsilon]=[\rho_\varepsilon].
  \label{eq:colombeau_delta_embedding}
\end{align}
A coordinate derivative of order $r$ is bounded by a constant times $\varepsilon^{-d-r}$, so this family is moderate. Its action on a test function is
\begin{align}
  \int \dd^d x\,\rho_\varepsilon(x)\varphi(x)
  &= \int \dd^d y\,\rho(y)\varphi(\varepsilon y)
  \longrightarrow \varphi(0).
  \label{eq:colombeau_delta_limit}
\end{align}
The limit follows from the unit integral and rapid decrease of $\rho$. In the notation of \eqref{eq:colombeau_association}, this states explicitly that
\begin{align}
  [\rho_\varepsilon] &\approx\delta.
  \label{eq:colombeau_delta_association}
\end{align}
Its square $[\rho_\varepsilon^2]$ is also well defined in $\mathcal{G}$, but it has no associated distribution. Figure~\ref{fig:colombeau_delta_square} illustrates the difference in one dimension. The signed area under the regularised delta stays equal to one. Squaring makes both the positive and negative lobes contribute positively to the area, giving
\begin{align}
  \int\dd x\,\rho_\varepsilon(x) &= 1, &
  \int\dd x\,\rho_\varepsilon(x)^2 &= \frac{C_\rho}{\varepsilon}, &
  C_\rho &= \int\dd y\,\rho(y)^2>0.
  \label{eq:colombeau_delta_square_integral}
\end{align}

To test the growing area in Figure~\ref{fig:colombeau_delta_square} against a local probe, expand $\varphi(\varepsilon y)$ about the origin. With the same real, even kernel and the constant $C_\rho$ from \eqref{eq:colombeau_delta_square_integral}, we obtain
\begin{align}
  \int\dd x\,\rho_\varepsilon(x)^2\varphi(x)
  &= \frac{1}{\varepsilon}\int\dd y\,\rho(y)^2\varphi(\varepsilon y)
  = \frac{C_\rho}{\varepsilon}\varphi(0)+\Order{\varepsilon}.
  \label{eq:colombeau_delta_square_expansion}
\end{align}
Evenness removes the term proportional to $\varphi'(0)$, and rapid decrease controls the remainder. For a test function with $\varphi(0)\neq0$, the leading term diverges, so $[\rho_\varepsilon^2]$ has no associated distribution. The divergent term samples only~$\varphi(0)$, and its coefficient depends on the embedding kernel. Since the moment conditions imply $\int\dd x\,\rho_\varepsilon(x)\varphi(x)=\varphi(0)+\Order{\varepsilon^q}$ for every positive integer $q$, the subtraction
\begin{align}
  R_{\varepsilon,c}(x)
  &= \rho_\varepsilon(x)^2-\frac{C_\rho}{\varepsilon}\rho_\varepsilon(x)
  +c\,\rho_\varepsilon(x), &
  [R_{\varepsilon,c}] &\approx c\,\delta
  \label{eq:colombeau_delta_square_subtraction}
\end{align}
has the associated distribution $c\,\delta$ for every finite constant $c$.

The counterterm in \eqref{eq:colombeau_delta_square_subtraction} is local in a precise sense. At fixed $\varepsilon$ the smooth kernel has tails. On every compact set away from the origin, $\rho_\varepsilon$ and its derivatives decay faster than any power of $\varepsilon$, even after multiplication by~$1/\varepsilon$. The class of the embedded delta is therefore supported at the origin. Changing $\rho$ changes the coefficient~$C_\rho$ required to cancel the divergent term. Once the same finite $c$ is chosen, each prescription gives the same associated distribution $c\,\delta$. Even at $c=0$, the subtracted class can be non-zero in $\mathcal{G}$.

The choice of smoothing kernel therefore matters for nonlinear operations in the special algebra~\cite{Delcroix:2005Embeddings,Nigsch:2019tgl}. Equation~\eqref{eq:colombeau_delta_square_subtraction} shows how a local term can compensate for that choice in one singular product. For a QFT amplitude we must establish the corresponding compensation for the propagators, vertices and loop integrals in the graph.

This construction has a direct interpretation as a smooth momentum cutoff. Choose a real, even smooth function $\chi(p)$ that equals one for $|p|_{\mathrm E}\leq1$ and vanishes for $|p|_{\mathrm E}\geq2$, with a smooth transition between these regions. Its inverse Fourier transform, with the convention used above, is
\begin{align}
  \rho(x) &= \int\frac{\dd^d p}{(2\pi)^d}\,\ee^{-\ii p\cdot x}\chi(p).
  \label{eq:colombeau_cutoff_kernel}
\end{align}
It is a real, even Schwartz function. Its integral is $\chi(0)=1$, and its higher moments vanish because all derivatives of $\chi$ at zero vanish. This supplies kernels satisfying \eqref{eq:colombeau_kernel_moments}. Writing $\widetilde{T}$ for the Fourier transform of a tempered distribution, and $\Lambda=1/\varepsilon$ in fixed reference units, gives
\begin{align}
  \widetilde{T*\rho_\varepsilon}(p)
  &= \chi(\varepsilon p)\widetilde{T}(p)
  = \chi(p/\Lambda)\widetilde{T}(p).
  \label{eq:colombeau_momentum_cutoff}
\end{align}
Thus a smooth cutoff of all momentum components realises the convolution embedding directly on $\mathcal{S}'$. The cutoff profile uses the auxiliary positive-definite momentum norm and need not preserve Lorentz invariance at finite $\Lambda$. Its smoothness is also significant: multiplying an arbitrary momentum-space distribution by a sharp step-function cutoff is not generally defined, even though sharp cutoffs can be used in many individual loop integrals.

For reproducibility, the one-dimensional cutoff used in Figure~\ref{fig:colombeau_delta_square} is
\begin{align}
  \chi(p) &= \frac{b(2-|p|)}{b(2-|p|)+b(|p|-1)}, &
  b(t) &=
  \begin{cases}
    \ee^{-1/t}, & t>0,\\
    0, & t\leq0.
  \end{cases}
  \label{eq:colombeau_plot_cutoff}
\end{align}
The function $b$ and all its derivatives vanish at zero from the right, which makes the joins at $|p|=1$ and $|p|=2$ smooth. Since $\chi$ is constant near $p=0$, the absolute value causes no loss of smoothness there either. Its inverse Fourier transform therefore satisfies the required moment conditions and changes sign, as visible in the figure.

A plane wave provides a useful comparison without a singular position-space limit. For fixed real momentum~$p$, the same convolution prescription gives
\begin{align}
  f(x) &= \ee^{-\ii p\cdot x}, &
  f_\varepsilon(x) &= (f*\rho_\varepsilon)(x)
  =\chi(\varepsilon p)\ee^{-\ii p\cdot x}, &
  f_\varepsilon(x)^2 &= \chi(\varepsilon p)^2\ee^{-2\ii p\cdot x}.
  \label{eq:colombeau_plane_wave_regularisation}
\end{align}
For sufficiently small $\varepsilon$, the factor $\chi(\varepsilon p)$ is exactly one. The regularised wave and its square then coincide with the ordinary smooth functions $f$ and $f^2$. The contrast with the delta is therefore a consequence of the singular limit, rather than of squaring a regularised representative by itself.

To pass from products of propagators to loop amplitudes, we must also define integration. We first work in a fixed integer spacetime dimension $d$. A graph with $L$ loops has $L$ independent loop momenta, each with~$d$ components, so the integral has $dL$ scalar integration variables. We collect these components into a single variable $q\in\mathbb{R}^n$, where $n=dL$. For example, a two-loop graph in four dimensions has eight integration variables, and $\dd^4q_1\,\dd^4q_2$ can be written as $\dd^8q$. This is only a shorthand for the integration variables, not an additional physical momentum. Let $p$ denote the external momenta and $F_\varepsilon(q,p)$ a smooth regularised integrand, including the conventional normalisation factors. The proposed amplitude is the class of the ordinary integrals at fixed $\varepsilon$,
\begin{align}
  I_\varepsilon(p) &= \int \dd^n q\,F_\varepsilon(q,p), &
  I &= [I_\varepsilon].
  \label{eq:colombeau_loop_integral}
\end{align}
We must establish that this family is moderate and that the resulting class is independent of the permitted choice of representative.

The simplest case is when the integrand has support in a fixed compact momentum region $\Omega$, independent of $\varepsilon$, for external momenta in any chosen compact region $P$. Let $D_p$ denote any fixed finite-order derivative in the external momenta, including the identity when no derivative is taken. Differentiating under the integral gives
\begin{align}
  \sup_{p\in P}|D_p I_\varepsilon(p)|
  &\leq \operatorname{Vol}(\Omega)\sup_{q\in\Omega,\,p\in P}|D_p F_\varepsilon(q,p)|.
  \label{eq:colombeau_compact_integral_bound}
\end{align}
Moderateness of the integrand therefore implies moderateness of the amplitude. Within this support condition, changing the integrand by a negligible family changes every derivative of $I_\varepsilon$ by a negligible family as well. Integration consequently defines an operation on the supported Colombeau classes~\cite{Bernard:2006IntegralOperators}.

Loop momenta ordinarily range over an unbounded domain, for which the local estimates defining $\mathcal{G}$ are insufficient. A smooth bump can move towards arbitrarily large momentum as $\varepsilon$ decreases, eventually vanishing on every fixed compact region while retaining a non-zero integral. Such a family is zero in the local algebra, although integrating its representatives over the whole momentum space gives a non-zero result. Control of the large-momentum tails is therefore needed for both moderateness and independence of representatives.

One sufficient prescription is to require an integrable bound valid over the entire integration domain:
\begin{align}
  \sup_{p\in P}|D_p F_\varepsilon(q,p)|
  &\leq C\,\varepsilon^{-N}w(q), &
  \int \dd^n q\,w(q) &<\infty,
  \label{eq:colombeau_global_integral_bound}
\end{align}
where $w$ is non-negative and independent of $\varepsilon$. The weight and constants may depend on $P$ and the derivative being considered. These bounds permit differentiation under the integral and show that the integrated family is moderate. To define an integral on equivalence classes with this global prescription, the permitted differences between representatives must obey corresponding integrable bounds with $\varepsilon^r$ in place of $\varepsilon^{-N}$ for every positive integer $r$. Their integrals are then negligible. These are additional conditions on both the representatives and their equivalence, beyond those defining the local algebra $\mathcal{G}$.

For a smooth ultraviolet cutoff with radius proportional to $1/\varepsilon$ in fixed reference units, the integration volume grows as $\varepsilon^{-n}$. The estimate \eqref{eq:colombeau_compact_integral_bound} still proves moderateness if the integrand and its external-momentum derivatives satisfy polynomial bounds uniformly throughout this expanding region. Independence of representatives likewise requires negligibility estimates throughout that region. The extra volume factor only shifts the growth exponent, and decay faster than every power of $\varepsilon$ remains negligible after integration. These uniform estimates must be established for the chosen regularisation. A cutoff alone does not supply them, nor does it smooth the propagator singularities at finite momentum.

Under these support or global-growth conditions, the regularised loop integrals of a fixed graph define well-defined Colombeau generalised functions of the external momenta. With no external variables left, the result is a generalised number, represented by a moderate family of ordinary numbers modulo negligible families. Inverse powers or logarithms of $\varepsilon$ are allowed in this result and do not obstruct its definition in the algebra. The existence of an associated distribution or a finite physical prediction is a further question. The distinction between integrating regularised singular products and extracting a physical result also appears in Gsponer's treatment of first-order quantum scattering, where the probability involves the integral of the squared modulus of a regularised energy-conserving delta~\cite{Gsponer:2008tr}.

Dimensional regularisation provides another way to obtain representatives of the special algebra from familiar QFT calculations. In the usual prescription, the loop-integration dimension is continued to $D=4-2\varepsilon$, and a mass scale $\mu$ is introduced to preserve the physical dimensions of the quantities being calculated~\cite{tHooft:1972tcz}. We can use this same $\varepsilon$ to label a Colombeau representative. The definition of a moderate family constrains its growth and coordinate derivatives, without requiring the parameter to be a spatial smoothing width.

We can now evaluate the scalar bubble that arose from the two propagators joining the quartic vertices. We write its usual scalar function $B_0$ as $B_\varepsilon(s)$ to display the regulator explicitly, with $s=p^2$ and $m>0$. In the conventional Passarino--Veltman normalisation~\cite{Denner:2005nn},
\begin{align}
  B_\varepsilon(s) &= \frac{(2\pi\mu)^{2\varepsilon}}{\ii\pi^2}
  \int \frac{\dd^{4-2\varepsilon}q}{(q^2-m^2+\ii0)((q+p)^2-m^2+\ii0)}.
  \label{eq:dimreg_scalar_bubble}
\end{align}
Here $\mu>0$ is held fixed, and $+\ii0$ denotes the Feynman boundary prescription. Feynman parametrisation and the dimensionally continued momentum integral give
\begin{align}
  B_\varepsilon(s) &= \Gamma(\varepsilon)\int\limits_0^1\dd x\, \left[\frac{4\pi\mu^2}{m^2-x(1-x)s-\ii0}\right]^\varepsilon,
  \label{eq:dimreg_bubble_parameters}
\end{align}
whose Laurent expansion is
\begin{align}
  B_\varepsilon(s) &= \frac{1}{\varepsilon}-\gamma_{\mathrm E}+\log(4\pi) -\int\limits_0^1\dd x\,\log\frac{m^2-x(1-x)s-\ii0}{\mu^2}
  +\Order{\varepsilon}.
  \label{eq:dimreg_bubble_expansion}
\end{align}
The familiar ultraviolet pole is thus part of the explicit regulator dependence of this family, with $\gamma_{\mathrm E}$ denoting Euler's constant.

For the Colombeau construction, restrict the continued expression to positive real $\varepsilon$ and consider $s<4m^2$, below the two-particle threshold. On each compact interval in this domain, $m^2-x(1-x)s$ has a strictly positive lower bound, uniformly for $0\leq x\leq1$. Consequently, $B_\varepsilon(s)$ is smooth in $s$ for every $\varepsilon>0$. The function grows at most as $1/\varepsilon$, while every derivative of positive order with respect to $s$ stays bounded as $\varepsilon$ tends to zero. The family is therefore moderate and defines $[B_\varepsilon]\in\mathcal{G}(-\infty,4m^2)$. Here we use the same special-algebra construction on an open interval, imposing its bounds on compact subsets. The underlying domain is the fixed domain of the external invariant $s$, even though the dimension of the loop integral has been analytically continued.

This construction gives a precise embedding for a class of regulated amplitudes. Consider smooth amplitude families that are meromorphic at $\varepsilon=0$, with finitely many pole terms and a Laurent expansion converging uniformly on compact subsets together with every derivative in the external variables. We regard two such families as identical if they agree for all sufficiently small $\varepsilon$. Their restriction to positive real $\varepsilon$ gives moderate representatives, and the map $F_\varepsilon\mapsto[F_\varepsilon]$ preserves addition, multiplication, and differentiation in the external variables. It is injective because the first non-zero Laurent coefficient of a non-zero family prevents that family from being negligible. Thus the algebra of these meromorphic amplitude families embeds in the special Colombeau algebra. This is an embedding of regulator-dependent amplitudes, whose full Laurent expansions are retained, rather than an identification with their finite parts or a general embedding of all distributions supplied by dimensional regularisation alone.

The bubble also makes the usual subtraction prescription explicit. Modified minimal subtraction, denoted by $\overline{\mathrm{MS}}$, removes $\Delta_{\mathrm{UV}}(\varepsilon)=1/\varepsilon-\gamma_{\mathrm E}+\log(4\pi)$ and gives
\begin{align}
  B_\varepsilon^{\overline{\mathrm{MS}}}(s) &= B_\varepsilon(s)-\Delta_{\mathrm{UV}}(\varepsilon), \label{eq:dimreg_bubble_subtraction}\\
  \lim_{\varepsilon\to0^+}B_\varepsilon^{\overline{\mathrm{MS}}}(s) &= -\int_0^1\dd x\,\log\frac{m^2-x(1-x)s}{\mu^2} \equiv B_{\overline{\mathrm{MS}}}(s).
  \label{eq:dimreg_bubble_finite_part}
\end{align}
The limit holds locally together with every derivative below threshold. The unsubtracted family defines an element of $\mathcal{G}$ whose non-zero $1/\varepsilon$ residue prevents it from having an associated distribution. After subtraction, the family has the associated distribution $B_{\overline{\mathrm{MS}}}$ on $s<4m^2$.

We can check how much of this answer survives a change of regularisation by computing the same graph with the smooth cutoff in \eqref{eq:colombeau_momentum_cutoff}. Take $s<0$, write the loop in Euclidean momenta with $p_{\mathrm E}^2=-s$, and choose a rotationally invariant profile $\chi$. Each propagator acquires its own cutoff factor. In the normalisation of \eqref{eq:dimreg_scalar_bubble} the result is
\begin{align}
  G_\Lambda(q) &= \frac{\chi(q/\Lambda)}{q^2+m^2}, &
  B^\chi_\Lambda(s) &= \int \frac{\dd^4q}{\pi^2}\,G_\Lambda(q)G_\Lambda(q+p_{\mathrm E}).
  \label{eq:cutoff_scalar_bubble}
\end{align}
In the region $m,|p_{\mathrm E}|\ll |q|\ll\Lambda$, the product falls as $|q|^{-4}$, giving a logarithmic ultraviolet divergence as~$\Lambda\to\infty$. Its leading term is independent of $p_{\mathrm E}$. Subtracting the value at $s=0$ leaves the integrand\linebreak $G_\Lambda(q)[G_\Lambda(q+p_{\mathrm E})-G_\Lambda(q)]$. At large $|q|$, the mean value theorem bounds the difference of propagators by a constant times $|p_{\mathrm E}|/|q|^3$. This estimate holds even in the transition region of the cutoff. There a derivative of $\chi(q/\Lambda)$ brings a factor $1/\Lambda$, and $\Lambda\leq |q|\leq 2\Lambda$. The subtracted integrand thus falls at least as fast as $|q|^{-5}$, uniformly in $\Lambda$ for $p_{\mathrm E}$ in a compact set. Since $m>0$ also bounds the integrand at finite momentum, we can take the cutoff limit under the integral.

Combining the two denominators with a Feynman parameter gives the squared mass $M^2=m^2-x(1-x)s$. Completing the square requires a shift of the loop momentum by a multiple of $p_{\mathrm E}$. In a ball of radius $R$ this shift changes the integral by at most $\Order{1/R}$, since the displaced shell has volume of order $R^3$ and its integrand is of order $R^{-4}$. Taking $R\to\infty$ leaves the radial integral in $v=q^2$,
\begin{align}
  \int_0^\infty\dd v\,v\left[\frac{1}{(v+M^2)^2}-\frac{1}{(v+m^2)^2}\right]
  &= -\log\frac{M^2}{m^2}.
  \notag
\end{align}
Integrating over $x$ and comparing with \eqref{eq:dimreg_bubble_finite_part} gives
\begin{align}
  \lim_{\Lambda\to\infty}\bigl[B^\chi_\Lambda(s)-B^\chi_\Lambda(0)\bigr]
  &= -\int_0^1\dd x\,\log\!\left(1-\frac{x(1-x)s}{m^2}\right)
   = B_{\overline{\mathrm{MS}}}(s)-B_{\overline{\mathrm{MS}}}(0).
  \label{eq:bubble_cutoff_dimreg_matching}
\end{align}
With $\Lambda=1/\varepsilon$ in the fixed reference units of \eqref{eq:colombeau_momentum_cutoff}, the uniform bound also gives convergence against test functions on $s<0$. Each external-momentum derivative improves the large-$|q|$ decay of the differentiated propagator, ensuring moderateness on compact subsets. With the common subtraction at $s=0$, \eqref{eq:bubble_cutoff_dimreg_matching} therefore gives an association in the sense of \eqref{eq:colombeau_mutual_association},
\begin{align}
  \bigl[B^\chi_{1/\varepsilon}(s)-B^\chi_{1/\varepsilon}(0)\bigr]
  &\approx \bigl[B_\varepsilon(s)-B_\varepsilon(0)\bigr], & s&<0. \notag
\end{align}
The common associated distribution is independent of the cutoff profile and the $\overline{\mathrm{MS}}$ scale. Equality in $\mathcal G(-\infty,0)$ would require the difference of the representatives to be negligible. For example, a term proportional to $\varepsilon$ vanishes in the distributional limit and can still give a finite contribution when multiplied by a $1/\varepsilon$ pole at a later loop order.

In an interacting theory the subtraction value can be included in a parameter of the action. A change of regularisation can change the singular local term, as the coefficient $C_\rho$ in \eqref{eq:colombeau_delta_square_subtraction} illustrates. A change of the finite subtraction also requires a compensating change of parameters if the same physical input is to be maintained.

In the language of Colombeau generalised functions, perturbative renormalisation can be interpreted as choosing regulator-dependent bare masses, couplings, and field normalisations so that the combined renormalised correlation functions or amplitude kernels admit associated distributions order by order. The usual subtractions are thus encoded in these bare quantities. A consistent local counterterm prescription must be used throughout and satisfy the required symmetries, with finite renormalisation conditions supplying the remaining physical input~\cite{Brunetti:2009qc}.

The Bogoliubov--Parasiuk $\mathcal{R}$-operation supplies the local subtractions for a graph and its ultraviolet subdivergences. Zimmermann's forest formula organises these subtractions recursively~\cite{Bogoliubov:1957gp,Zimmermann:1969jj,Duetsch:2013xca}. Under the hypotheses of the perturbative renormalisation theorem, these subtractions give an ultraviolet-finite kernel. If the evaluated graph belongs to the meromorphic class defined above on an infrared-finite domain, the regular part of its subtracted Laurent expansion converges against test functions. This gives the conventional renormalised kernel as the associated distribution. Starting instead from separately embedded propagators requires control of their products, the integrals over internal variables and the counterterm insertions for subgraphs. Equation~\eqref{eq:bubble_cutoff_dimreg_matching} establishes this comparison for the scalar bubble on $s<0$, with both prescriptions normalised at~$s=0$.

Perturbative renormalisability means that the counterterms can be absorbed into a fixed finite set of independent parameters and field normalisations. Non-renormalisable theories can also yield renormalised distributions, although additional operator coefficients are generally required at increasing orders. With an effective-field-theory power counting, only finitely many coefficients contribute at any fixed order~\cite{Weinberg:1978kz,Burgess:2003jk}.

The generalised numbers encountered in loop integration provide a natural language for regulator-dependent parameters. Ordinary numbers are represented by constant families, but the algebra also contains non-zero infinitesimal and growing elements. In particular, $[\varepsilon]$ is non-zero and satisfies $[\varepsilon][1/\varepsilon]=1$, even though its associated ordinary number is zero. Taking an ordinary limit therefore cannot replace calculations with the full families.

In perturbation theory, bare parameters are formal power series whose coefficients can be such generalised numbers. For the dimensionless quartic coupling in $D=4-2\varepsilon$, we may write
\begin{align}
  \lambda_0(\varepsilon,\mu)
  &= \mu^{2\varepsilon}\left(\lambda+
  \sum_{\ell=1}^{\infty}\lambda^{\ell+1}c_\ell(\varepsilon,\mu/m)\right).
  \label{eq:colombeau_bare_coupling}
\end{align}
Each coefficient $c_\ell$ defines a generalised number when its regulator dependence is moderate. Bare masses and the field-normalisation factor in $\phi_0=Z_\phi^{1/2}\phi$ are treated in the same coefficientwise manner. The expansion in the coupling and the asymptotic dependence on $\varepsilon$ are distinct. In dimensional regularisation, the coefficients have finite Laurent principal parts at each perturbative order, although the pole order can increase at successive orders. Inverse powers and logarithms of $\varepsilon$ can occur in different regularisation prescriptions and cancel only after the relevant terms are combined. We require association for the resulting renormalised kernels order by order, without requiring each bare coefficient to have an ordinary limit or assuming that the full perturbative series converges.

Why did a single subtraction value suffice in \eqref{eq:bubble_cutoff_dimreg_matching}? In position space the two quartic vertices are separated by $x-y$, and the kernel there is proportional to the squared Feynman propagator. In the Epstein--Glaser construction one extends this distribution to $x=y$ while preserving its short-distance scaling degree~\cite{Brunetti:1999jn,Duetsch:2013xca}. In four dimensions the propagator has scaling degree two and its square away from coincidence has scaling degree four. A four-dimensional delta has the same degree, while each derivative of the delta increases it by one. Writing $x$ for the relative coordinate, two extensions that preserve the degree can therefore differ only by
\begin{align}
  t_R'(x)-t_R(x) &= a\,\delta^{(4)}(x).
  \label{eq:bubble_extension_freedom}
\end{align}
In momentum space this is a constant, precisely the form of a local quartic counterterm. Stronger singularities can allow derivatives of the delta, corresponding to polynomial dependence on external momenta. The Colombeau description retains regularised products before association, while distribution extension constructs the renormalised distributions directly. Their shared local freedom does not imply equality of the underlying Colombeau classes.

The same locality constraint enters the recursive subtractions for higher-loop graphs. To establish the stated $\mathcal{R}$-operation result on the meromorphic class, consider a graph $\Gamma$ in a local massive scalar theory, in a Euclidean external-momentum domain $U$ where its regularised amplitude $A_{\Gamma,\varepsilon}$ is smooth. Assume that the graph amplitudes and counterterm insertions belong to the meromorphic class described above, with finite Laurent principal parts and locally uniform control of every external-momentum derivative. The regularisation and subtraction prescription must also satisfy the hypotheses of the perturbative renormalisation theorem being used.

Let $\overline{\mathcal{R}}A_{\Gamma,\varepsilon}$ include the recursively determined counterterm insertions for all proper divergent subgraphs. In minimal subtraction, $\mathcal{K}$ extracts the negative powers of $\varepsilon$, and the remaining counterterm and renormalised amplitude are
\begin{align}
  C_{\Gamma,\varepsilon}
  &= -\mathcal{K}\overline{\mathcal{R}}A_{\Gamma,\varepsilon}, &
  \mathcal{R}A_{\Gamma,\varepsilon}
  &= (1-\mathcal{K})\overline{\mathcal{R}}A_{\Gamma,\varepsilon}.
  \label{eq:colombeau_r_operation}
\end{align}
The forest formula organises the subtractions for nested and overlapping subdivergences. The renormalisation theorem ensures that $C_{\Gamma,\varepsilon}$ is a local counterterm, polynomial in external momenta with degree controlled by power counting~\cite{Zimmermann:1969jj,Duetsch:2013xca}. A finite local change of prescription gives other schemes, including the modified minimal subtraction used for the bubble.

A finite Laurent principal part and the stated derivative bounds give a moderate representative. The injectivity of the meromorphic embedding makes pole extraction unambiguous on its image. After \eqref{eq:colombeau_r_operation}, the remaining family is regular at $\varepsilon=0$, so
\begin{align}
  \mathcal{R}A_{\Gamma,\varepsilon}
  &= A_\Gamma^{\mathrm{ren}}+\Order{\varepsilon}, &
  [\mathcal{R}A_{\Gamma,\varepsilon}]
  &\approx A_\Gamma^{\mathrm{ren}}.
  \label{eq:colombeau_r_association}
\end{align}
The remainder tends to zero locally with every external-momentum derivative, which proves association graph by graph and order by order. Equation~\eqref{eq:colombeau_r_association} is thus a corollary of the renormalisation theorem on the embedded meromorphic class. Pole extraction $\mathcal{K}$ uses the Laurent expansion on this class. The special algebra also contains families such as $\log\varepsilon$ for which this Laurent expansion does not exist.

A position-space kernel can itself be a singular distribution at non-zero $\varepsilon$, even when it depends meromorphically on that parameter~\cite{Duetsch:2013xca}. To obtain smooth representatives on a fixed integer-dimensional space, we can localise the kernel and convolve it with $\rho_\varepsilon$. A uniform distribution bound by finitely many derivatives of a test function times a finite inverse power of $\varepsilon$ gives moderateness after convolution. If the renormalised family already converges in $\mathcal{D}'$, its local distribution bounds are uniform, and this smoothing preserves its limit. This constructs a representative of the renormalised kernel. A calculation beginning with the individual propagators must in addition justify their products, the subtraction of subgraphs and the large-momentum bounds discussed around \eqref{eq:colombeau_global_integral_bound}.

We can now use the bubble to answer the scattering question for the scalar model of Section~\ref{sec:states_fields}, with interaction density $-\lambda\phi^4/4!$. Work to one-loop order, with the physical mass $m>0$ and the field normalisation fixed through the two-point function. Let all four external momenta $k_i$ be incoming, and set $s=(k_1+k_2)^2$, $t=(k_1+k_3)^2$, and $u=(k_1+k_4)^2$. We initially evaluate the amputated four-point function in a spacelike momentum domain, so that all three bubbles lie below threshold. Define its dimensionless coefficient $\mathcal{M}_\varepsilon$ by extracting an overall factor $\ii\mu^{2\varepsilon}$. Its on-shell boundary value, with the stated external-field normalisation, gives the scattering amplitude in our earlier convention. The three bubble channels each have symmetry factor $1/2$, giving
\begin{align}
  \mathcal{M}_\varepsilon(s,t,u)
  &= -\lambda-\delta\lambda_\varepsilon
  +\frac{\lambda^2}{32\pi^2}
  \left[B_\varepsilon(s)+B_\varepsilon(t)+B_\varepsilon(u)\right]
  +\Order{\lambda^3}.
  \label{eq:quartic_regulated_amplitude}
\end{align}
At this order $\lambda_0=\mu^{2\varepsilon}(\lambda+\delta\lambda_\varepsilon)$. The mass counterterm and field-normalisation corrections do not alter the displayed four-point vertex at order $\lambda^2$. Substituting \eqref{eq:dimreg_bubble_expansion}, modified minimal subtraction amounts to choosing
\begin{align}
  \delta\lambda_\varepsilon
  &= \frac{3\lambda^2}{32\pi^2}\Delta_{\mathrm{UV}}(\varepsilon)
  +\Order{\lambda^3}.
  \label{eq:quartic_coupling_counterterm}
\end{align}
The pole is independent of the external momenta, so one local coupling counterterm cancels it in all three channels. The combined expression has the associated four-dimensional function
\begin{align}
  \mathcal{M}_R(s,t,u)
  &= -\lambda+\frac{\lambda^2}{32\pi^2}
  \left[B_{\overline{\mathrm{MS}}}(s)+B_{\overline{\mathrm{MS}}}(t)
  +B_{\overline{\mathrm{MS}}}(u)\right]+\Order{\lambda^3}.
  \label{eq:quartic_renormalised_amplitude}
\end{align}
Association here holds coefficient by coefficient on the stated spacelike domain. The regulator-dependent bare coupling supplies the subtraction required by \eqref{eq:colombeau_r_association}, with its finite normalisation still to be fixed~\cite{Collins:1974ce}.

Subtracting the value at $s=0$ in \eqref{eq:bubble_cutoff_dimreg_matching} compared two evaluations of a single graph. To fix a coupling for the full four-point function, we can choose a symmetric Euclidean configuration of the four incoming momenta, with $\sum_i k_i=0$. In our Minkowski notation it is specified by
\begin{align}
  k_i^2 &= -\frac{3Q^2}{4}, &
  k_i\cdot k_j &= \frac{Q^2}{4} \quad (i\ne j), &
  s=t=u &= -Q^2,
  \label{eq:quartic_symmetric_kinematics}
\end{align}
where $Q>0$. The three channel invariants suffice for the one-loop bubbles, while specifying the external virtualities also fixes the point for a general off-shell vertex. Defining the coupling $\lambda_Q$ by\linebreak $\mathcal{M}_R(-Q^2,-Q^2,-Q^2)=-\lambda_Q$ gives
\begin{align}
  \lambda_Q
  &= \lambda-\frac{3\lambda^2}{32\pi^2}
  B_{\overline{\mathrm{MS}}}(-Q^2)+\Order{\lambda^3}.
  \label{eq:quartic_normalisation_condition}
\end{align}
The external particles in a scattering measurement obey $k_i^2=m^2$. The off-shell condition defines a coupling convention whose value can be fixed by matching to one scattering measurement once the physical mass is known. The residue of the two-point function sets the external-field normalisation. To see explicitly how a prescription change can leave that theory unchanged, add a common finite constant $c$ to each renormalised bubble. The compensating coupling redefinition is
\begin{align}
  B_R'(v) &= B_{\overline{\mathrm{MS}}}(v)+c, &
  \lambda' &= \lambda+\frac{3c\lambda^2}{32\pi^2}+\Order{\lambda^3},
  \label{eq:quartic_finite_prescription_change}
\end{align}
where $v$ denotes any of $s,t,u$. Substitution into \eqref{eq:quartic_renormalised_amplitude} leaves the four-point function unchanged through order~$\lambda^2$. The finite counterterm and coupling are prescription dependent, while a prediction expressed in terms of the same measured inputs is not.

To reach elastic scattering, we analytically continue the renormalised bubble from spacelike momentum and take its Feynman boundary value at $s+\ii0$. The subtraction constant $B_{\overline{\mathrm{MS}}}(0)$ in \eqref{eq:bubble_cutoff_dimreg_matching} is real and drops out of the imaginary part. In the physical region $s>4m^2$ and $t,u\leq0$, only the $s$-channel bubble acquires an imaginary part. In \eqref{eq:dimreg_bubble_expansion}, the quantity $m^2-x(1-x)s$ is negative between the two roots $x_\pm=(1\pm\sqrt{1-4m^2/s})/2$. The Feynman prescription gives an imaginary part $-\pi$ to the logarithm on this interval. The minus sign in front of the integral then gives
\begin{align}
  \operatorname{Im} B_{\overline{\mathrm{MS}}}(s+\ii0)
  &= \pi\sqrt{1-\frac{4m^2}{s}}, &
  \operatorname{Im}\mathcal{M}_R(s,t,u)
  &= \frac{\lambda_Q^2}{32\pi}\sqrt{1-\frac{4m^2}{s}}+\Order{\lambda_Q^3}.
  \label{eq:quartic_two_particle_cut}
\end{align}
The square root is the two-particle phase-space factor for the intermediate scalars. A real local quartic counterterm contributes a constant and has zero discontinuity across this cut. Once the interaction strength is fixed, the opening of the two-particle channel and the size of its absorptive contribution follow from the amplitude~\cite{Cutkosky:1960sp}.

In QED we can trace the subtraction through the mass, the electric charge and the two field normalisations, and see how gauge symmetry relates them.\footnote{The factors $Z_2$ and $Z_3$ relate the bare electron and photon
fields to their renormalised counterparts. The factor $Z_\Phi$ in
\eqref{eq:particle_normalisation} is the squared overlap of the chosen
scalar field with a one-particle state. To see how the two definitions
are related, suppose the renormalised scalar propagator has an isolated
one-particle pole with residue $R$. Since $\phi_0=Z_\phi^{1/2}\phi$,
as in \eqref{eq:rg_field_normalisation}, the bare propagator has residue
$Z_\phi R$. On-shell normalisation sets $R=1$, so $Z_\phi$ then equals
the one-particle weight of the bare field. In the $\overline{\mathrm{MS}}$
scheme used here, $R$ can differ from unity.} Consider one charged Dirac fermion with renormalised mass~$m>0$, and use dimensional regularisation with $D=4-2\varepsilon$. We work in the $\overline{\mathrm{MS}}$ scheme and in the renormalised Feynman gauge, $\xi=1$, where the gauge-fixing density is $-(\partial_\mu A^\mu)^2/(2\xi)$ and $\xi_0=Z_3\xi$. Here $m$ denotes the $\overline{\mathrm{MS}}$ mass, rather than the pole mass used in the preceding scalar example. Define $\alpha=e^2/(4\pi)$ and $a=\alpha/(4\pi)$. It is convenient to absorb the universal angular and Euler-constant factors into the relation between bare and renormalised charge, so that the renormalisation factors themselves contain only poles~\cite{Grozin:2005yg}:
\begin{align}
  \psi_0 &= Z_2^{1/2}\psi, &
  A_{0\mu} &= Z_3^{1/2}A_\mu, &
  m_0 &= Z_m m, \notag\\
  e_0 &= \mu^\varepsilon S_\varepsilon^{-1/2}Z_e e, &
  S_\varepsilon &= (4\pi)^\varepsilon\ee^{-\gamma_{\mathrm E}\varepsilon}.
  \label{eq:qed_bare_quantities}
\end{align}
This convention is related directly to the scalar-bubble subtraction already used above. Below threshold, \eqref{eq:dimreg_bubble_expansion} gives
\begin{align}
  S_\varepsilon^{-1}B_\varepsilon(s)-\frac{1}{\varepsilon}
  &= B_{\overline{\mathrm{MS}}}(s)+\Order{\varepsilon}.
  \label{eq:qed_msbar_normalisation}
\end{align}
It therefore gives the same associated finite part as \eqref{eq:dimreg_bubble_subtraction}. This is a statement about association, not equality of the two subtracted Colombeau classes. The factor $S_\varepsilon$ is retained in the representatives, since its positive powers of $\varepsilon$ are not negligible and can contribute when multiplied by poles at higher orders.

Gauge symmetry relates the QED subtractions before we evaluate their coefficients. Let $Z_1$ multiply the electron--photon vertex written in renormalised fields. Writing the bare vertex in renormalised fields and factoring out $\mu^\varepsilon S_\varepsilon^{-1/2}e$ as in \eqref{eq:qed_bare_quantities} gives $Z_1=Z_e Z_2 Z_3^{1/2}$. In a symmetry-preserving prescription the Ward--Takahashi identity gives $Z_1=Z_2$, hence $Z_e=Z_3^{-1/2}$~\cite{Ward:1950xp,Takahashi:1957xn,Grozin:2005yg}. The photon two-point function therefore determines the charge renormalisation. For one charged Dirac fermion the factors through two loops are~\cite{Grozin:2005yg}
\begin{align}
  \begin{split}
    Z_2 &= 1-\frac{a}{\varepsilon}  +a^2\left(\frac{1}{2\varepsilon^2}+\frac{7}{4\varepsilon}\right) +\Order{a^3}, \\
    Z_3 &= 1-\frac{4a}{3\varepsilon}-\frac{2a^2}{\varepsilon} +\Order{a^3}, \\
    Z_m &= 1-\frac{3a}{\varepsilon} +a^2\left(\frac{5}{2\varepsilon^2}+\frac{11}{12\varepsilon}\right)  +\Order{a^3}, \\
    Z_e &= 1+\frac{2a}{3\varepsilon} +a^2\left(\frac{2}{3\varepsilon^2}+\frac{1}{\varepsilon}\right) +\Order{a^3}.
  \end{split}
  \label{eq:qed_renormalisation_factors}
\end{align}
At order $a^2$, $Z_3$ has only a simple pole. In the expansion of $Z_3^{-1/2}$ about one, the term $\tfrac{3}{8}(Z_3-1)^2$ squares the one-loop pole. It gives $\tfrac{3}{8}(4a/(3\varepsilon))^2=2a^2/(3\varepsilon^2)$, precisely the double pole in $Z_e$. This two-loop coefficient is already fixed by the one-loop photon counterterm and the Ward identity. Expanding the field normalisations about one in the same way gives
\begin{align}
  \begin{split}
    \psi_0 &= \left[1-\frac{a}{2\varepsilon} +a^2\left(\frac{1}{8\varepsilon^2}+\frac{7}{8\varepsilon}\right) +\Order{a^3}\right]\psi,\\
    A_{0\mu} &= \left[1-\frac{2a}{3\varepsilon} -a^2\left(\frac{2}{9\varepsilon^2}+\frac{1}{\varepsilon}\right) +\Order{a^3}\right]A_\mu.
  \end{split}
\end{align}
Together with $m_0=Z_m m$ and the charge relation, these expressions display the bare quantities explicitly as perturbative series with regulator-dependent coefficients. Each coefficient shown grows at most as $1/\varepsilon^2$ and therefore defines a Colombeau generalised number. The interpretation remains coefficientwise in $a$, without assuming convergence of the full perturbative series. For the fields, it is their scalar normalisation factors that are identified with generalised numbers. Applying these factors to regularised field matrix elements or correlation kernels additionally requires the smooth representatives and compatibility conditions discussed above. The formulae alone do not construct an algebra of operator-valued generalised functions.

The photon two-point function shows directly how these singular coefficients combine into an associated renormalised result. At spacelike momentum $s=p^2<0$, let $\mathcal{P}_\varepsilon(s)$ denote the dimensionless coefficient multiplying the transverse tree-level inverse propagator, normalised to one at tree level. Feynman parametrisation of the one-loop electron contribution gives, in the convention \eqref{eq:qed_bare_quantities},
\begin{align}
  \mathcal{P}_\varepsilon(s)
  &= Z_3+8a\,\ee^{\gamma_{\mathrm E}\varepsilon}\Gamma(\varepsilon)
  \int_0^1\dd x\,x(1-x)
  \left[\frac{\mu^2}{m^2-x(1-x)s}\right]^\varepsilon
  +\Order{a^2}.
  \label{eq:qed_photon_regularised_kernel}
\end{align}
Since $\int_0^1\dd x\,x(1-x)=1/6$, the pole cancels against the photon-field counterterm:
\begin{align}
  \begin{split}
  \mathcal{P}_\varepsilon(s) &= \left(1-\frac{4a}{3\varepsilon}\right) +\frac{4a}{3\varepsilon} -8a\int_0^1\dd x\,x(1-x) \log\frac{m^2-x(1-x)s}{\mu^2} +\Order{a\varepsilon}+\Order{a^2}, \\
          [\mathcal{P}_\varepsilon] &\approx\mathcal{P}_R, \qquad  \mathcal{P}_R(s)=1-8a\int_0^1\dd x\,x(1-x) \log\frac{m^2-x(1-x)s}{\mu^2}+\Order{a^2}.
  \end{split}
  \label{eq:qed_photon_association}
\end{align}
The limit holds locally with every derivative on the stated spacelike domain, so association follows coefficient by coefficient through the displayed order. At two loops, the factors above similarly encode the local subtractions, including those needed for subdivergences~\cite{Grozin:2005yg}. They must be combined with the two-loop diagrams and lower-order counterterm insertions before the associated kernels are extracted. The existence of singular bare coefficients thus coexists with finite renormalised kernels. Predicting physical observables still requires fixing the renormalised mass and charge from physical input and using the appropriate external-state and infrared prescriptions.

The Colombeau algebra gives us a consistent way to treat ultraviolet divergences in perturbative QFT. Once we have chosen an embedding, we can multiply singular propagators in the algebra. The scalar bubble with which we began illustrates the distinction between forming such a product and recovering an ordinary distribution from it. Before subtraction, the bubble has no distributional shadow. After subtracting its value at $s=0$ in each prescription, the smooth cutoff and dimensional regularisation give the same shadow at spacelike momentum. Analytic continuation of this common result gives the physical two-particle cut. For the more general class of evaluated kernels considered above, the forest formula supplies the local subtractions, and association recovers the renormalised distribution order by order. Deriving the same result from individually embedded propagators also requires control of the loop integrations.

In the scalar four-point amplitude, one quartic counterterm cancels the divergence in all three channels. The loop fixes the divergent part of the counterterm, while a measurement or a matching condition fixes the renormalised coupling. If we vary the subtraction scale $\mu$, the value assigned to that coupling must change with it to preserve the scattering amplitude at fixed external momenta to the order calculated. In a more general theory, a loop may require a counterterm for an interaction absent from the original action, and its finite coefficient may then require an additional physical input. In the next section we treat the coefficients of the allowed interactions as coordinates on theory space. We follow their renormalisation-group flow and ask how many independent inputs we need to predict an amplitude at a given accuracy.

\section{Theory space and renormalisation-group flow}
\label{sec:theory_space}

Before we count the independent parameters of an interaction, we must be able to recognise when two sets of parameters describe the same physics. For a free massive particle, specifying its mass and spin fixes how its one-particle states transform under the Poincar\'e group. For a massless particle of definite helicity, the helicity plays the corresponding role. Fields give us a convenient way to construct local interactions compatible with this symmetry. For example, Poincar\'e symmetry permits the scalar interaction $-\lambda\phi^4/4!$ and leaves its strength to be determined. Once we choose this interaction, the Colombeau algebra gives us a consistent way to form the singular products that arise in perturbation theory. In the preceding section, a local subtraction gave the scalar bubble a distributional shadow. The symmetric Euclidean condition in \eqref{eq:quartic_normalisation_condition} defines the quartic coupling~$\lambda_Q$ off shell. For a known physical mass, matching to an on-shell scattering measurement fixes $\lambda_Q$ at the chosen reference momentum $Q$.

Where does the choice of prescription enter? In dimensional regularisation we introduced a mass scale $\mu$ to keep the renormalised quartic coupling dimensionless in $4-2\varepsilon$ dimensions. After modified minimal subtraction, the logarithmic ultraviolet divergence of the bubble leaves a term $\log[\mu^2/(m^2-x(1-x)s)]$ under the integral over the Feynman parameter $x$. Subtracting the value of the bubble at $s=0$, as we did when comparing regulators, cancels $\mu$ from the difference. The mass and external momenta specify the physical scales in this calculation. We are free to choose the subtraction scale. If two calculations use different values of $\mu$ and fix their respective couplings from the same scattering measurement, they must agree on the prediction for scattering at a second energy.

This requirement gives a precise sense in which the choice of subtraction scale gives rise to a symmetry. With the physical mass held fixed, the transformation $(\mu,\lambda(\mu))\mapsto(r\mu,\lambda(r\mu))$, with $r>0$, preserves the exact scattering prediction at fixed external momenta. Two successive scale changes by factors $r_1$ and $r_2$ compose to a single change by $r_1r_2$, and a change by $1/r$ reverses one by $r$ wherever the flow is defined. The renormalisation group thus acts on the parameters used to describe an interaction~\cite{Bogolyubov:1956gh}. The collision energy and scattering angle can be held fixed throughout.

As Stevenson emphasises in perturbative QCD, varying $\mu$ within one prescription is part of a wider freedom to define the renormalised coupling~\cite{Stevenson:1980du}. A finite change in that definition also changes the coefficients in the perturbative expansion of an observable. The two changes compensate one another in the exact prediction~\cite{Stevenson:2022gcv}. When both expansions are compared consistently through a finite order, any residual dependence on the prescription begins beyond that order. This is why the numerical value assigned to a coupling can depend on a convention even when the measurement used to fix it is unambiguous~\cite{Stevenson:2024qfm}.

We shall first follow the ultraviolet running of the parameters in a fixed renormalisation prescription, working order by order in perturbation theory. To interpret a result as a physical prediction, we require an infrared-finite observable in the stated kinematics, combining real and virtual contributions where necessary~\cite{Frye:2018xjj}. Ultraviolet counterterms can also be determined with a separate infrared regulator. When dimensional regularisation regulates both regions, we distinguish the poles by their origin. Factorised soft and collinear contributions can have evolution equations of their own~\cite{Becher:2009qa,Becher:2014oda}. The massive scalar bubble at spacelike momentum gives us an infrared-finite example in which to determine the ultraviolet running of $\lambda$ directly.

Consider the scalar four-point amplitude \eqref{eq:quartic_renormalised_amplitude}, with the physical mass and the normalisation of the external field fixed as in Section~\ref{sec:singular_products}. On changing the subtraction scale to $r\mu$ with $r>0$, each of its three bubbles acquires the same momentum-independent shift. By \eqref{eq:dimreg_bubble_finite_part},
\begin{align}
  B_{\overline{\mathrm{MS}}}(s;r\mu) &= B_{\overline{\mathrm{MS}}}(s;\mu)+2\log r.
  \label{eq:bubble_renormalisation_scale_shift}
\end{align}
With $Q$ and $\lambda_Q$ held fixed, the $\overline{\mathrm{MS}}$ coupling $\lambda(\mu)$ must compensate this shift in \eqref{eq:quartic_normalisation_condition}. Write $\beta_\lambda=\dd\lambda/\dd\log\mu$ and differentiate the amplitude at fixed $s,t,u$. The tree term contributes $-\beta_\lambda$, and the $s$, $t$, and $u$ channels each contribute $2\lambda^2/(32\pi^2)$. Thus
\begin{align}
  0 &= -\beta_\lambda+\frac{6\lambda^2}{32\pi^2}+\Order{\lambda^3},
  & \beta_\lambda &= \frac{3\lambda^2}{16\pi^2}+\Order{\lambda^3}.
  \label{eq:rg_quartic_one_loop}
\end{align}
The two quartic vertices supply the factor $\lambda^2$ in each bubble diagram. Its scale derivative $2\lambda\beta_\lambda$ first contributes at order $\lambda^3$. Through order $\lambda^2$, the explicit scale dependence therefore comes entirely from the local shift in \eqref{eq:bubble_renormalisation_scale_shift}. The change of $\lambda(\mu)$ fixed at the reference configuration compensates this shift at every external momentum in the domain of the amplitude.

The same reasoning applies to a physical observable $\mathcal{O}(g,\mu;Q)$, where $g$ denotes the renormalised parameters and $Q$ is a momentum or energy scale of the experiment. Other external kinematic variables are left implicit. At fixed physical inputs and external kinematics, the parameters at different subtraction scales give the same prediction,
\begin{align}
  \mathcal{O}(g(\mu),\mu;Q) &= \mathcal{O}_{\mathrm{phys}}(Q).
  \label{eq:rg_fixed_physical_prediction}
\end{align}
At each $Q$, the right-hand side is the same at every subtraction scale within the chosen scheme. We assume that the renormalised parameters vary smoothly with $\mu$ in the domain under consideration. Differentiation with respect to couplings is understood coefficientwise in the formal perturbative expansion and does not require convergence of that expansion. This regularity belongs to the chosen prescription, rather than following merely from membership in a Colombeau algebra. Differentiating the renormalised quantity in \eqref{eq:rg_fixed_physical_prediction} therefore gives
\begin{align}
  \left[\mu\frac{\partial}{\partial\mu}
  +\sum_a\beta^a(g,\mu)\frac{\partial}{\partial g^a}\right]\mathcal{O}(g,\mu;Q)
  &= 0, &
  \beta^a(g,\mu) &= \mu\frac{\dd g^a}{\dd\mu}.
  \label{eq:prescription_independence_rg}
\end{align}
The parameters $g^a$ include all renormalised couplings and any masses whose definitions run with $\mu$. This is the consistency form of the RG equation~\cite{Bogolyubov:1956gh,Brunetti:2009qc}. Independence of the subtraction scale fixes its form, while the dynamics determines the beta functions through the scale dependence of the renormalised quantities. In a perturbative calculation the equation holds order by order, with residual scale dependence beyond the retained accuracy.

The same reasoning also applies to quantities whose field normalisation depends on $\mu$. For a multiplicatively renormalised scalar field and its $n$-point correlation function, with the spacetime arguments suppressed, write
\begin{align}
  \phi_0 &= Z_\phi^{1/2}\phi, &
  G_0^{(n)} &= Z_\phi^{n/2}G_R^{(n)}.
  \label{eq:rg_field_normalisation}
\end{align}
With the regulator still in place, the bare correlation function is independent of $\mu$ at fixed bare theory. Differentiating \eqref{eq:rg_field_normalisation} yields a term from each field-normalisation factor. Defining the field anomalous dimension with the convention
\begin{align}
  \gamma_\phi
  &= \left.\frac{1}{2}\frac{\dd\log Z_\phi}{\dd\log\mu}\right|_{\mathrm{bare}},
  \label{eq:rg_field_anomalous_dimension}
\end{align}
and taking the renormalised limit gives
\begin{align}
  \left[\mu\frac{\partial}{\partial\mu}
  +\sum_a\beta^a\frac{\partial}{\partial g^a}
  +n\gamma_\phi\right]G_R^{(n)} &= 0.
  \label{eq:rg_correlation_function}
\end{align}
Here the running parameters include any gauge-fixing parameters needed for the chosen correlation function. The anomalous-dimension term thus follows from a specified transformation law for the fields, rather than being a name for an arbitrary non-zero remainder~\cite{Callan:1970yg,Symanzik:1970rt,Grozin:2005yg}. Operator mixing replaces the corresponding scalar factors by matrices, and composite insertions can require additional contact terms. Properly normalised physical observables obey \eqref{eq:prescription_independence_rg}, with these normalisation effects accounted for. RG invariance alone, however, is not a criterion that turns an arbitrary quantity into an observable.

The distinction between $\mu$ and $\varepsilon$ is particularly transparent in the Colombeau description. In dimensional regularisation $\mu$ supplies the dimensions required in $D=4-2\varepsilon$ and survives in logarithms upon subtraction~\cite{tHooft:1972tcz,Grozin:2005yg}. Varying $\mu$ changes ratios such as $\mu/m$ at fixed physical mass and integrates out no momentum modes. By comparison, $\varepsilon\mapsto r\varepsilon$ reparametrises a representative in the special algebra. For fixed $r>0$ this preserves moderateness, negligibility and any existing associated distribution of the complete expression. It can change the algebra element itself, as $[\varepsilon^{-1}]$ is mapped to $r^{-1}[\varepsilon^{-1}]$.

A change of embedding can also change the regularised kernels. To compare the resulting prescriptions we must establish that their associated renormalised kernels satisfy the same locality and symmetry conditions and match the same physical inputs~\cite{Nigsch:2019tgl,Brunetti:2009qc}. Under the hypotheses of perturbative renormalisation, compatible prescriptions are related by finite local redefinitions of the interaction, as in the renormalisation group of St\"uckelberg and Petermann and the treatment of Bogoliubov and Shirkov~\cite{Stueckelberg:1952hma,Bogolyubov:1956gh}. Along a differentiable family of matched prescriptions, the chain rule expresses how the change in the couplings compensates the explicit variation of the prescription. For a deformation of the regulator at fixed $\mu$, the derivative is taken with respect to the deformation parameter. For a change of subtraction scale within a fixed scheme, differentiating with respect to $\log\mu$ gives \eqref{eq:prescription_independence_rg}. The Colombeau algebra describes the representatives and their association. Computing the beta functions still requires the dynamics, as the three scalar bubbles illustrate.

The Gell-Mann--Low and Callan--Symanzik equations describe the scaling of renormalised quantities~\cite{Gell-Mann:1954yli,Callan:1970yg,Symanzik:1970rt}. Wilson's construction assigns an effective action to each scale by integrating out higher-momentum fluctuations. A functional equation such as Polchinski's implements that coarse graining for a specified cutoff~\cite{Wilson:1971bg,Polchinski:1983gv}. We shall use this second construction when we enlarge the space of interactions. First we ask what the subtraction-scale equation says about an experiment in which the momentum is varied.

Changing $\mu$ and the corresponding parameters preserves a prediction at fixed external momenta. Varying an experimental momentum $Q$ probes a different kinematic configuration. The connection between the two is simplest when dimensional analysis leaves a single scale ratio. Let $F$ be a dimensionless quantity depending on dimensionless couplings $g^a$ and on $Q/\mu$, with all other dimensionless kinematic ratios held fixed. Its explicit scale derivatives then satisfy
\begin{align}
  \left.Q\frac{\partial F}{\partial Q}\right|_{g,\mu}
  &= -\left.\mu\frac{\partial F}{\partial\mu}\right|_{g,Q}.
  \label{eq:rg_single_scale_identity}
\end{align}
For an RG-invariant quantity, combining this identity with \eqref{eq:prescription_independence_rg} gives
\begin{align}
  \left.Q\frac{\partial F}{\partial Q}\right|_{g,\mu}
  &= \sum_a\beta^a(g)\frac{\partial F}{\partial g^a}.
  \label{eq:rg_momentum_evolution}
\end{align}
Here the partial derivatives hold the renormalised couplings fixed when varying an explicit scale. They differ from the total derivative along a compensating RG trajectory. The identity does not require $F$ to be an observable. For a correlation function, its canonical momentum dimension must first be separated, and the anomalous-dimension term in \eqref{eq:rg_correlation_function} must be retained on the right-hand side, together with any operator mixing or contact terms required by its renormalisation law~\cite{Callan:1970yg,Symanzik:1970rt}.

The single-ratio assumption holds for suitable massless quantities, and to leading power in scaling regimes where other physical scales can be neglected. The massless limit must itself be infrared finite. Logarithms of a mass, an experimental resolution or a factorisation scale can survive even in a mass-independent subtraction scheme. All scattering angles and other independent kinematic ratios must be held fixed. Even under these conditions the solution of \eqref{eq:rg_momentum_evolution} requires the finite function $F(g,1)$ at the reference kinematics. Setting $\mu=Q$ organises the logarithms once these matching data have been supplied~\cite{Burgess:2007pt,Kawai:2025wkp}.

An additional mass scale affects the interpretation of running in higher-derivative scalar theory. In a shift-symmetric model with a fourth-order kinetic term and a quartic derivative interaction, Buccio, Donoghue, and Percacci extract the momentum dependence from one-loop two- and four-point amplitudes. The running inferred from these amplitudes agrees with subtraction-scale or functional-flow results only in appropriate limits, with distinct behaviour below and above the extra mass threshold~\cite{Buccio:2023lzo}. This connects the pole structure discussed in Section~\ref{sec:states_fields} to the interpretation of RG evolution. We will return to the corresponding issue for gravity in Section~\ref{sec:gravity}.

In QED we can follow the effect of a mass threshold explicitly. Consider the electron contribution to photon exchange between two conserved currents. Let the spacelike momentum transfer satisfy $q^2=-Q^2$, and extract the effective charge from the coefficient of the transverse exchange after dividing out its tree-level kinematic factor. In the normalisation $a=e^2/(16\pi^2)$ of Section~\ref{sec:singular_products}, this gives $a_{\mathrm{eff}}(Q)=a(\mu)/\mathcal P_R(-Q^2)$ through one loop. Low-energy charge matching fixes $a_{\mathrm{eff}}(0)$. With $w=x(1-x)$, \eqref{eq:qed_photon_association} gives
\begin{align}
  \begin{split}
    a_{\mathrm{eff}}(0)  &= a(\mu)+\frac{4}{3}a^2(\mu)\log\frac{m^2}{\mu^2}+\Order{a^3}, \\
    a_{\mathrm{eff}}(Q)-a_{\mathrm{eff}}(0)  &= 8a^2(\mu)\int_0^1\dd x\,w\log\!\left(1+\frac{wQ^2}{m^2}\right)+\Order{a^3}.
  \end{split}
  \label{eq:qed_effective_charge_threshold}
\end{align}
Here $m$ can be taken to be the physical electron mass at this order. The first line displays a logarithm which changes with $\mu$ even at zero external momentum. Its scale derivative cancels the one-flavour $\overline{\mathrm{MS}}$ running $\dd a/\dd\log\mu=8a^2/3+\Order{a^3}$. The second line gives the momentum dependence that survives after the low-energy charge has been fixed. Differentiating at fixed physical inputs gives
\begin{align}
  \frac{\dd a_{\mathrm{eff}}(Q)}{\dd\log Q}
  &= 16a^2(\mu)\int_0^1\dd x\,\frac{w^2Q^2}{m^2+wQ^2}+\Order{a^3}.
  \label{eq:qed_effective_charge_slope}
\end{align}
For $Q\ll m$, the integral gives a leading slope of $(8/15)a^2Q^2/m^2$, since $\int_0^1\dd x\,w^2=1/30$. The electron thus decouples from low-energy momentum running even though it contributes to the full-theory $\overline{\mathrm{MS}}$ beta function~\cite{Appelquist:1974tg,Grozin:2005yg}. For $Q\gg m$, the integral tends to $\int_0^1\dd x\,w=1/6$, and the slope tends to $8a^2/3$ at this order. The same photon exchange therefore exhibits both the recovery of the leading high-energy logarithm and its suppression below the electron threshold.

\begin{figure}[tbp]
  \centering
  \includegraphics[width=\linewidth]{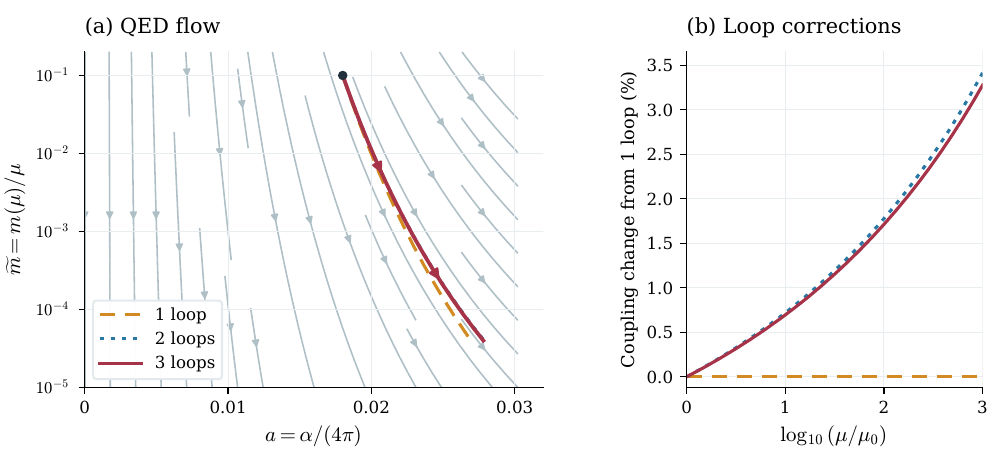}
  \caption{RG flow of one-flavour QED in the $\overline{\mathrm{MS}}$ scheme. Left: grey curves show the three-loop flow in $(a,\widetilde m)$, with arrows towards increasing $\mu$ and a logarithmic mass axis. Coloured curves start at $a(\mu_0)=0.018$ and $\widetilde m(\mu_0)=0.1$, and end at $\mu/\mu_0=10^3$. Right: the percentage difference $100[a_L(\mu)/a_1(\mu)-1]$ between loop order $L$ and one-loop evolution at the same scale. The initial values are illustrative and are not fitted to the measured electron charge and mass. Arrow lengths do not represent RG speed. Coefficients are given in \eqref{eq:qed_three_loop_rg_functions}.}
  \label{fig:qed_rg_flow}
\end{figure}

We obtained \eqref{eq:qed_effective_charge_slope} by varying the momentum transfer $Q$. Each arrow in Figure~\ref{fig:qed_rg_flow} follows an increase in the subtraction scale $\mu$ at fixed external kinematics and physical inputs. Once a field normalisation and a gauge prescription have been chosen, the perturbatively renormalisable family of one-flavour QED is specified by a charge and a mass. Their values at one reference scale select an RG trajectory. Field renormalisation factors are needed to compute Green functions, but do not supply additional independent physical parameters. To draw the flow using dimensionless coordinates, retain $a=\alpha/(4\pi)$ and introduce
\begin{align}
  t &= \log\frac{\mu}{\mu_0}, &
  \widetilde m(\mu) &= \frac{m(\mu)}{\mu}, &
  \gamma_m &= -\frac{\dd\log m}{\dd t}.
  \label{eq:gauge_rg_coordinates}
\end{align}
Here $m$ is the running $\overline{\mathrm{MS}}$ mass, and $\mu_0$ is a fixed reference scale. It follows that
\begin{align}
  \frac{\dd\widetilde m}{\dd t}
  &= -\left(1+\gamma_m\right)\widetilde m.
  \label{eq:dimensionless_mass_flow}
\end{align}
The term one comes from measuring a dimensionful mass in units of $\mu$. It is present even in the free theory, whereas $\gamma_m$ describes the additional running induced by interactions. Thus a trajectory approaching $\widetilde m=0$ at high scales need not describe a particle whose physical mass has been set to zero.

In four spacetime dimensions, the one-flavour QED functions through three loops are~\cite{Larin:1993tp,Tarasov:1982plg}
\begin{align}
  \begin{split}
    \frac{\dd a}{\dd t} = \beta_{\mathrm{QED}}(a) &= \frac{8}{3}a^2+8a^3-\frac{124}{9}a^4+\Order{a^5},\\
    \gamma_m^{\mathrm{QED}}(a)  &= 6a-\frac{11}{3}a^2  +\left(\frac{719}{27}+96\zeta(3)\right)a^3+\Order{a^4},
  \end{split}
  \label{eq:qed_three_loop_rg_functions}
\end{align}
where $\zeta$ is the Riemann zeta function. The first two loop orders are already encoded in the pole coefficients of $Z_m$ and $Z_e$ in \eqref{eq:qed_renormalisation_factors}. The third requires further dynamical information from the corresponding loop calculations. These conventions use differentiation with respect to $\log\mu$, rather than $\log\mu^2$, and define the mass anomalous dimension with the minus sign in \eqref{eq:gauge_rg_coordinates}. Both choices must be accounted for when comparing coefficients from different sources.

In the perturbative domain of Figure~\ref{fig:qed_rg_flow}, the electric coupling increases towards higher subtraction scales and the dimensionless mass decreases. The coloured curves start from the same $a(\mu_0)$ and $\widetilde m(\mu_0)$ and approximate the same flow at one, two and three loops. The right panel resolves the small differences in the charge evolution. The momentum dependence of photon exchange follows by inserting the running parameters into the matched one-loop expression \eqref{eq:qed_effective_charge_threshold}.

QCD gives a contrasting example. Its renormalisable parameter family generally includes an independent mass for each quark flavour, in addition to the gauge coupling and the vacuum angle $\theta$. For a two-dimensional illustration, take the gauge group $SU(3)$, three quark flavours with a common real mass $m$, and $\theta=0$. The $\overline{\mathrm{MS}}$ mass anomalous dimension is the same for each flavour, so equality of the masses is preserved by the flow~\cite{Vermaseren:1997fq}. This defines a two-parameter restriction, with coordinates $a_s=\alpha_s/(4\pi)$ and $\widetilde m=m(\mu)/\mu$, where $\alpha_s=g_s^2/(4\pi)$. The number of flavours is held fixed. We use this illustrative theory above the quark-mass scale, without matching across flavour thresholds.

\begin{figure}[tbp]
  \centering
  \includegraphics[width=\linewidth]{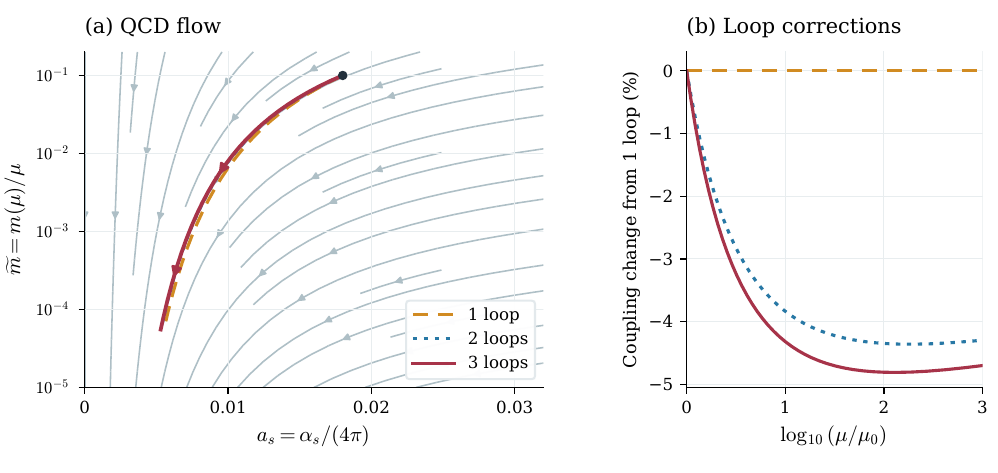}
  \caption{RG flow of $SU(3)$ QCD with three equal-mass quark flavours and $\theta=0$, in the $\overline{\mathrm{MS}}$ scheme. Plot conventions match Figure~\ref{fig:qed_rg_flow}, with $a_s$ replacing $a$. The initial conditions are $a_s(\mu_0)=0.018$ and $\widetilde m(\mu_0)=0.1$. The ultraviolet flow approaches smaller coupling, illustrating asymptotic freedom. The displayed domain has $\mu\geq5m(\mu)$, and the trajectories remain in the perturbative regime. The plot does not extend into the strong-coupling infrared region. Coefficients are given in \eqref{eq:qcd_three_loop_rg_functions}.}
  \label{fig:qcd_rg_flow}
\end{figure}

For this three-flavour theory, the three-loop functions are~\cite{Tarasov:1980au,Larin:1993tp,Tarasov:1982plg,Vermaseren:1997fq}
\begin{align}
  \begin{split}
    \frac{\dd a_s}{\dd t} = \beta_{\mathrm{QCD}}(a_s) &= -18a_s^2-128a_s^3-\frac{3863}{3}a_s^4+\Order{a_s^5}, \\
    \gamma_m^{\mathrm{QCD}}(a_s) &= 8a_s+\frac{364}{3}a_s^2 +\left(\frac{17770}{9}-320\zeta(3)\right)a_s^3+\Order{a_s^4}.
  \end{split}
  \label{eq:qcd_three_loop_rg_functions}
\end{align}
The mass coordinate again obeys \eqref{eq:dimensionless_mass_flow}. Figure~\ref{fig:qcd_rg_flow} uses the same axis ranges and initial coordinate values as the QED figure. The coupling now decreases towards higher scales, so the trajectories bend towards the left. This is asymptotic freedom~\cite{Gross:1973id,Politzer:1973fx}. Both dimensionless coordinates approach zero in the ultraviolet, corresponding to the Gaussian fixed point at $(a_s,\widetilde m)=(0,0)$. The point itself lies outside the logarithmic mass range displayed in the figure.

The contrasting ultraviolet behaviour is already visible in the one-loop solutions,
\begin{align}
  \begin{split}
    a(\mu)  &= \frac{a(\mu_0)}{1-\frac{8}{3}a(\mu_0)\log(\mu/\mu_0)}, \\
    a_s(\mu) &= \frac{a_s(\mu_0)}{1+18a_s(\mu_0)\log(\mu/\mu_0)}.
  \end{split}
\end{align}
The QED expression develops a formal Landau pole on ultraviolet extrapolation. Perturbation theory loses control before that pole is reached, so this extrapolation does not establish the fate of the exact theory. In QCD, the coupling instead becomes smaller in the ultraviolet, improving perturbative control, while extrapolation towards the infrared eventually leaves the perturbative regime. The latter extrapolation does not by itself derive confinement. Both models are perturbatively renormalisable, yet their high-energy behaviour is qualitatively different. Perturbative renormalisability therefore cannot be identified with ultraviolet completeness.

What distinguishes two curves that approach the same Gaussian fixed point in Figure~\ref{fig:qcd_rg_flow}? To compare different input data at a common loop order, consider the one-loop flow for the three equal-mass quarks. The gauge equation gives the invariant scale
\begin{align}
  \Lambda_{\mathrm{RG}}
  &= \mu\exp\left[-\frac{1}{18a_s(\mu)}\right],
  \label{eq:qcd_rg_invariant_scale}
\end{align}
since $\dd\log\Lambda_{\mathrm{RG}}/\dd\log\mu=1+\beta_{\mathrm{QCD}}/(18a_s^2)=0$ at this order. Specifying the dimensionless coupling at a reference scale fixes a mass scale. This is \emph{dimensional transmutation}~\cite{Faddeev:2006bm,Grozin:2005yg}.

The quark mass supplies a second invariant. Dividing its one-loop evolution equation by the coupling equation gives $\dd\log m/\dd\log a_s=4/9$, using the leading terms in \eqref{eq:qcd_three_loop_rg_functions}. Integration fixes the invariant mass up to a conventional normalisation. In terms of the plotted coordinates we obtain
\begin{align}
  \widehat m &= m(\mu)[a_s(\mu)]^{-4/9},
  & \frac{\widehat m}{\Lambda_{\mathrm{RG}}}
  &= \widetilde m\,a_s^{-4/9}\exp\left[\frac{1}{18a_s}\right].
  \label{eq:qcd_rg_invariant_mass}
\end{align}
In this fixed scheme each one-loop curve in the $(a_s,\widetilde m)$ plane is a contour of $\widehat m/\Lambda_{\mathrm{RG}}$. Moving to another contour changes a dimensionless input even when the ultraviolet endpoint is the same. A matching measurement that fixes $a_s$ at a known scale also fixes $\Lambda_{\mathrm{RG}}$ in physical units. With this scale assigned, moving along the chosen contour changes only the subtraction scale used to describe that theory. Higher-loop evolution refines both invariant formulae, and their normalisations depend on the prescription. Predicting a hadron mass from these inputs still requires the infrared dynamics~\cite{Vermaseren:1997fq,Grozin:2005yg}.

The ultraviolet limit need not be free. The Litim--Sannino model provides a perturbatively controlled example of an interacting ultraviolet fixed point, illustrating asymptotic safety~\cite{Litim:2014uca}. It contains an $SU(N_c)$ gauge field, $N_f$ massless Dirac fermions in the fundamental representation, and a complex $N_f\times N_f$ scalar matrix $H$ which is neutral under the gauge group. The scalar couples to the fermions through a Yukawa interaction and admits two independent quartic self-interactions. For the gauge coupling $g$ and Yukawa coupling $y$, introduce the rescaled coordinates
\begin{align}
  \alpha_g &= \frac{g^2N_c}{(4\pi)^2}, &
  \alpha_y &= \frac{y^2N_c}{(4\pi)^2}, &
  \delta &= \frac{N_f}{N_c}-\frac{11}{2}.
  \label{eq:litim_sannino_coordinates}
\end{align}
We take the Veneziano limit, in which $N_c$ and $N_f$ tend to infinity at fixed ratio, and choose $0<\delta\ll1$. This is a four-dimensional theory. The parameter $\delta$ measures its matter content and is unrelated to the dimensional regulator $\varepsilon$ used in Section~\ref{sec:singular_products}.

The simplest approximation displaying the interacting fixed point retains the two-loop gauge beta function and the one-loop Yukawa beta function~\cite{Litim:2014uca,Litim:2015iea}. With the same RG time $t$ as in \eqref{eq:gauge_rg_coordinates}, the truncated equations are
\begin{align}
  \begin{split}
    \frac{\dd\alpha_g}{\dd t} = \beta_g^{(2)} &= \alpha_g^2\left[\frac{4}{3}\delta +\left(25+\frac{26}{3}\delta\right)\alpha_g -2\left(\frac{11}{2}+\delta\right)^2\alpha_y\right], \\
    \frac{\dd\alpha_y}{\dd t} = \beta_y^{(1)} &= \alpha_y\left[(13+2\delta)\alpha_y-6\alpha_g\right].
  \end{split}
  \label{eq:litim_sannino_beta_functions}
\end{align}
The superscripts specify the highest loop orders retained. The scalar self-couplings do not enter these two equations at this accuracy, so they form a closed subsystem. This is the next-to-leading-order approximation of Ref.~\cite{Litim:2014uca}, also denoted the $2$--$1$--$0$ approximation when the scalar sector is included in the loop-order bookkeeping. It does not determine the quantum running of the scalar self-couplings.

\begin{figure}[tbp]
  \centering
  \includegraphics[width=\linewidth]{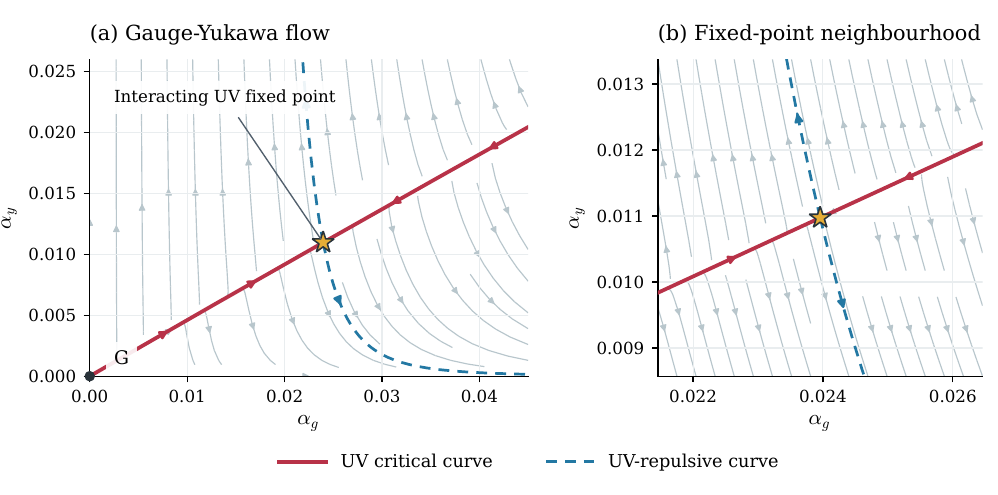}
  \caption{Gauge--Yukawa RG flow of the massless Litim--Sannino model in the Veneziano limit with $\delta=0.05$, using \eqref{eq:litim_sannino_beta_functions}. Arrows point towards increasing $\mu$. The star marks the interacting ultraviolet fixed point, and G denotes the Gaussian infrared fixed point. Red curves are the two branches of its UV critical curve, and blue dashed curves follow the UV-repulsive direction. Grey curves show other trajectories. The right panel enlarges the fixed-point neighbourhood. The curves are numerically integrated, including the critical curve, rather than replacing it with the line $\beta_y^{(1)}=0$. Arrow lengths do not encode RG speed. This plot shows the closed two-loop gauge and one-loop Yukawa subsystem. Scalar running and higher-loop feedback require an enlarged calculation.}
  \label{fig:litim_sannino_rg_flow}
\end{figure}

The cancellation responsible for the fixed point is visible directly in these equations. At $\alpha_y=0$, the gauge beta function is positive for positive $\alpha_g$ and $\delta$. A non-zero Yukawa interaction supplies a negative contribution which can balance that growth. Solving the simultaneous zero conditions gives, within this truncation,
\begin{align}
  \begin{split}
    \alpha_g^* &= \frac{26\delta+4\delta^2}{57-46\delta-8\delta^2} = \frac{26}{57}\delta+\Order{\delta^2},\\
    \alpha_y^* &= \frac{12\delta}{57-46\delta-8\delta^2} = \frac{4}{19}\delta+\Order{\delta^2}.
  \end{split}
\end{align}
Both coordinates are small when $\delta$ is small. Figure~\ref{fig:litim_sannino_rg_flow} uses $\delta=0.05$, for which direct evaluation gives $(\alpha_g^*,\alpha_y^*)\simeq(0.02396,0.01097)$. We retain the displayed $\delta$-dependence of the truncated equations when integrating the flow. This numerical solution does not add the higher-loop terms omitted from those equations.

The figure also shows why an ultraviolet fixed point need not attract every nearby trajectory. Define the stability matrix of this subsystem and linearise about its fixed point:
\begin{align}
  M_{ij}  &= \left.\frac{\partial\beta_i}{\partial\alpha_j}\right|_{\alpha=\alpha^*}, &  i,j &\in\{g,y\}, &  \Delta\alpha_i(t)  &= c_-v_{-,i}\ee^{\lambda_-t}+c_+v_{+,i}\ee^{\lambda_+t}.
  \label{eq:litim_sannino_linearised_flow}
\end{align}
Here $\Delta\alpha_i=\alpha_i-\alpha_i^*$, the vectors $v_\pm$ are eigenvectors of $M$, and the second relation holds at linear order. For the parameters in the figure, our evaluation gives $\lambda_-\simeq-0.001437$ and $\lambda_+\simeq0.15978$. The first perturbation decays as $\mu$ increases, whereas the second grows. Approaching the fixed point therefore requires $c_+=0$ at linear order. The remaining direction is called relevant because its perturbations grow towards the infrared.

A smooth, invertible, scale-independent change of coupling coordinates can change the position of the star and the slope of the curve that approaches it. With the same RG time, the beta functions transform with the Jacobian $J$ of the change of coordinates. At a fixed point the term from differentiating $J$ is proportional to the vanishing beta functions, so the exact stability matrix transforms as $M'_\ast=J_\ast M_\ast J_\ast^{-1}$. Its eigenvalues and the number of UV-attractive directions are invariant. The numerical exponents quoted above approximate these data at the loop orders retained~\cite{Litim:2014uca}.

Beyond linear order, the admissible initial conditions form the red \emph{UV critical curve}. It is the one-dimensional set of points whose trajectories approach the fixed point as $\mu\to\infty$. Locally it can be written as $\alpha_y=F(\alpha_g)$, and invariance under the flow requires
\begin{align}
  \beta_y^{(1)}\bigl(\alpha_g,F(\alpha_g)\bigr)
  &= F'(\alpha_g)\,\beta_g^{(2)}\bigl(\alpha_g,F(\alpha_g)\bigr).
  \label{eq:litim_sannino_critical_curve}
\end{align}
This relation follows by differentiating $\alpha_y=F(\alpha_g)$ along a trajectory. Away from the fixed point, both couplings run, so the critical curve is not obtained simply by setting $\beta_y^{(1)}=0$. Both red branches in Figure~\ref{fig:litim_sannino_rg_flow} approach the ultraviolet fixed point. The branch with smaller couplings connects it to the Gaussian infrared fixed point, while the other approaches it from larger couplings. The blue dashed curves follow the UV-repulsive direction. As the scale increases they move away from the fixed-point neighbourhood. Generic neighbouring trajectories also fail to reach the fixed point. On either red branch, one continuous input fixes the position at a reference scale. The Yukawa coupling is then tied to the gauge coupling instead of supplying a second arbitrary input~\cite{Litim:2015iea}.

The scalar sector is essential to the physical interpretation. Its two quartic couplings must also admit compatible ultraviolet behaviour, and the scalar potential must remain stable. Their absence from the displayed beta functions does not justify setting them to zero in the full model. The analysis including scalar running identifies a branch with a stable vacuum and one relevant direction in the four-dimensional space of marginal couplings~\cite{Litim:2015iea}. This parameter count refers to the symmetry-preserving massless sector. Allowing mass deformations enlarges the set of inputs that must be considered.

The fixed point has also been studied using four-loop gauge and three-loop Yukawa and scalar beta functions~\cite{Litim:2023tym,Bednyakov:2023asy}. The fixed-point coordinates and scaling exponents have been obtained through the first three non-trivial orders in the Veneziano parameter, including finite-$N_c$ corrections. The analysis of dimension-three operators also incorporates their mixing and the eigenvalues of the resulting anomalous-dimension matrix~\cite{Bednyakov:2023asy}. These results test the persistence and quantitative stability of the interacting fixed point within perturbation theory. They provide additional evidence about the full model, rather than higher-order accuracy for the $2$--$1$--$0$ flow plotted here.

The example adds a third possibility to the comparison of QED and QCD. Ultraviolet control can arise from a weakly interacting fixed point as well as from asymptotic freedom, and requiring that limit can constrain the independent interaction data. The critical curve makes this constraint explicit: ultraviolet regularity selects a lower-dimensional family of trajectories. This is a concrete perturbative illustration of the relation between RG flow and predictivity, with the limits of the approximation kept separate from the existence of a nonperturbative theory. Vanishing beta functions do not imply momentum-independent correlation functions. At a genuine fixed point, canonical dimensions and anomalous dimensions still determine their scaling, and amplitudes or observables must be constructed from the corresponding theory~\cite{Callan:1970yg,Symanzik:1970rt}.

The actions in the preceding examples contain only a small subset of the interactions allowed by the field content and symmetries. In each perturbatively renormalisable family, its parameters and field normalisations absorb the ultraviolet counterterms at every loop order. Under the infrared and regularity assumptions of Section~\ref{sec:singular_products}, the subtracted kernels then admit associated distributions. What changes if we allow one additional interaction?

\begin{figure}[tbp]
  \centering
  \includegraphics{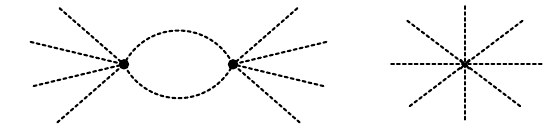}
  \caption{One channel of the eight-point scalar kernel at order $c_6^2/\Lambda^4$ (left) and its local $\phi^8$ counterterm (right). Four external legs attach to each six-point vertex of the bubble. Shrinking the loop to a point leaves eight legs at one vertex. The local counterterm cancels the common pole. The subtracted bubbles retain their momentum dependence.}
  \label{fig:scalar_eight_point_bubble}
\end{figure}

Return to the massive real scalar with the symmetry $\phi\mapsto-\phi$. Add $-c_6\phi^6/(6!\Lambda^2)$ to its four-dimensional Lagrangian, where $\Lambda$ is a fixed heavy scale and $c_6$ is dimensionless. Join two six-point vertices by two internal scalar lines as in Figure~\ref{fig:scalar_eight_point_bubble}. Each vertex has four external legs left. For any division of the eight labelled external momenta into two groups of four, the loop is the same bubble $B_\varepsilon$ as in \eqref{eq:quartic_regulated_amplitude}, evaluated at the squared momentum carried between the groups. There are $\binom{8}{4}/2=35$ distinct divisions, and exchanging the two internal lines gives the usual symmetry factor $1/2$ for each. The pole is independent of the momentum in every channel.

A change in the mass, $\lambda$ or $c_6$ supplies a local vertex with two, four or six legs. The pole in this one-particle-irreducible kernel requires an eight-leg vertex. In $D=4-2\varepsilon$, the factor $\mu^{6\varepsilon}$ gives $\phi^8/\Lambda^4$ the required Lagrangian dimension. In the sign and subtraction conventions of \eqref{eq:quartic_coupling_counterterm}, the required term and the contribution from these two insertions are
\begin{align}
  \Delta\mathcal L_{8,D} &= -\frac{\mu^{6\varepsilon}}{8!\Lambda^4}(c_8+\delta c_{8,\varepsilon})\phi^8,
  & \left.\delta c_{8,\varepsilon}\right|_{c_6^2}
  &= \frac{35c_6^2}{32\pi^2}\Delta_{\mathrm{UV}}(\varepsilon).
  \label{eq:scalar_eight_point_counterterm}
\end{align}
Between two $\phi^4$ vertices, the bubble in \eqref{eq:quartic_regulated_amplitude} renormalises the existing coupling $\lambda$. Between two $\phi^6$ vertices, the same loop has eight external legs and requires a $\phi^8$ counterterm. This is an example of two dimension-six insertions mixing into a dimension-eight operator~\cite{Cao:2023adc}. The graphs fix the singular part of $\delta c_{8,\varepsilon}$. In a generic EFT, the finite coefficient $c_8$ requires independent input from an eight-point normalisation condition or from matching to a more complete theory.

The usual EFT prescription generalises this example by including all independent local operators compatible with the field content and symmetries, organised by a specified power counting. On the Euclidean momentum domain, the unsubtracted eight-point kernel defines a moderate element whose non-zero $1/\varepsilon$ residue prevents association. After the pole subtraction in \eqref{eq:scalar_eight_point_counterterm}, the kernel has an associated distribution given at this order by the sum of the renormalised bubbles and the local $c_8$ contribution. Under the usual locality and symmetry conditions, the EFT supplies the local subtractions required order by order. This argument requires neither convergence of the full derivative expansion nor a finite total number of interaction parameters~\cite{Weinberg:1978kz,Burgess:2007pt}.

An alternative would be to keep the eight-point kernel with its pole and supply a prescription for extracting physical information from a generalised function without an associated distribution. The existence of such algebra elements does not itself provide that prescription. Existing approaches include extracting asymptotic information through rescaled limits~\cite{Delcroix:2008SpectralAsymptotics}, averaging oscillatory transition quantities~\cite{Colombeau:2017bed,Juriaans:2025TransitionProbabilities}, and obtaining physical rates from suitably normalised combinations of singular factors~\cite{Gsponer:2008tr}. These constructions concern specified classes and prescriptions, and do not establish a universal rule for extracting regulator-independent physical predictions from every such element. We shall not pursue these approaches here.

To describe the space of EFT interactions geometrically, introduce a Wilsonian momentum scale $k$ specifying which fluctuations have been integrated out. Where a local derivative expansion is appropriate, the effective Lagrangian contains the symmetry-allowed operators with coefficients $g_k^a$. In four dimensions a coefficient multiplying an operator of canonical mass dimension $d_a$ has dimension $4-d_a$. We may therefore write
\begin{align}
  \mathcal{L}_k(x) &= \sum_a g_k^a\,\mathcal{O}_a(x),&  \widetilde g_k^a &= k^{d_a-4}g_k^a.  \label{eq:dimensionless_wilsonian_couplings}
\end{align}
The subscript $k$ distinguishes these Wilsonian coefficients from the subtraction-scheme parameters $g^a(\mu)$ in \eqref{eq:prescription_independence_rg}. Once field normalisations are fixed and redundancies from integration by parts and field redefinitions are removed, the dimensionless coefficients are coordinates on a generally infinite-dimensional theory space $\mathcal M$. Their beta functions define a vector field on this space~\cite{Polchinski:1983gv,Morris:1998da}.

How can a finite number of inputs specify a family in $\mathcal M$? The red curve of Figure~\ref{fig:litim_sannino_rg_flow} gives a two-coupling example. Its defining relation $\alpha_y=F(\alpha_g)$ is preserved precisely when its derivative along the flow gives \eqref{eq:litim_sannino_critical_curve}. More generally, take a finite set of independent dimensionless coordinates $u^i$ on a family $\mathcal M^\ast$ and denote the remaining coordinates by $v^I$. If $v^I=f^I(u)$ on the family, differentiating with respect to $\log k$ gives the tangency condition
\begin{align}
  \beta^I\bigl(u,f(u)\bigr)
  &= \sum_i \frac{\partial f^I}{\partial u^i}(u)\,\beta^i\bigl(u,f(u)\bigr).
  \label{eq:theory_space_tangency}
\end{align}
If this holds at every point, a trajectory starting on $\mathcal M^\ast$ remains there for as long as the flow exists and is unique. Higher-dimensional coefficients can be non-zero throughout the family. Their values are predictions from finitely many inputs when the functions $f^I$ are themselves fixed by the theory or its boundary conditions. On either branch of the Litim--Sannino critical curve, the ultraviolet boundary condition fixes $\alpha_y$ in terms of $\alpha_g$, leaving one independent input in the plotted subsystem.

\begin{figure}[tbp]
  \centering
  \includegraphics[width=\linewidth]{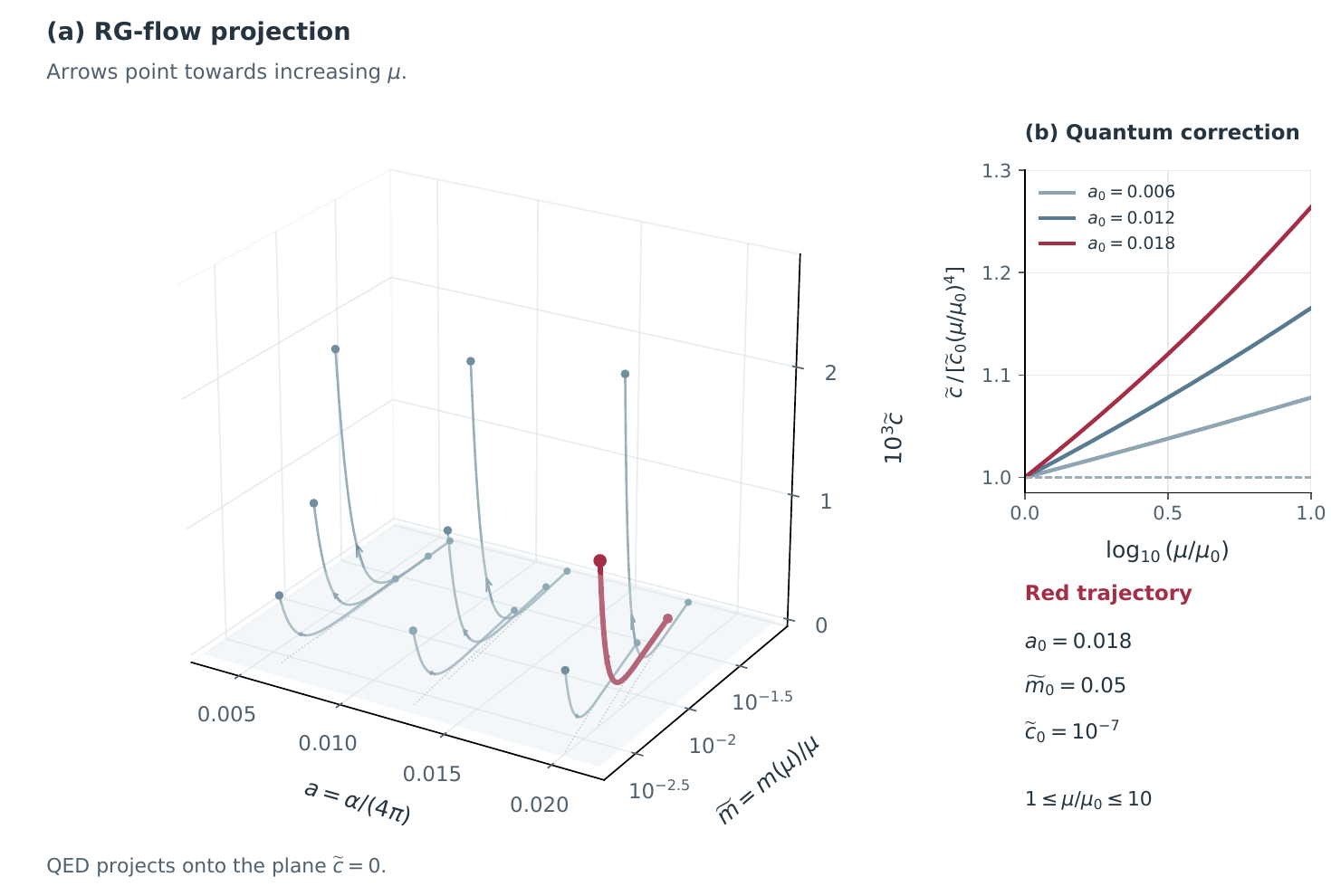}
  \caption{One-loop $\overline{\mathrm{MS}}$ projection of QED onto $(a,\widetilde m,\widetilde c)$ with an active electron, at leading power in $m/\mu$ and linear order in the dimension-eight coefficients. Arrows point towards increasing $\mu$. The mass axis is logarithmic. The red trajectory starts at $(0.018,0.05,10^{-7})$ and evolves from $\mu_0$ to $10\mu_0$, with $\mu_0/\Lambda=0.02$. Grey curves use other perturbative initial conditions. The right panel divides out the canonical $(\mu/\mu_0)^4$ in \eqref{eq:qed_f4_scaling_solution}.}
  \label{fig:qed_f4_rg_flow}
\end{figure}

A finite set of couplings can also obey closed equations while other couplings remain free. Such a projection closes when the beta functions of the displayed coordinates depend only on those coordinates~\cite{Morris:1998da}. In the one-loop QED example of Figure~\ref{fig:qed_f4_rg_flow}, this holds for the charge, the dimensionless electron mass and one four-photon coupling in the approximation of \eqref{eq:qed_f4_projected_flow}. The remaining dimension-eight coefficients can differ between theories that follow the same projected trajectory.

Once the beta functions are specified, the couplings at a reference scale supply the initial data for the first-order RG equations. An independent initial velocity is unnecessary: it is already fixed by the beta functions. Nevertheless, writing these equations does not establish that every initial point defines a physically admissible theory or that every trajectory extends to arbitrarily high and low scales. Local evolution, global continuation, and the validity of a particular approximation are separate questions. The enlarged theory space therefore gives a common framework for organising renormalisable and non-renormalisable interactions without automatically supplying a UV completion.

At first sight, this framework seems to exchange the problem of divergent expressions for a problem of predictivity. A generic point in $\mathcal M$ requires infinitely many coordinates, and specifying the entire action would require infinitely many independent inputs unless additional relations constrain them. A physical prediction, however, is normally required only in a specified energy range and to a specified accuracy. With fixed field content and controlled EFT power counting, only finitely many independent operators contribute at the retained order, including the necessary loop corrections. Their coefficients can be determined by measurements or by matching to a more complete theory. Improving the accuracy can require further inputs. This is the central reason that a non-renormalisable effective theory can remain predictive without lying on an exact finite-dimensional invariant submanifold~\cite{Burgess:2007pt}.

A controlled calculation must therefore specify its energy range, its loop accuracy, and the order retained in the EFT expansion. Where the expansion is perturbative, the power counting must organise these orders together, including all loop and operator contributions of the same retained size. The expected sizes of the first omitted terms provide a parametric estimate of truncation uncertainty, conditional on the assumed hierarchy of scales and coefficients. Comparing successive orders can test this estimate~\cite{Burgess:2007pt,Furnstahl:2014xsa}. Residual dependence of a truncated observable on $\mu$ can diagnose some missing perturbative contributions, but does not provide a bound on their size. In particular, it does not determine the independent coefficients of omitted operators. Stability under variations of $\mu$ alone therefore does not establish the accuracy of the complete EFT prediction.

Dimensional considerations help explain why finitely many operators can suffice at a specified accuracy. For example, consider adding a gauge-invariant four-fermion operator to the QED effective Lagrangian,
\begin{align}
  \Delta\mathcal{L}_k
  &= \frac{C_k}{\Lambda^2}
  (\bar\psi\gamma_\mu\psi)(\bar\psi\gamma^\mu\psi), &
  \widetilde g_k^{(6)} &= C_k\frac{k^2}{\Lambda^2}.
  \label{eq:four_fermion_eft_example}
\end{align}
Here $\Lambda$ is a fixed heavy physical scale, distinct from the running Wilsonian scale $k$, and $C_k$ is dimensionless. The second expression measures the dimensionless strength of this interaction at scale $k$. For relativistic scattering at characteristic energy $m\ll E\ll\Lambda$ and fixed kinematic ratios, its tree-level contact contribution is of order $C_kE^2/\Lambda^2$. When the coefficient supports this power counting, the contribution is suppressed. It can be neglected at one accuracy and retained at a higher accuracy. Loop corrections modify this estimate through running and operator mixing, while matching and the remaining matrix elements are needed for a prediction independent of $k$. Choosing $k$ of order $E$ can organise the calculation without identifying RG evolution with a change of physical momentum~\cite{Burgess:2007pt}.

The scaling of an additional interaction can also be illustrated by an explicit RG projection for a dimension-eight operator. For this example, return to the subtraction scale $\mu$ and the $\overline{\mathrm{MS}}$ parameters of the QED flow, rather than identifying them with the Wilsonian coefficients at scale $k$. With canonically normalised photon fields, the parity-even four-photon terms in four dimensions can be written as
\begin{align}
  \Delta\mathcal L
  &= \frac{c_1}{\Lambda^4}\left(F_{\mu\nu}F^{\mu\nu}\right)^2
  +\frac{c_2}{\Lambda^4}\left(F_{\mu\nu}\widetilde F^{\mu\nu}\right)^2+\cdots,
  & \widetilde F^{\mu\nu} &= \frac12\varepsilon^{\mu\nu\rho\sigma}F_{\rho\sigma}.
  \label{eq:qed_f4_operators}
\end{align}
The photon field is canonically normalised, so $F_{\mu\nu}$ contains no factor of $e$. The ellipsis includes the other symmetry-allowed EFT operators, and $\Lambda$ is the fixed heavy scale. We keep the electron active with $m\ll\mu\ll\Lambda$ and work at one loop, to first order in the dimension-eight coefficients and leading power in $m/\mu$. Independent deformations of dimensions five, six and seven are set to zero. These assumptions specify the projection that we now construct.

A generic projection onto $a$, $\widetilde m$, and $c_1$ need not close, because operator mixing can make its velocity depend on unplotted coefficients. A useful choice of the third coordinate instead follows from the combinations
\begin{align}
  \mathcal O_h
  &= \left(F_{\mu\nu}F^{\mu\nu}\right)^2
  -\left(F_{\mu\nu}\widetilde F^{\mu\nu}\right)^2,
  & c_h &= \frac{c_1-c_2}{2},
  \notag\\
  \mathcal O_s
  &= \left(F_{\mu\nu}F^{\mu\nu}\right)^2
  +\left(F_{\mu\nu}\widetilde F^{\mu\nu}\right)^2,
  & c_s &= \frac{c_1+c_2}{2}.
  \label{eq:qed_f4_helicity_basis}
\end{align}
The displayed interaction is therefore $(c_h\mathcal O_h+c_s\mathcal O_s)/\Lambda^4$. With all photon momenta taken as outgoing, the two helicity components of $\mathcal O_h$ give four positive or four negative helicities. The operator $\mathcal O_s$ gives two of each. The one-loop selection rule of Cheung and Shen~\cite{Cheung:2015aba} forbids mixing into either pure-helicity component from the mixed-helicity photon operator or from other independent physical dimension-eight operators containing fermions in massless QED. This follows by applying the rule separately to the weights $(n-h,n+h)=(0,8)$ and $(8,0)$, where $n$ counts external particles and $h$ is their total helicity. We will return to the amplitude description in Section~\ref{sec:spinor_helicity}. Here the consequence is that the running of $c_h$ is independent of those other coefficients at this order. Their values need not vanish, and selecting this coordinate does not impose $c_s=0$ or $c_2=-c_1$.

To regulate the calculation we continue the metric contractions in $(F_{\mu\nu}F^{\mu\nu})^2$ and $\operatorname{tr}(F^4)$ to $D=4-2\varepsilon$ dimensions~\cite{Ritz:1995nt}. In four dimensions these contractions are related to the helicity basis by
\begin{align}
  \left(F_{\mu\nu}\widetilde F^{\mu\nu}\right)^2 &=4\operatorname{tr}(F^4)-2\left(F_{\mu\nu}F^{\mu\nu}\right)^2, &\operatorname{tr}(F^4)&=F_\mu{}^\nu F_\nu{}^\rho F_\rho{}^\sigma F_\sigma{}^\mu .
\end{align}
We use the first equality to replace the squared dual contraction in both operators of \eqref{eq:qed_f4_helicity_basis}. In particular, the insertion multiplying $c_h$ becomes $3(F_{\mu\nu}F^{\mu\nu})^2-4\operatorname{tr}(F^4)$ with metric contractions in $D$ dimensions. The external photons retain their four-dimensional polarisations. Projecting onto four equal helicities then selects $c_h$. At higher orders, counterterm operators whose four-dimensional matrix elements vanish must still be retained when their insertions contribute to subdivergences, as in the gravity calculation of Section~\ref{sec:gravity}.

The diagonal renormalisation can be obtained directly from the photon factor $Z_3$ in \eqref{eq:qed_renormalisation_factors}. There is no one-loop one-particle-irreducible four-photon vertex divergence with one $F^4$ insertion in this Abelian theory. At this order, the counterterm for $c_h$ therefore compensates the four photon field factors. The bare coefficient has mass dimension $2\varepsilon$, so the scale convention of \eqref{eq:qed_bare_quantities} supplies the factor $\mu^{2\varepsilon}S_\varepsilon^{-1}$. At fixed bare coefficient we obtain
\begin{align}
  Z_{c_h} &= 1+\frac{8a}{3\varepsilon}+\Order{a^2}, & c_{h,0} &= \mu^{2\varepsilon}S_\varepsilon^{-1}Z_{c_h}c_h, & \frac{\dd c_h}{\dd t} &= \frac{16}{3}a\,c_h.
  \label{eq:qed_f4_anomalous_running}
\end{align}
The pole term is the one-loop expansion of $Z_3^{-2}$. The last equation retains only this loop order and is linear in the dimension-eight coefficients. Equations-of-motion redundancies have been removed from the operator basis, and the helicity argument applies to the leading term in the expansion in the fermion mass.

Retaining the coordinates $a$ and $\widetilde m$ of \eqref{eq:gauge_rg_coordinates}, define the additional dimensionless coordinate by
\begin{align}
  \widetilde c(\mu) &= c_h(\mu)\frac{\mu^4}{\Lambda^4}.
  \label{eq:qed_f4_dimensionless_coupling}
\end{align}
Combining \eqref{eq:qed_f4_anomalous_running} with the one-loop parts of the QED charge and mass equations gives the closed projection~\cite{Larin:1993tp,Tarasov:1982plg}
\begin{align}
  \frac{\dd a}{\dd t} &= \frac83a^2, &  \frac{\dd\widetilde m}{\dd t} &= -(1+6a)\widetilde m, &  \frac{\dd\widetilde c}{\dd t} &= \left(4+\frac{16}{3}a\right)\widetilde c.
  \label{eq:qed_f4_projected_flow}
\end{align}
Here the small electron mass retains its ordinary multiplicative running. Specifying $a$, $\widetilde m$ and $\widetilde c$ at one reference scale suffices to integrate \eqref{eq:qed_f4_projected_flow}. The approximation neglects mass-suppressed mixing into lower-dimensional operators, higher-loop corrections and higher orders in the EFT coefficients.

The term $4\widetilde c$ is canonical scaling, present even when $a=0$. The additional term describes the quantum correction. Within the truncated system, $c_h/a^2$ is constant, so
\begin{align}
  \widetilde c(\mu)
  &= \widetilde c(\mu_0)
  \left(\frac{\mu}{\mu_0}\right)^4
  \left(\frac{a(\mu)}{a(\mu_0)}\right)^2.
  \label{eq:qed_f4_scaling_solution}
\end{align}
Figure~\ref{fig:qed_f4_rg_flow} separates the quantum correction from the canonical factor. As the subtraction scale decreases, $\widetilde c$ decreases while the electron is active. In the opposite direction the canonical factor can make $\widetilde c$ grow appreciably even while $a$ changes slowly. The plane $\widetilde c=0$ contains ordinary QED and also the projections of theories with other non-zero EFT coefficients.

How can ordinary QED on that plane still scatter four photons? With the electron active, the finite one-loop electron box and its crossed orderings already give light-by-light scattering. At photon energies $E\ll m$, we can remove the electron from the effective description and match its amplitude to local photon interactions. For one minimally coupled Dirac electron, the leading four-photon term in the low-energy expansion is the Euler--Heisenberg interaction~\cite{Heisenberg:1936nmg,Grozin:2005yg},
\begin{align}
  \Delta\mathcal L_{\mathrm{EH}}
  &= \frac{\alpha^2}{90m^4}
  \left[\left(F_{\mu\nu}F^{\mu\nu}\right)^2
  +\frac{7}{4}\left(F_{\mu\nu}\widetilde F^{\mu\nu}\right)^2\right].
  \label{eq:qed_euler_heisenberg_matching}
\end{align}
Here $\alpha=4\pi a_{\mathrm{eff}}(0)$ is the low-energy fine-structure constant. In the basis of \eqref{eq:qed_f4_operators} the electron contribution alone gives $c_2/c_1=7/4$. Its suppression scale in the photon-only theory is $m$, and its overall coefficient is fixed by the low-energy charge. Independent interactions already present above threshold can add to these coefficients in a more general theory. Thus the local four-photon terms below the electron mass are determined in ordinary QED by matching the box amplitude. The flow in Figure~\ref{fig:qed_f4_rg_flow} applies on the active-electron side of that matching.

EFT power counting explains why different microscopic theories can produce very similar low-energy predictions when their dominant low-energy parameters agree. In the Wilsonian description, coarse-graining organises the reduced sensitivity to certain interaction coefficients. This is a different operation from the compensating change of subtraction scale illustrated by the $\overline{\mathrm{MS}}$ plots. A limited analogy is the relaxation of a system towards thermal equilibrium: measurements of a few equilibrium quantities may reveal little about its initial state. At finite Wilsonian scales, the suppressed interaction coefficients can still leave measurable corrections. The difficulty of reconstructing the UV theory from limited infrared data should therefore be understood as suppression of sensitivity and lack of sufficient information, rather than a universal assertion that the complete RG evolution irretrievably destroys that information.

Reconstructing the ultraviolet behaviour requires additional input. One possibility is to specify a more complete theory, potentially containing new particles, and derive the effective coefficients by matching. Another is to impose a condition on the ultraviolet limit of the RG trajectory itself. A physically admissible UV fixed point provides a particularly important example. Requiring the trajectory to approach it can relate infinitely many coefficients and leave only finitely many independent parameters. EFT predictivity and predictivity based on a UV condition thus address different questions: the former concerns a controlled approximation, while the latter concerns the allowed behaviour of the complete trajectory~\cite{Burgess:2007pt,Percacci:2007sz}.

To make the ultraviolet condition precise, we generalise the fixed-point analysis of the Litim--Sannino model to the dimensionless Wilsonian coordinates \eqref{eq:dimensionless_wilsonian_couplings}. Near a fixed point $\widetilde g_*^a$, let $v_A^a$ be an eigenvector of the linearised flow with real eigenvalue $\lambda_A$. A perturbation along this direction evolves as
\begin{align}
  \Delta\widetilde g_k^a
  &= c_Av_A^a\left(\frac{k}{k_0}\right)^{\lambda_A},
  \label{eq:operator_rg_scaling}
\end{align}
where $\Delta\widetilde g_k^a=\widetilde g_k^a-\widetilde g_*^a$ and there is no sum over $A$. The coefficient $c_A$ specifies its size at the reference scale $k_0$. Independent eigenperturbations can be superposed in the linearised approximation. The sign convention agrees with \eqref{eq:litim_sannino_linearised_flow}: increasing $k$ corresponds to motion towards the ultraviolet.

A direction with $\lambda_A<0$ grows towards the infrared and is called \emph{relevant}. A direction with $\lambda_A>0$ decreases towards the infrared and is called \emph{irrelevant}. A direction with $\lambda_A=0$ is \emph{marginal}, and its behaviour requires examining nonlinear terms in the beta functions. These terms can make it marginally relevant or marginally irrelevant, while an exactly marginal direction can parametrise a family of fixed points. When operators mix, the directions with definite scaling are combinations of operators rather than individual terms in the action~\cite{Morris:1998da}.

At a Gaussian fixed point, the theory is free and canonical power counting gives
\begin{align}
  \lambda_A &= d_A-4.
  \label{eq:gaussian_operator_relevance}
\end{align}
We can read all three possibilities directly from the earlier flow diagrams. At the Gaussian point the dimensionless coefficient of the fermion mass operator $\bar\psi\psi$ in \eqref{eq:dimensionless_mass_flow} has eigenvalue $-1$, so a mass deformation is relevant. The four-photon coordinate in \eqref{eq:qed_f4_projected_flow} has eigenvalue $+4$ and is irrelevant. The gauge couplings $a$ and $a_s$ have zero linear eigenvalue. With the mass set to zero and small positive couplings, the QED beta function in \eqref{eq:qed_three_loop_rg_functions} makes $a$ decrease towards the infrared, so it is marginally irrelevant. The QCD beta function in \eqref{eq:qcd_three_loop_rg_functions} makes $a_s$ grow in the same direction, so it is marginally relevant. The QCD classification describes the flow near the Gaussian point, where perturbation theory applies.

At an interacting fixed point, anomalous dimensions and mixing can change the scaling directions and their eigenvalues~\cite{Reuter:2007rv}. Within a common basin of attraction, the decay of the irrelevant perturbations explains why theories with matched relevant and marginal data become less distinguishable towards the infrared. This loss of sensitivity to irrelevant directions is the RG origin of infrared universality.

The UV critical surface consists of trajectories approaching a chosen fixed point as $k\to\infty$. Near that point, relevant perturbations decay towards the ultraviolet and can supply independent parameters. Irrelevant perturbations grow in that direction, so approaching the fixed point constrains their coefficients. Beyond linear order, these constraints generally define curved relations between couplings rather than simply setting selected coefficients to zero. A marginal perturbation can also supply an input if the nonlinear flow draws it towards the chosen fixed point. In QCD, for example, $a_s(\mu)$ tends to zero in the ultraviolet, and its value at $\mu_0$ fixes $\Lambda_{\mathrm{RG}}$ through \eqref{eq:qcd_rg_invariant_scale}. On a continuous family of fixed points, the limiting value of an exactly marginal coupling specifies which member the trajectory approaches~\cite{Leigh:1995ep}.

If the relevant and marginally UV-attractive directions together supply only finitely many independent inputs, the UV critical surface for the chosen endpoint gives a finite-dimensional invariant family $\mathcal M^\ast$. A nontrivial trajectory approaches the fixed point asymptotically. It does not begin exactly there at a finite scale and subsequently depart~\cite{Percacci:2007sz,Reuter:2007rv}.

The EFT framework thus places perturbatively renormalisable and non-renormalisable interactions in a common theory space. For an EFT prediction at specified low-energy accuracy, power counting determines which finite set of coefficients must be supplied~\cite{Burgess:2007pt}. In a perturbatively renormalisable family the same independent parameters suffice as the loop order increases. The ultraviolet continuation poses a further question, as the different flows of QED and QCD illustrate. Requiring approach to a physically admissible UV fixed point can relate coefficients that a generic EFT treats as independent. The Litim--Sannino example makes this mechanism calculable at weak coupling. A strongly interacting fixed point would require a separate method for computing its predictions~\cite{Litim:2014uca,Litim:2015iea,Percacci:2007sz}.

The four-photon example leaves a question about the interaction data themselves. In \eqref{eq:qed_f4_helicity_basis}, four equal outgoing helicities selected $c_h$ from the two parity-even dimension-eight photon couplings. How could we have identified that combination directly from the external states? Section~\ref{sec:spinor_helicity} develops the spinor-helicity variables that make such restrictions explicit. We shall see how much of a scattering amplitude follows from Lorentz symmetry and the external helicities, what further constraints follow from locality, unitarity and factorisation, and which couplings still require physical input~\cite{Cheung:2017pzi}.

\section{Helicity variables and the consistency of interactions}
\label{sec:spinor_helicity}

The Poincar\'e group shows us what kinds of states we can have in a theory. Although it does not describe how states interact, it can show how such states \textbf{cannot} interact. The obvious limitation is that the kinematic dependence of matrix elements must respect the transformation laws of the states and operators involved. Lorentz scalars may involve scalar products of vectors, spinor contractions, or contractions with the Levi-Civita tensor. A less obvious limitation appears when an amplitude involves polarisation vectors. For a massless spin-one particle, a chosen helicity polarisation $\varepsilon_h^\mu(p)$ generally transforms with a helicity phase and an additional gauge term proportional to the transformed momentum. Massive spin-one polarisations instead transform with the Lorentz vector matrix together with mixing of their spin labels. Requiring the complete amplitude to be independent of the massless gauge term and to have the appropriate external-spin transformation law imposes further constraints~\cite{Weinberg:1995mt}.

Helicity variables, used in the spinor-helicity formalism, provide a particularly useful tool for studying these restrictions on matrix elements within QFT. A Poincar\'e transformation can preserve a particle's momentum but still act on its spin, so all amplitudes must account for both actions. Helicity variables make this additional action of the Poincar\'e group explicit~\cite{Arkani-Hamed:2017jhn,Conde:2016vxs,Marzolla:2017ego}.

The Poincar\'e algebra has already been introduced in \eqref{eq:poincare_algebra}. We now recall how the same Lorentz transformation acts on different objects, starting with its familiar action on spacetime coordinates:
\begin{align}
  x^\mu &\mapsto \Lambda^\mu{}_\nu x^\nu,
  & \Lambda^\mu{}_\nu &= \delta^\mu_\nu+\omega^\mu{}_\nu+\Order{\omega^2},
  & \omega_{\mu\nu} &= -\omega_{\nu\mu}.
  \label{eq:sh_coordinate_transformation}
\end{align}
The action of the Poincar\'e group on coordinates induces a representation on smooth functions of those coordinates. For $x'=\Lambda x+\epsilon$, we use the scalar transformation $\phi'(x)=\phi\bigl(\Lambda^{-1}(x-\epsilon)\bigr)$. With the generator convention of \eqref{eq:infinitesimal_poincare}, its differential, or orbital, generators are
\begin{align}
  \widehat{P}_\mu &= \ii\partial_\mu,
  & \widehat{M}_{\alpha\beta} &= -\ii\left(x_\alpha\partial_\beta-x_\beta\partial_\alpha\right).
  \label{eq:sh_orbital_generators}
\end{align}
This representation is infinite-dimensional because it acts on an infinite-dimensional space of functions. Its orbital action applies to every field component. For a scalar field, the infinitesimal variation at fixed $x$ is
\begin{align}
  \delta\phi &= \left[\ii\epsilon^\mu\widehat{P}_\mu+\cfrac{\ii}{2} \, \omega^{\mu\nu}\widehat{M}_{\mu\nu}\right]\phi  =-\epsilon^\mu\partial_\mu\phi-\omega^\mu{}_\nu x^\nu\partial_\mu\phi.
  \label{eq:sh_scalar_orbital_variation}
\end{align}
Fields with Lorentz indices also have a component transformation. In the following field transformation laws, we omit the common orbital contribution and write only this additional Lorentz action.

Vector fields transform in the vector representation:
\begin{align}
  \delta A^\mu &= \cfrac{\ii}{2} \, \omega^{\alpha\beta} (M_{\alpha\beta})^\mu{}_\nu A^\nu \,, &
  (M_{\mu\nu})^{\alpha\beta} & = -\ii \left( \delta_\mu^\alpha \delta_\nu^\beta - \delta_\mu^\beta \delta_\nu^\alpha \right) \,.
  \label{eq:sh_vector_generators}
\end{align}
Dirac spinors $\Psi$ transform in the spinor representation:
\begin{align}
  \delta\Psi &= \cfrac{\ii}{2} \, \omega^{\mu\nu}\Sigma_{\mathrm D\,\mu\nu}\Psi,
  & \Sigma_{\mathrm D\,\mu\nu} &= -\cfrac{\ii}{4}[\gamma_\mu,\gamma_\nu],
  \label{eq:sh_dirac_generators}
\end{align}
where $\gamma^\mu$ are gamma matrices and $\gamma_\mu=\eta_{\mu\nu}\gamma^\nu$. The subscript $\mathrm D$ distinguishes these four-dimensional matrices from the chiral generators introduced next.

It is more convenient to use the two chiral components $\psi$ and $\bar\chi$ of a Dirac spinor. They transform in the two inequivalent non-unitary Weyl representations of the double cover of the proper orthochronous Lorentz group. We introduce the four-dimensional generalisation of the Pauli matrices:
\begin{align}
  \sigma^\mu & \overset{\text{def}}{=} \left( 1, \sigma^{(3)}_i\right) \, , & \overline{\sigma}^\mu & \overset{\text{def}}{=} \left( 1 , - \sigma^{(3)}_i\right) \,.
\end{align}
Here $\sigma^{(3)}_i$ denotes the standard Pauli matrices, while $1$ denotes the two-dimensional identity matrix. Their multiplication law is
\begin{align}
  \sigma^{(3)}_i \sigma^{(3)}_j &= \delta_{ij}^{(3)}1+\ii\varepsilon^{(3)}_{ijk}\sigma^{(3)}_k.
\end{align}
The chiral component transformations are
\begin{align}
  \delta \psi &= \cfrac{\ii}{2} \, \omega^{\mu\nu} \Sigma_{\mu\nu} \psi & \delta \bar\chi &= \cfrac{\ii}{2} \, \omega^{\mu\nu} \overline{\Sigma}_{\mu\nu} \bar\chi \,.
\end{align}
The chiral generators $\Sigma$ and $\overline\Sigma$ are constructed from $\sigma$ and $\bar\sigma$:
\begin{align}
  \Sigma_{\mu\nu} &= -\cfrac{\ii}{4}\left(\sigma_\mu\bar\sigma_\nu-\sigma_\nu\bar\sigma_\mu\right),
  & \overline\Sigma_{\mu\nu} &= -\cfrac{\ii}{4}\left(\bar\sigma_\mu\sigma_\nu-\bar\sigma_\nu\sigma_\mu\right).
\end{align}
Lorentz indices on the sigma matrices are lowered with $\eta_{\mu\nu}$ as for the gamma matrices. We can now introduce dotted and undotted spinor indices:
\begin{align}
  \sigma^\mu &\leftrightarrow (\sigma^\mu)_{\alpha\dot\alpha},
  & \bar\sigma^\mu &\leftrightarrow (\bar\sigma^\mu)^{\dot\alpha\alpha}.
  \notag
\end{align}
The generators with their indices displayed are
\begin{align}
  \begin{split}
    (\Sigma^{\mu\nu})_\alpha{}^\beta  &= -\cfrac{\ii}{4}\left(\sigma^\mu\bar\sigma^\nu-\sigma^\nu\bar\sigma^\mu\right)_\alpha{}^\beta, \\
    (\overline\Sigma^{\mu\nu})^{\dot\alpha}{}_{\dot\beta}  &= -\cfrac{\ii}{4}\left(\bar\sigma^\mu\sigma^\nu-\bar\sigma^\nu\sigma^\mu\right)^{\dot\alpha}{}_{\dot\beta}.
  \end{split}
  \label{eq:sh_indexed_weyl_generators}
\end{align}
The chiral transformation laws therefore take the form
\begin{align}
  \delta \psi_\alpha &= \cfrac{\ii}{2} \, \omega^{\mu\nu} (\Sigma_{\mu\nu})_\alpha{}^\beta \psi_\beta & \delta \bar\chi^{\dot\alpha} &= \cfrac{\ii}{2} \, \omega^{\mu\nu} (\overline{\Sigma}_{\mu\nu})^{\dot\alpha}{}_{\dot\beta} \bar\chi^{\dot\beta} \,.
\end{align}

Chiral spinors form complex linear spaces that admit ordinary inner products, but no positive-definite Hermitian inner product is invariant under the full Lorentz action. There is also no non-zero invariant symmetric bilinear form on a single Weyl representation. Instead, there is an invariant antisymmetric, or symplectic, bilinear product. For the Lorentz spinor indices we choose
\begin{align}
  \varepsilon_{12}&=\varepsilon_{\dot 1\dot 2}=+1, &\varepsilon^{12}&=\varepsilon^{\dot 1\dot 2}=-1 . 
\end{align}
The remaining components follow by antisymmetry. The generators obey
\begin{align}
  \big(\Sigma^{\mu\nu}\big)_\alpha{}^\lambda ~ \varepsilon_{\lambda\beta}+ \big(\Sigma^{\mu\nu}\big)_\beta{}^\lambda ~ \varepsilon_{\alpha\lambda} &= 0 \, , & \big(\overline\Sigma^{\mu\nu}\big)^{\dot\alpha}{}_{\dot\lambda} ~ \varepsilon^{\dot\lambda\dot\beta}+ \big(\overline\Sigma^{\mu\nu}\big)^{\dot\beta}{}_{\dot\lambda} ~ \varepsilon^{\dot\alpha\dot\lambda} &= 0 \, .
\end{align}
Therefore, if we subject $\varepsilon_{\alpha\beta}$ and $\varepsilon^{\dot\alpha\dot\beta}$ to the corresponding transformation laws
\begin{align}
  \delta \varepsilon_{\alpha\beta} &= \cfrac{\ii}{2} \,\omega^{\mu\nu} (\Sigma_{\mu\nu})_\alpha{}^\lambda \varepsilon_{\lambda\beta} + \cfrac{\ii}{2}\, \omega^{\mu\nu} (\Sigma_{\mu\nu})_\beta{}^\lambda \varepsilon_{\alpha\lambda} \, , & \delta \varepsilon^{\dot\alpha\dot\beta} & = \cfrac{\ii}{2} \, \omega^{\mu\nu} (\overline\Sigma_{\mu\nu})^{\dot\alpha}{}_{\dot\lambda} \varepsilon^{\dot\lambda\dot\beta} + \cfrac{\ii}{2} \, \omega^{\mu\nu} (\overline\Sigma_{\mu\nu})^{\dot\beta}{}_{\dot\lambda} \varepsilon^{\dot\alpha\dot\lambda} \,,
\end{align}
then their variations vanish, so they are invariant tensors. Consequently, we can use the notation borrowed from mathematics for this scalar, antisymmetric product:
\begin{align}
  \begin{split}
    \langle \psi , \chi \rangle &\overset{\text{def}}{=} \varepsilon^{\alpha\beta} \psi_\alpha \chi_\beta = - \langle \chi , \psi \rangle \, ,\\
    \langle \bar\psi , \bar\chi \rangle & \overset{\text{def}}{=} \varepsilon_{\dot\alpha\dot\beta} \bar\psi^{\dot\alpha} \bar\chi^{\dot\beta} = - \langle \bar\chi , \bar\psi \rangle \,.
  \end{split}
\end{align}

Whether spinors should be treated as anticommuting variables is a common source of confusion. Their Lorentz transformation law and the algebra of their components are separate pieces of information. An ordinary complex spinor, a spinor-valued fermionic operator, and a Grassmann-valued spinor can have the same component transformation law while playing different roles in a calculation.

The Dirac equation itself does not require Grassmann variables. We can write
\begin{align}
  \left(\ii\gamma^\mu\partial_\mu-m\right)\Psi(x) &= 0
  \label{eq:sh_commuting_dirac_equation}
\end{align}
for a spinor $\Psi$ whose components are ordinary complex functions. Stating this linear equation does not require a product between two spinors. Such products enter when we construct an action, a current, or a normalisation, but their presence does not by itself require anticommuting components.

Canonical quantisation can retain commuting spinor wavefunctions. For example, the free Dirac field has the expansion
\begin{align}
  \widehat\Psi(x) &= \sum_s\int\cfrac{\dd^3p}{(2\pi)^3\sqrt{2E_p}}\left[u_s(p)\widehat b_s(p)\ee^{-\ii p\cdot x}+v_s(p)\widehat d_s^\dagger(p)\ee^{\ii p\cdot x}\right],
  \label{eq:sh_dirac_field_modes}
\end{align}
where $E_p=\sqrt{\vec p^{\,2}+m^2}$ and $p^0=E_p$. The mode spinors $u_s(p)$ and $v_s(p)$ have commuting complex components. Fermionic statistics is implemented by the canonical anticommutation relations of the particle and antiparticle creation and annihilation operators $\widehat b_s$, $\widehat d_s$ and their adjoints. The field $\widehat\Psi$ is consequently an operator on a many-particle state space, even though it carries a single Dirac spinor index. No Grassmann integration is needed in this construction~\cite{Weinberg:1995mt,Srednicki:2007qs}.

The classical Dirac action can likewise be written using commuting fields:
\begin{align}
  S_{\mathrm D}[\bar\Psi,\Psi] &= \int\dd^4x\,\bar\Psi\left(\ii\gamma^\mu\partial_\mu-m\right)\Psi,
  & \bar\Psi &= \Psi^\dagger\gamma^0.
  \label{eq:sh_classical_dirac_action}
\end{align}
Varying $\Psi$ and $\bar\Psi$ independently gives the Dirac equation and its adjoint. The row-by-column matrix multiplication in the action already contains the invariant spinor pairing. At quantisation, however, the equation and the action alone do not supply the required statistics. We must impose the fermionic operator algebra, while the mode spinors can remain ordinary complex quantities. Alternatively, one can introduce Grassmann-odd classical fields and a graded Hamiltonian formulation before quantisation~\cite{Dvornikov:2012ah}. Grassmann variables therefore also have uses outside functional integration, although this alternative classical formulation is unnecessary for the construction just described.

It is in the standard fermionic functional-integral formulation that the integration variables themselves must be Grassmann-odd to reproduce the anticommuting operator theory. For example, the free vacuum functional is represented formally as
\begin{align}
  Z_{\mathrm D} &= \int\mathcal D\bar\Psi\,\mathcal D\Psi\,\ee^{\ii S_{\mathrm D}[\bar\Psi,\Psi]}.
  \label{eq:sh_dirac_grassmann_integral}
\end{align}
Here $\Psi$ and $\bar\Psi$ are independent Grassmann integration variables. They are dummy variables and do not remain as arguments of physical component amplitudes or observable expectation values. Generating functionals may still depend on external Grassmann sources, which are differentiated and then set to zero when extracting these quantities. Their anticommutativity nevertheless has consequences that survive integration, including the fermionic exchange signs and the minus sign for a closed fermion loop. Replacing them by commuting integration variables with the same action would not reproduce the same quantum theory~\cite{Srednicki:2007qs}.

For our purposes, the helicity variables introduced below are ordinary commuting complex numbers that encode momentum and polarisation data. Their contractions use the invariant antisymmetric product already described, including when the external particles are fermions. The tensor $\varepsilon^{\alpha\beta}$ remains antisymmetric in all these formulations. With Grassmann-odd components, an additional exchange sign makes the contracted expression symmetric under exchanging its two spinor arguments. That change concerns the algebra of the components and does not replace the invariant tensor. We will use commuting helicity variables and account for fermionic statistics through the states and scattering amplitudes~\cite{Srednicki:2007qs,Arkani-Hamed:2017jhn}.

Four-momenta $p^\mu$ transform in the vector representation:
\begin{align}
  \delta p^\mu & = \cfrac{\ii}{2} \, \omega^{\alpha\beta} \left( M_{\alpha\beta} \right)^\mu{}_\nu p^\nu \,, & \delta p_\mu & = \cfrac{\ii}{2} \, \omega^{\alpha\beta} \left( M_{\alpha\beta} \right)_\mu{}^\nu p_\nu\, .
\end{align}
Consequently, we can construct objects from the components of a four-vector that transform as bispinors:
\begin{align}
  p_{\alpha\dot\alpha} &\overset{\text{def}}{=} p^\mu (\sigma_\mu)_{\alpha\dot\alpha} \, , & \bar{p}^{\dot\alpha\alpha} &\overset{\text{def}}{=} p_\mu (\bar\sigma^\mu)^{\dot\alpha\alpha} \, .
\end{align}
For real $p^\mu$, this is a one-to-one map between real four-vectors and Hermitian two-by-two matrices. General complex two-by-two matrices correspond instead to complexified four-vectors.

Most importantly, for real four-vectors the matrices $p_{\alpha\dot\alpha}$ and $\bar{p}^{\dot\alpha\alpha}$ are Hermitian and have two real eigenvalues, counted with multiplicity, together with a complete orthonormal basis of eigenvectors. If both eigenvalues are zero, then the whole matrix vanishes. For a non-zero real four-vector, we therefore have two cases: both eigenvalues are non-zero, or exactly one eigenvalue is zero. These cases are immediately connected with physics through the determinant, which is the product of the two eigenvalues. One can check that
\begin{align}
  \det p_{\alpha\dot\alpha} &= \det\bar p^{\dot\alpha\alpha}=p_\mu p^\mu\equiv p^2.
  \label{eq:sh_momentum_determinant}
\end{align}
To interpret these cases as particle momenta, we restrict to real positive-energy momenta on a physical mass shell, $p^2=m^2\geq0$. For a massive particle, both eigenvalues are non-zero and the momentum matrix has rank two. For a massless particle with non-zero momentum, exactly one eigenvalue vanishes and the matrix has rank one. Both matrices still have two independent eigenvectors. The distinction is the number of non-zero eigenvalues, not the disappearance of the eigenvector belonging to the zero eigenvalue.

We can now construct helicity variables by asking how to factorise the momentum matrix into spinors and what freedom remains in that factorisation. The spectral theorem provides a direct route using ordinary two-dimensional linear algebra. For a real positive-energy massive momentum, the Hermitian matrix $p$ is positive definite. Its eigenvalues are $p^0\pm\lvert\vec p\rvert>0$, so an orthonormal eigenbasis gives
\begin{align}
  p &= r_1 e_1 \otimes e_1^\dagger+r_2 e_2 \otimes e_2^\dagger,
  & e_I^\dagger e_J &= \delta_{IJ},
  & r_1r_2 &= m^2.
  \label{eq:sh_spectral_decomposition}
\end{align}
Absorbing the square roots of the eigenvalues into the two eigenvectors gives the columns
\begin{align}
  \lambda^I &\overset{\text{def}}{=} \sqrt{r_I}\,e_I,
  & p &= \sum_{I=1}^2\lambda^I \otimes (\lambda^I)^\dagger.
  \label{eq:sh_massive_factorisation}
\end{align}
Here $I=1,2$ labels the columns, with no sum in the definition of $\lambda^I$. The eigenbasis gives one way to construct them. Any pair of columns satisfying \eqref{eq:sh_massive_factorisation} gives the same momentum, even if the columns are no longer orthogonal eigenvectors~\cite{Arkani-Hamed:2017jhn}.

To suppress the spinor indices, we use angle and square bras and kets. Their index-free notation and indexed components are related by
\begin{align}
  \begin{split}
    \spket{p^I} &\leftrightarrow (\spket{p^I})_\alpha \overset{\text{def}}{=} \lambda^I_\alpha, \\
    \spbra{p^I} &\leftrightarrow (\spbra{p^I})^\alpha \overset{\text{def}}{=} \varepsilon^{\beta\alpha}\lambda^I_\beta,\\
    \sqbra{p_I} &\leftrightarrow (\sqbra{p_I})_{\dot\alpha} \overset{\text{def}}{=} \widetilde\lambda_{\dot\alpha I},\\
    \sqket{p_I} &\leftrightarrow (\sqket{p_I})^{\dot\alpha} \overset{\text{def}}{=} \varepsilon^{\dot\beta\dot\alpha}\widetilde\lambda_{\dot\beta I}.
  \end{split}
  \label{eq:sh_bracket_dictionary}
\end{align}
We use the indexed and index-free forms interchangeably. We shall normally suppress spinor indices, displaying them when needed to compare transformation laws or clarify contractions. The order of the indices on $\varepsilon$ in \eqref{eq:sh_bracket_dictionary} ensures that an angle bra acting on an angle ket reproduces the antisymmetric product defined earlier:
\begin{align}
  \spaa{p^I}{q^J} &\overset{\text{def}}{=} \spbra{p^I}\spket{q^J}=\varepsilon^{\alpha\beta}\lambda^I_\alpha(p)\lambda^J_\beta(q).
  \label{eq:sh_angle_contraction}
\end{align}
Here the arguments distinguish spinors belonging to momenta $p$ and $q$. These bras and kets are two-component rows and columns, not quantum states in a Hilbert space. For the real positive-energy momenta considered here, $\widetilde\lambda_{\dot\alpha I}=(\lambda^I_\alpha)^*$, with complex conjugation converting an undotted index into a dotted one. Hermitian conjugation therefore exchanges the angle and square notations:
\begin{align}
  (\spket{p^I})^\dagger &= \sqbra{p_I},
  & (\spbra{p^I})^\dagger &= \sqket{p_I}.
  \label{eq:sh_bracket_conjugation}
\end{align}
In particular, the angle bra is obtained from the angle ket using the antisymmetric tensor, not Hermitian conjugation. In this notation, the momentum factorisation becomes
\begin{align}
  p &= \sum_{I=1}^2\spket{p^I}\sqbra{p_I},
  & p_{\alpha\dot\alpha} &= \sum_{I=1}^2\lambda^I_\alpha\widetilde\lambda_{\dot\alpha I}.
  \label{eq:sh_massive_bracket_notation}
\end{align}
A ket followed by a bra denotes the outer product used in \eqref{eq:sh_massive_factorisation}. Collecting the two angle kets as columns defines the two-by-two matrix $L$:
\begin{align}
  L &\overset{\text{def}}{=} \begin{pmatrix}\spket{p^1} & \spket{p^2}\end{pmatrix},
  & L_\alpha{}^I &= \lambda^I_\alpha,
  & p &= LL^\dagger.
  \label{eq:sh_factor_matrix}
\end{align}
For $m>0$ the matrix $L$ is invertible and $\det p=\lvert\det L\rvert^2=m^2$. We choose the phases of its columns so that $\det L=m$. A change of spin basis then acts by $L\mapsto LU$ with $U\in\mathrm{SU}(2)$, as shown in \eqref{eq:sh_massive_little_group}. It mixes the column labels $I$, leaving the Lorentz spinor index $\alpha$ free. For a massive spin-$\tfrac12$ external particle, $I$ is the spin index carried by its leg of the scattering amplitude.

The transformation law follows directly from the factorisation. Let $A\in\mathrm{SL}(2,\mathbb C)$ be the undotted Weyl matrix representing a proper orthochronous Lorentz transformation $\Lambda$:
\begin{align}
  p &\mapsto ApA^\dagger,
  & L &\mapsto AL,
  & A &= 1+\cfrac{\ii}{2} \, \omega^{\mu\nu}\Sigma_{\mu\nu}+\Order{\omega^2}.
  \label{eq:sh_factor_lorentz_action}
\end{align}
Indeed, $(AL)(AL)^\dagger=ApA^\dagger$, and $\det A=1$ preserves the convention $\det L=m$. Displaying the spinor indices makes the relation between the vector, bispinor, and helicity-spinor transformations explicit:
\begin{align}
  \begin{split}
    \delta p^\mu &= \cfrac{\ii}{2} \, \omega^{\rho\sigma}(M_{\rho\sigma})^\mu{}_\nu p^\nu \, , \\
    \delta(p)_{\alpha\dot\alpha} &= \cfrac{\ii}{2} \, \omega^{\rho\sigma}\left[(\Sigma_{\rho\sigma})_\alpha{}^\beta p_{\beta\dot\alpha}-p_{\alpha\dot\beta}(\overline\Sigma_{\rho\sigma})^{\dot\beta}{}_{\dot\alpha}\right], \\
    \delta(\spket{p^I})_\alpha &= \cfrac{\ii}{2} \, \omega^{\rho\sigma}(\Sigma_{\rho\sigma})_\alpha{}^\beta(\spket{p^I})_\beta, \\
    \delta(\sqbra{p_I})_{\dot\alpha} &= -\cfrac{\ii}{2} \, \omega^{\rho\sigma}(\sqbra{p_I})_{\dot\beta}(\overline\Sigma_{\rho\sigma})^{\dot\beta}{}_{\dot\alpha}.
  \end{split}
  \label{eq:sh_indexed_lorentz_infinitesimal}
\end{align}
Here $\delta$ denotes the same infinitesimal Lorentz variation in every line. The bispinor law follows either by contracting the vector variation with $\sigma_\mu$ or by varying the two factors in \eqref{eq:sh_massive_bracket_notation}. In the index-free notation that we shall normally use, the last two laws read
\begin{align}
  \delta_\omega\spket{p^I} &= \cfrac{\ii}{2} \, \omega^{\mu\nu}\Sigma_{\mu\nu}\spket{p^I},
  & \delta_\omega\sqbra{p_I} &= -\cfrac{\ii}{2} \, \omega^{\mu\nu}\sqbra{p_I}\overline\Sigma_{\mu\nu}.
  \label{eq:sh_factor_lorentz_infinitesimal}
\end{align}
The sign in the square-bra law follows from $\Sigma_{\mu\nu}^\dagger=\overline\Sigma_{\mu\nu}$ for real Lorentz parameters. A Lorentz transformation acts on $p$ by congruence, rather than by a general similarity transformation. Its eigenvectors therefore need not transform into eigenvectors. The factorisation remains valid without this additional requirement, which is why the factors provide the useful variables.

The massless construction follows by reducing the rank. Along a limit with non-zero final momentum, one eigenvalue tends to zero and the other tends to $2p^0$. In the spectral choice of columns, one column consequently vanishes and the remaining one gives
\begin{align}
  p &= \lambda\lambda^\dagger=\spket{p}\sqbra{p},
  & p_{\alpha\dot\alpha} &= \lambda_\alpha\widetilde\lambda_{\dot\alpha}.
  \label{eq:sh_massless_factorisation}
\end{align}
The Lorentz laws \eqref{eq:sh_factor_lorentz_infinitesimal} apply with the label $I$ omitted. This rank reduction describes the momentum variables. A smooth massless limit of an interacting theory requires separate dynamical conditions. The kernel equations now follow as consequences of the factorisation. The sigma-matrix identity $\bar p\,p=p\,\bar p=p^2 1$ and antisymmetry of the spinor contraction give
\begin{align}
  \bar p^{\dot\alpha\alpha}\lambda_\alpha &= 0,
  & p_{\alpha\dot\alpha}(\sqket{p})^{\dot\alpha} &= 0.
  \label{eq:sh_massless_kernel_equations}
\end{align}
There is therefore no need to solve two independent eigenvector problems to obtain the massless variables~\cite{Cheung:2017pzi}.

The remaining freedom in these factorisations exposes the little group. By definition, the little group of a momentum consists of Lorentz transformations that leave that momentum fixed. In the spinor representation, its elements $W$ satisfy $WpW^\dagger=p$. For a massive momentum, a change of columns
\begin{align}
  L &\mapsto LU,
  & UU^\dagger &=1,
  & \det U &=1
  \label{eq:sh_massive_little_group}
\end{align}
leaves both $p=LL^\dagger$ and $\det L=m$ unchanged. Without the determinant convention the freedom would be $\mathrm U(2)$. With it, the freedom is $\mathrm{SU}(2)$. Its relation to the Lorentz little group is explicit:
\begin{align}
  W_p(U) &\overset{\text{def}}{=} LUL^{-1},
  & W_p(U)pW_p(U)^\dagger &=p,
  & W_p(U)L &=LU.
  \label{eq:sh_massive_stabiliser}
\end{align}
Conversely, any $W$ in the stabiliser gives $U=L^{-1}WL\in\mathrm{SU}(2)$. At rest one can choose $L=\sqrt m\,1$, so this is the familiar spinorial representation of spatial rotations. The label $I$ is therefore a little-group index, distinct from the Lorentz spinor index~\cite{Weinberg:1995mt,Arkani-Hamed:2017jhn}.

Which tensors can we use to contract these column labels? Unitarity preserves the Hermitian inner product of two doublets, $\sum_I (v^I)^* w^I$. To contract two doublets without complex conjugation, we use the antisymmetric tensor $\varepsilon_{IJ}$. In our right-action convention $v^I\mapsto v^K U_K{}^I$, its invariance follows directly from $\det U=1$,
\begin{align}
  U_K{}^I U_L{}^J\varepsilon_{IJ}
  &= (\det U)\varepsilon_{KL}=\varepsilon_{KL}.
  \label{eq:sh_little_group_invariant}
\end{align}
For the independent little-group indices we likewise choose $\varepsilon_{12}=1$ and use its inverse, with $\varepsilon^{12}=-1$, to raise indices. Thus $v_I=\varepsilon_{IJ}v^J$ and $v^I=\varepsilon^{IJ}v_J$. In particular, we can raise the little-group index on a square bra, $\sqbra{p^I}=\varepsilon^{IJ}\sqbra{p_J}$, leaving its dotted Lorentz index untouched.

Using the Pauli matrices on the two column labels, write $U=1+\ii\,\theta_i\sigma_i^{(3)}/2+\Order{\theta^2}$, with real parameters~$\theta_i$. The finite and infinitesimal actions on the individual factors are
\begin{align}
  \spket{p^I} &\mapsto \spket{p^J}U_J{}^I, & \sqbra{p_I} &\mapsto (U^{-1})_I{}^J\sqbra{p_J},  \label{eq:sh_massive_little_group_factors}\\
  \delta_\theta\spket{p^I} &= \cfrac{\ii}{2} \, \theta_i\spket{p^J}(\sigma_i^{(3)})_J{}^I,
  & \delta_\theta\sqbra{p_I} &= -\cfrac{\ii}{2} \,\theta_i(\sigma_i^{(3)})_I{}^J\sqbra{p_J}.
  \label{eq:sh_massive_little_group_infinitesimal}
\end{align}
The matrix indices on $U$ and $\sigma_i^{(3)}$ are written in their row-column order, as required by the right action on $L$. The opposite actions on the two factors cancel in $\delta_\theta p$. Lorentz transformations act on the spinor components and generally change the momentum, while these changes of the spin basis act on the column labels at fixed momentum. Once a particular prescription $L(p)$ has been chosen for each momentum, both actions appear together:
\begin{align}
  A L(p) &= L(\Lambda p)\,C(A,p),
  & C(A,p) &\overset{\text{def}}{=} L(\Lambda p)^{-1}A L(p)\in\mathrm{SU}(2).
  \label{eq:sh_wigner_compensator}
\end{align}
The matrix $C(A,p)$ accounts for the difference between the transformed spin basis and the basis prescribed at the transformed momentum. This explains why fixing an explicit formula for the spinors does not remove the little-group action~\cite{Arkani-Hamed:2017jhn}.

To see the helicity variables explicitly, consider a real positive-energy four-momentum in an arbitrary frame. Write $p=\lvert\vec p\rvert>0$ for the magnitude of the three-momentum and let $\theta$ and $\varphi$ be its polar and azimuthal angles. With our convention $p_{\alpha\dot\alpha}=p^\mu(\sigma_\mu)_{\alpha\dot\alpha}$, the four-vector and its momentum matrix are
\begin{align}
  \begin{split}
    p^\mu &= (E,p\sin\theta\cos\varphi,p\sin\theta\sin\varphi,p\cos\theta), \\
    (p)_{\alpha\dot\alpha} &=
    \begin{pmatrix}
      E-p\cos\theta & -p\sin\theta\,\ee^{-\ii\varphi}\\
      -p\sin\theta\,\ee^{\ii\varphi} & E+p\cos\theta
    \end{pmatrix}.
  \end{split}
  \label{eq:sh_angular_momentum_matrix}
\end{align}
For a massless particle, $E=p$. The half-angle identities give the outer product and its two factors,
\begin{align}
  (p)_{\alpha\dot\alpha} &= 2p
  \begin{pmatrix}
    \sin^2(\theta/2) & -\sin(\theta/2)\cos(\theta/2)\,\ee^{-\ii\varphi}\\
    -\sin(\theta/2)\cos(\theta/2)\,\ee^{\ii\varphi} & \cos^2(\theta/2)
  \end{pmatrix}
  = \bigl(\spket{p}\sqbra{p}\bigr)_{\alpha\dot\alpha},
  \notag\\
  \spket{p} &= \sqrt{2p}\begin{pmatrix}-\sin(\theta/2)\,\ee^{-\ii\varphi}\\ \cos(\theta/2)\end{pmatrix},
  \qquad
  \sqbra{p} = \sqrt{2p}\begin{pmatrix}-\sin(\theta/2)\,\ee^{\ii\varphi} & \cos(\theta/2)\end{pmatrix}.
  \label{eq:sh_angular_massless_spinors}
\end{align}
Any choice of phase for the ket gives the same momentum, since the square bra carries the conjugate phase.

For a massive particle, $E=\sqrt{p^2+m^2}$ and both eigenvalues $E-p$ and $E+p$ are positive. Taking the spin axis along $\vec p$, we can choose the two columns to be
\begin{align}
  \spket{p^1} &= \sqrt{E-p}\begin{pmatrix}\cos(\theta/2)\\ \sin(\theta/2)\,\ee^{\ii\varphi}\end{pmatrix},
  &
  \spket{p^2} &= \sqrt{E+p}\begin{pmatrix}-\sin(\theta/2)\,\ee^{-\ii\varphi}\\ \cos(\theta/2)\end{pmatrix}.
  \label{eq:sh_angular_massive_spinors}
\end{align}
The corresponding square bras are $\sqbra{p_I}=(\spket{p^I})^\dagger$. The two unit columns obtained by removing the square roots have spin projections $+1/2$ and $-1/2$ along $\vec p$, respectively. Their weighted outer products sum to \eqref{eq:sh_angular_momentum_matrix}, and the matrix $L$ formed from the two kets has $\det L=\sqrt{(E-p)(E+p)}=m$. This gives an explicit choice of spin basis within the freedom $L\mapsto LU$ of \eqref{eq:sh_massive_little_group}~\cite{Arkani-Hamed:2017jhn}.

At fixed $\vec p$, the limit $m\to0$ sends $\sqrt{E-p}=m/\sqrt{E+p}$ to zero. The first column vanishes and the second becomes precisely the massless ket in \eqref{eq:sh_angular_massless_spinors}, with the same phase. To see how the full massless little group acts on this ket, set $\theta=0$. The momentum then points along the positive third axis, $k^\mu=(E,0,0,E)$, and its stabiliser has the following spinor representation:
\begin{align}
  k &= \begin{pmatrix}0&0\\0&2E\end{pmatrix},
    & \spket{k} &= \sqrt{2E}\begin{pmatrix}0\\1\end{pmatrix},
      & W(\chi,z) &= \begin{pmatrix}\ee^{\ii\chi/2}&0\\z&\ee^{-\ii\chi/2}\end{pmatrix},
      \label{eq:sh_massless_stabiliser}
\end{align}
where $\chi$ parametrises rotations about the momentum axis and $z$ is complex. These matrices have unit determinant and satisfy $WkW^\dagger=k$. They form the double cover of $\mathrm{ISO}(2)$, the group of rotations and translations in a plane. The real and imaginary parts of $z$ parametrise the null rotations, which play the role of the two translations. Acting on the factors gives
\begin{align}
  \spket{k} &\mapsto \ee^{-\ii\chi/2}\spket{k},
  & \sqbra{k} &\mapsto \ee^{\ii\chi/2}\sqbra{k}.
  \label{eq:sh_massless_rotation_action}
\end{align}
The parameter $z$ drops out. After transporting the reference spinors to a general null momentum, the infinitesimal little-group laws are therefore
\begin{align}
  \delta_\chi\spket{p} &= -\cfrac{\ii}{2}\chi\spket{p},
  & \delta_\chi\sqbra{p} &= \cfrac{\ii}{2}\chi\sqbra{p},
  \label{eq:sh_massless_little_group_infinitesimal}\\
  \delta_z\spket{p} &=0,
  & \delta_z\sqbra{p} &=0.
  \notag
\end{align}
The rotation sign agrees with \eqref{eq:spatial_angular_momentum}: in the undotted Weyl representation $J_i^{(3)}=\sigma_i^{(3)}/2$, and the displayed column at $k$ has spin projection $-1/2$. For the ordinary finite-helicity particle representations considered here, the null rotations also act trivially on physical states. Their non-trivial action would require the continuous-spin representations discussed earlier. Thus the phase is the part of the massless little group relevant to the present amplitudes~\cite{Weinberg:1995mt,Cheung:2017pzi}.

Scattering amplitudes are also studied at complex momenta. The factorisation $p_{\alpha\dot\alpha}=\lambda_\alpha\widetilde\lambda_{\dot\alpha}$ still holds for a non-zero rank-one matrix, but the two factors are then independent and no Hermitian-conjugation condition is imposed. The phase freedom extends to
\begin{align}
  \spket{p} &\mapsto t\spket{p},
  & \sqbra{p} &\mapsto t^{-1}\sqbra{p},
  & t &\in\mathbb C\setminus\{0\}.
  \label{eq:sh_complex_massless_scaling}
\end{align}
For $t=1+\rho+\Order{\rho^2}$ this gives $\delta_\rho\spket{p}=\rho\spket{p}$ and $\delta_\rho\sqbra{p}=-\rho\sqbra{p}$. The real-momentum rotation is recovered with $\rho=-\ii\chi/2$. Similarly, at complex massive momenta the dotted and undotted factors are independent, and fixing both determinants to $m$ gives the complexified little-group freedom $\mathrm{SL}(2,\mathbb C)$ in place of $\mathrm{SU}(2)$~\cite{Arkani-Hamed:2017jhn}. This complexification is useful for analysing amplitudes and does not change the physical little groups on real momenta.

Table~\ref{tab:sh_spinor_identities} collects the spinor identities for real momenta in the notation of \eqref{eq:sh_bracket_dictionary}, following Section~2 of Ochirov~\cite{Ochirov:2018uyq}.
\begin{table}[!ht]
  \centering
  \caption{Spinor-helicity identities for real positive-energy momenta in four dimensions. In the massive column $\det L=m$, and the little-group tensors obey $\varepsilon_{12}=1$ and $\varepsilon^{12}=-1$. The spin-basis transformations have $\lvert t\rvert=1$ and $U\in\mathrm{SU}(2)$.}
  \label{tab:sh_spinor_identities}
  \small
  \renewcommand{\arraystretch}{1.55}
  \begin{tabular}{@{}lll@{}}
    \hline
    Relation & Massless & Massive \\
    \hline
    $p_{\alpha\dot\alpha}$ &
    $(\spket{p})_\alpha(\sqbra{p})_{\dot\alpha}$ &
    $(\spket{p^I})_\alpha(\sqbra{p_I})_{\dot\alpha}$ \\
    $\bar p^{\dot\alpha\alpha}$ &
    $(\sqket{p})^{\dot\alpha}(\spbra{p})^\alpha$ &
    $(\sqket{p_I})^{\dot\alpha}(\spbra{p^I})^\alpha$ \\
    Angle contraction &
    $\spaa{p}{p}=(\spbra{p})^\alpha(\spket{p})_\alpha=0$ &
    $\spaa{p^I}{p^J}=(\spbra{p^I})^\alpha(\spket{p^J})_\alpha=m\varepsilon^{IJ}$ \\
    Square contraction &
    $\spbb{p}{p}=(\sqbra{p})_{\dot\alpha}(\sqket{p})^{\dot\alpha}=0$ &
    $\spbb{p_I}{p_J}=(\sqbra{p_I})_{\dot\alpha}(\sqket{p_J})^{\dot\alpha}=m\varepsilon_{IJ}$ \\
    $p$ on a square ket &
    $p_{\alpha\dot\alpha}(\sqket{p})^{\dot\alpha}=0$ &
    $p_{\alpha\dot\alpha}(\sqket{p_I})^{\dot\alpha}=-m\varepsilon_{IJ}(\spket{p^J})_\alpha$ \\
    $\bar p$ on an angle ket &
    $\bar p^{\dot\alpha\alpha}(\spket{p})_\alpha=0$ &
    $\bar p^{\dot\alpha\alpha}(\spket{p^I})_\alpha=-m\varepsilon^{IJ}(\sqket{p_J})^{\dot\alpha}$ \\
    \hline
    Angle ket at fixed $p$ &
    $(\spket{p})_\alpha\mapsto t(\spket{p})_\alpha$ &
    $(\spket{p^I})_\alpha\mapsto(\spket{p^J})_\alpha U_J{}^I$ \\
    Square bra at fixed $p$ &
    $(\sqbra{p})_{\dot\alpha}\mapsto t^{-1}(\sqbra{p})_{\dot\alpha}$ &
    $(\sqbra{p_I})_{\dot\alpha}\mapsto(U^{-1})_I{}^J(\sqbra{p_J})_{\dot\alpha}$ \\
    \hline
  \end{tabular}
\end{table}
Consider, for example, the action of $p$ on the first massive square ket. Contracting the dotted index gives a square bracket,
\begin{align}
  p_{\alpha\dot\alpha}(\sqket{p_1})^{\dot\alpha} &= (\spket{p^J})_\alpha\,\spbb{p_J}{p_1}  = (\spket{p^2})_\alpha\,\spbb{p_2}{p_1}  = -m(\spket{p^2})_\alpha .
\end{align}
Antisymmetry sets the $J=1$ term to zero and gives $\spbb{p_2}{p_1}=-m$. Suppressing the surviving undotted index, we read the result as $p\sqket{p_1}=-m\spket{p^2}$.

The relevance to interactions is now direct. A scattering amplitude carries the spin labels of every external particle, so it must transform consistently when the spin basis is changed independently on each leg. Recall the familiar rule for a Lorentz tensor, $T^{\mu\nu}\mapsto\Lambda^\mu{}_\rho\Lambda^\nu{}_\sigma T^{\rho\sigma}$. Each free index receives one transformation matrix. We have already seen this rule at work in $L_\alpha{}^I$. A Lorentz transformation acts on its row index $\alpha$ through $L\mapsto AL$, and a change of spin basis at fixed momentum acts on its column label $I$ through $L\mapsto LU$.

We can follow the column label into a scattering amplitude by changing the polarisation of a single external particle. Fix all momenta and all spin labels except that of one massive spin-$\tfrac12$ particle. The two basis polarisations on this leg give two amplitude components, $\mathcal A^1$ and $\mathcal A^2$. In our upper-index convention the external wavefunction carries $I$ and enters the amplitude linearly. Replacing it by a linear combination of the two wavefunctions therefore gives the same linear combination of the two amplitudes, $\mathcal A^I\mapsto\mathcal A^J U_J{}^I$. The Lorentz spinor indices have been contracted in forming the amplitude. The free index $I$ still tells us which polarisation was chosen.

For one massive spin-one particle, consider a tensor with two such indices. The antisymmetric part is proportional to the invariant tensor $\varepsilon^{IJ}$ and hence carries spin zero. The symmetric part carries spin one. To see its three polarisations, choose a basis in which $1$ and $2$ have spin projections $+\tfrac12$ and $-\tfrac12$ along the chosen axis. The projections add, so $\mathcal A^{11}$, $\mathcal A^{12}=\mathcal A^{21}$, and $\mathcal A^{22}$ have projections $+1$, $0$, and $-1$, respectively. Both indices refer to this one external particle. A change of its spin basis acts on each index with the same matrix,
\begin{align}
  \mathcal A^{IJ} &\mapsto \mathcal A^{KL}U_K{}^I U_L{}^J . 
\end{align}
The spin-$s$ representation of $\mathrm{SU}(2)$ is realised by a totally symmetric tensor with $2s$ fundamental indices~\cite{Arkani-Hamed:2017jhn}. Symmetry makes a component depend only on the number $k$ of indices equal to $2$. Its spin projection is $s-k$, so $k=0,\ldots,2s$ labels the $2s+1$ polarisations. The finite transformation contains one factor of $U$ for each of the $2s$ indices. Expanding the product to first order gives one generator acting on each index in turn,
\begin{align}
  \delta_\theta\mathcal A^{I_1\cdots I_{2s}}
  &= \cfrac{\ii}{2}\theta_i\sum_{r=1}^{2s}(\sigma_i^{(3)})_J{}^{I_r}\mathcal A^{I_1\cdots I_{r-1}J I_{r+1}\cdots I_{2s}}.
  \label{eq:sh_massive_amplitude_covariance}
\end{align}
All other external labels are suppressed here. For a massless leg of fixed helicity $h$, the physical little-group representation is one-dimensional. A change of basis acts on the amplitude by a single factor, which in the all-outgoing convention gives
\begin{align}
  \mathcal A(t\lambda,t^{-1}\widetilde\lambda,\ldots)
  &= t^{-2h}\mathcal A(\lambda,\widetilde\lambda,\ldots),
  \label{eq:sh_massless_amplitude_weight}\\
  \left(\lambda_\alpha\cfrac{\partial}{\partial\lambda_\alpha}-\widetilde\lambda_{\dot\alpha}\cfrac{\partial}{\partial\widetilde\lambda_{\dot\alpha}}\right)\mathcal A
  &= -2h\mathcal A.
  \label{eq:sh_massless_amplitude_infinitesimal}
\end{align}
The differential form follows by expanding the scaling parameter around unity, treating the complexified factors as independent. For a real rotation it gives $\delta_\chi\mathcal A=\ii h\chi\mathcal A$. Crossing to the all-outgoing convention uses analytic continuation of the momentum variables, rather than imposing the positive-energy conjugation relation on every leg. These covariance conditions constrain the possible spinor structures of an amplitude without fixing all coupling constants or contact terms. Locality, unitarity, and factorisation provide additional conditions on interactions~\cite{Conde:2016vxs,Arkani-Hamed:2017jhn,Cheung:2017pzi}.

In a Feynman loop calculation we integrate over internal momenta, including values away from the mass shell. Unitarity relates the discontinuity across a physical cut to scattering amplitudes in which the intermediate particles are on shell~\cite{Cutkosky:1960sp,Bern:1994cg}. How much scattering can we predict once we specify which particles exist and how a few of them interact? We supply the species, their masses and their spins or helicities. Their Poincar\'e representations then fix how an amplitude transforms on each external leg, as expressed by \eqref{eq:sh_massive_amplitude_covariance}--\eqref{eq:sh_massless_amplitude_infinitesimal}. We can impose these conditions on tree amplitudes before choosing fields to describe the interactions.

At tree level it will be useful to continue the external momenta to complex values. Suppose we know $f(x)=x^2$ on a real interval. Both $z^2$ and $z\bar z$ agree with these values. Requiring the extension to be holomorphic singles out $z^2$, since the derivatives along the real interval already fix every coefficient of its Taylor series. At a regular kinematic point, we can likewise continue a tree amplitude in its independent on-shell variables. The external momenta may take complex values while still satisfying momentum conservation and $p_i^2=m_i^2$ on every leg.

Taking an external leg off shell introduces a new independent variable, its virtuality $w=p_i^2-m_i^2$. To see the difference, suppose we already know $F(z,0)=z^2$ for every complex $z$. Every function $F(z,w)=z^2+wH(z,w)$, with $H$ holomorphic, agrees with everything we know at $w=0$. The scalar field redefinition in \eqref{eq:field_redefinition_cancellation} gives a concrete example. It changes the four-point vertex by a term proportional to $\sum_{r=1}^4(k_r^2-m^2)$, which vanishes for complex as well as real on-shell momenta.

We begin with three particles of masses $m_1,m_2,m_3$. Their outgoing momenta obey $k_i^2=m_i^2$ and $k_1+k_2=-k_3$, so
\begin{align}
  2k_1\cdot k_2 &=(k_1+k_2)^2-m_1^2-m_2^2=m_3^2-m_1^2-m_2^2 .
\end{align}
Together with its cyclic versions, this fixes every scalar product of the momenta. At fixed masses there is no independent collision energy or scattering angle. We can therefore classify the remaining spin dependence by asking which spinor structures transform correctly on all three legs~\cite{Arkani-Hamed:2017jhn}. For real momenta an on-shell lepton cannot emit a photon of non-zero energy and retain its mass. Three real massless momenta that sum to zero are collinear. Complex on-shell momenta admit non-trivial three-particle kinematics in both cases. The resulting amplitudes enter the pole residues of higher-point scattering.

We take all momenta as outgoing and write $\mathcal M_n^{\mathrm{out}}$ for the invariant amplitude of \eqref{eq:invariant_amplitude} continued to these kinematics, with the momentum-conserving delta function removed. For the on-shell calculation we choose one phase $\ii$ per outgoing leg and write $\mathcal A_n=\ii^{\,n}\mathcal M_n^{\mathrm{out}}$. This convention fixes the signs when we join two amplitudes at a pole.

First consider an electron--positron pair and a photon. Denote the outgoing lepton momenta by $k_1,k_2$ and the photon momentum by $P$, so $k_1+k_2+P=0$. A number in a bracket denotes the spinor of that leg. The bracket $\spaa{1}{2}$ carries one free little-group index for each massive lepton. For a positive-helicity photon we still need a factor of weight $t_P^{-2}$ under $\spket{P}\mapsto t_P\spket{P}$. Since $k_2^2=k_1^2=m_e^2$ and $P^2=0$, momentum conservation gives $k_1\cdot P=0$. Consequently $\spbra{P}k_1\sqket{P}=0$. Two non-zero spinors in two dimensions with vanishing antisymmetric contraction are proportional. We define $x_{12}$ by that proportionality and apply $\bar k_1 k_1=m_e^2\,1$ to obtain the second relation,
\begin{align}
  k_1\sqket{P} &= m_e x_{12}\spket{P},
  & \bar k_1\spket{P} &= m_e x_{12}^{-1}\sqket{P}.
  \label{eq:sh_lepton_photon_x}
\end{align}
Since $\sqket{P}\mapsto t_P^{-1}\sqket{P}$, the first equation gives $x_{12}\mapsto t_P^{-2}x_{12}$. The inverse factor supplies the opposite photon helicity. With a choice of external phases, the parity-preserving minimal electron amplitudes are~\cite{Arkani-Hamed:2017jhn,Ema:2024vww}
\begin{align}
  \mathcal A_3(1,2,P^+) &= \sqrt{2}\,q_e\,x_{12}\spaa{1}{2},
  & \mathcal A_3(1,2,P^-) &= \sqrt{2}\,q_e\,x_{12}^{-1}\spbb{1}{2}.
  \label{eq:sh_lepton_minimal_vertices}
\end{align}
Little-group covariance would also allow $x_{12}^2\spaa{1}{P}\spaa{P}{2}/m_e$ in the positive-helicity amplitude. It has the same spin indices, photon weight and mass dimension, and together with its parity partner carries an independent dipole coefficient. We choose minimal coupling by setting the dipole coefficient to zero at this order, leaving $q_e$ as an independent input. The replacements $(m_e,q_e)\mapsto(m_\mu,q_\mu)$ give the corresponding muon amplitudes.

In the three-gluon amplitude each leg carries helicity $+1$ or $-1$ and a colour index. We expand the tree amplitude in traces of colour generators and denote the coefficients by $A_n$, the colour-ordered partial amplitudes in the same external-state phase convention as $\mathcal A_n$~\cite{Mangano:1987xk}. We take the parity-preserving interaction with dimensionless coupling $g_s$ in four dimensions. Momentum conservation gives $\spaa{i}{j}\spbb{j}{i}=0$ for every pair. At generic complex three-particle kinematics either all the square brackets vanish or all the angle brackets vanish. On the angle branch, the weights of $(1^-,2^-,3^+)$ are $t_1^2t_2^2t_3^{-2}$. The reciprocal $1/(\spaa{2}{3}\spaa{3}{1})$ supplies the factor $t_3^{-2}$ and carries weight $t_1^{-1}t_2^{-1}$ on the other legs. To obtain their required weights, the numerator must supply $t_1^3t_2^3$, which fixes it to $\spaa{1}{2}^3$. The quotient has mass dimension one, as required for a three-particle amplitude. Together with the parity partner on the square branch we obtain
\begin{align}
  A_3(1^-,2^-,3^+) &= g_s\,\cfrac{\spaa{1}{2}^3}{\spaa{2}{3}\spaa{3}{1}},
  & A_3(1^+,2^+,3^-) &= g_s\,\cfrac{\spbb{1}{2}^3}{\spbb{2}{3}\spbb{3}{1}} .
  \label{eq:sh_three_gluons}
\end{align}
An all-positive amplitude would require $\spbb{1}{2}\spbb{2}{3}\spbb{3}{1}$, whose coefficient has mass dimension $-2$. The all-negative case follows by parity. Both lie outside the dimensionless interaction under consideration. The first amplitude in \eqref{eq:sh_three_gluons} changes sign when the two negative-helicity gluons are exchanged. Bose symmetry requires the colour factor to change sign as well. With cyclic relabelling this gives the antisymmetric cubic colour tensor $f^{a_1a_2a_3}$~\cite{Benincasa:2007xk,Cheung:2017pzi}.

What new freedom appears when we add a fourth particle? The collision energy and scattering angle can now vary independently, giving two kinematic invariants $s$ and $t$. Multiplying an allowed spinor structure by any scalar function of $s$ and $t$ preserves its transformation on every leg. Locality and unitarity constrain that function at a tree-level exchange pole. Divide the external legs into two sets with momentum $Q$ flowing between them. A particle of mass $m$ in the spectrum can produce a pole at $Q^2=m^2$ if it couples to both sets. For a neutral scalar the pole term is
\begin{align}
  \ii\mathcal M_n^{\mathrm{out}} &\underset{Q^2\to m^2}{\sim} \bigl(\ii\mathcal M_L^{\mathrm{out}}\bigr) \cfrac{\ii}{Q^2-m^2+\ii 0} \bigl(\ii\mathcal M_R^{\mathrm{out}}\bigr) .
\end{align}
The residue of $\mathcal M_n^{\mathrm{out}}$ is therefore $-\mathcal M_L^{\mathrm{out}}\mathcal M_R^{\mathrm{out}}$. In the convention for $\mathcal A_n$ the two lower-point amplitudes count the intermediate leg twice, so their phases supply the extra factor $\ii^2=-1$. With the crossed internal wavefunctions chosen dual to one another, summing over the allowed intermediate spin states gives
\begin{align}
  \lim_{Q^2\to m^2}(Q^2-m^2)\,\mathcal A_n
  &=\sum_{\sigma}\mathcal A_L(\ldots,Q^\sigma)\,
                 \mathcal A_R(\overline{Q^\sigma},\ldots).
  \label{eq:sh_tree_factorisation}
\end{align}
Here $\overline{Q^\sigma}$ denotes the crossed internal state with outgoing momentum $-Q$. Each factor has fewer external particles, so the same rule applies recursively in every allowed channel. A local interaction first appearing at $n$ particles contributes to the physical on-shell $\mathcal A_n$ while leaving its pole residues unchanged. To reconstruct the full amplitude we must also fix this contact freedom, for example by specifying the allowed local interactions or establishing suitable behaviour under a complex momentum deformation~\cite{Cheung:2017pzi}.

Let us apply this construction to $e^-(p_1)e^+(p_2)\to\mu^-(p_3)\mu^+(p_4)$, keeping both lepton masses finite. We use free on-shell spinors for the external legs of this tree amplitude, with soft-photon dressing entering the description of asymptotic charges discussed in Section~\ref{sec:states_fields}~\cite{Kulish:1970ut}. The physical momentum carried between the pairs is $P=p_1+p_2=p_3+p_4$, with $s=P^2$. In the all-outgoing convention $k_1=-p_1$, $k_2=-p_2$, $k_3=p_3$, and $k_4=p_4$. Thus $P$ is outgoing on the electron side and $-P$ on the muon side. Each spin-$\tfrac12$ leg supplies one independent little-group index. For example, one candidate term in $\mathcal A_4^{I_1 I_2 I_3 I_4}$ is
\begin{align}
  \spaa{1}{3}\spbb{2}{4} &\equiv \spaa{k_1^{I_1}}{k_3^{I_3}}\, \varepsilon^{I_2 J_2}\varepsilon^{I_4 J_4} \spbb{k_{2J_2}}{k_{4J_4}} . 
\end{align}
The square-spinor indices have been raised so that all four free indices are upper indices. To determine which exchange contributes, we take the flavour-preserving interactions of \eqref{eq:sh_lepton_minimal_vertices} and allow only a photon to pass between the pairs. The photon couples to the electron pair on one side and to the muon pair on the other, giving a single exchange channel. Its invariant $s$ can be continued to the photon pole at $s=0$ while all four leptons remain on their mass shells.

At the pole the muon pair carries leg labels $3,4$ and its outgoing photon has momentum $-P$. The analogue of \eqref{eq:sh_lepton_photon_x} is $k_3\sqket{-P}=m_\mu x_{34}\spket{-P}$. We choose $\spket{-P}=\spket{P}$ and $\sqbra{-P}=-\sqbra{P}$. There are two physical photon helicities to sum. A photon outgoing with helicity $+1$ on the electron side crosses to an outgoing photon of helicity $-1$ on the muon side, and conversely. Thus \eqref{eq:sh_tree_factorisation} gives
\begin{align}
  \begin{split}
    \lim_{s\to0}s\,\mathcal A_4 &= \mathcal A_3(1,2,P^+)\mathcal A_3(3,4,(-P)^-) +\mathcal A_3(1,2,P^-)\mathcal A_3(3,4,(-P)^+) \\
    &= 2q_e q_\mu\left( \cfrac{x_{12}}{x_{34}}\spaa{1}{2}\spbb{3}{4} +\cfrac{x_{34}}{x_{12}}\spbb{1}{2}\spaa{3}{4}\right).
  \end{split}
  \label{eq:sh_four_lepton_residue}
\end{align}
To evaluate the sum, introduce a photon reference spinor $\spket{\xi}$ with $\spaa{\xi}{P}\ne0$. The on-shell identities in Table~\ref{tab:sh_spinor_identities} give $\spbb{1}{P}=x_{12}\spaa{1}{P}$ and $\spbb{2}{P}=-x_{12}\spaa{2}{P}$. The relative sign follows from $k_2\sqket{P}=-k_1\sqket{P}$. Antisymmetry in two spinor dimensions (the Schouten identity) then gives
\begin{align}
  \cfrac{\spaa{\xi}{1}\spbb{2}{P}+\spaa{\xi}{2}\spbb{1}{P}}{\spaa{\xi}{P}}
  &=x_{12}\,\cfrac{\spaa{\xi}{2}\spaa{1}{P}-\spaa{\xi}{1}\spaa{2}{P}}{\spaa{\xi}{P}}
   =x_{12}\spaa{1}{2}. 
\end{align}
The arbitrary reference spinor has cancelled. Reading the left-hand side as a projection onto the photon polarisation identifies the electron-pair bispinor $J_{12}=\spket{1}\sqbra{2}+\spket{2}\sqbra{1}$. Its contraction $\spbra{P}J_{12}\sqket{P}$ vanishes by the same identities, expressing current conservation. The opposite helicity supplies the other transverse projection, and the muon pair gives $J_{34}$ by relabelling. Summing the two transverse projections contracts these bispinors. Every reference-dependent term in the photon polarisation sum carries $P$ on one side and vanishes against the corresponding conserved current~\cite{Ema:2024vww}. For example, the first term from each pair gives
\begin{align}
  \bigl[\varepsilon^{\alpha\beta}(\spket{1})_\alpha(\spket{3})_\beta\bigr]
  \bigl[\varepsilon^{\dot\delta\dot\gamma}(\sqbra{2})_{\dot\gamma}(\sqbra{4})_{\dot\delta}\bigr]
  &=\spaa{1}{3}\spbb{2}{4}. 
\end{align}
Including the other three pairings gives the following numerator on the pole,
\begin{align}
  N &= 2 q_e q_\mu \left(
    \spaa{1}{3}\spbb{2}{4}+\spaa{1}{4}\spbb{2}{3}
   +\spaa{2}{3}\spbb{1}{4}+\spaa{2}{4}\spbb{1}{3}\right).
  \label{eq:sh_four_lepton_numerator}
\end{align}

How much does this residue determine at the physical energy $s\geq4m_\mu^2$? Replacing $N$ by $N+sC$, with $C$ a local four-lepton amplitude, preserves the residue and adds $C$ to the on-shell amplitude. In the continuation $F(z,w)$ the term $wH(z,w)$ vanished on the external mass shell. Here the external leptons are already on shell and $s$ can vary, so $C$ can change the measured scattering amplitude. At this order we assume that there is no independent local four-lepton interaction.

To reconstruct the amplitude we use the all-line transverse deformation of Ema et al.~\cite{Ema:2024vww}. It continues the external momenta in a complex parameter $z$, preserving their masses, total momentum and the external wavefunctions for the chosen spin components.\footnote{Write $\widehat k_i(z)=k_i+zr_i$, with $k_i\cdot r_i=r_i^2=0$ and $\sum_i r_i=0$. The transverse shift directions depend on the selected external spin components. For generic directions $(r_1+r_2)^2\ne0$, so $\widehat s(z)=(\widehat k_1+\widehat k_2)^2$ is quadratic. See Sections~2.2 and~3.1 of Ref.~\cite{Ema:2024vww}.} The two roots $z_+$ and $z_-$ of $\widehat s(z)=0$ are two values at which the same photon goes on shell. At each root the three-point computation is valid, and \eqref{eq:sh_four_lepton_numerator} gives the same $N$ because it contains only the fixed external spinors. Using three-point identities directly at physical $s$ would leave the continuation ambiguous~\cite{Lai:2023upa,Ema:2024vww}.

For minimal coupling the vertices introduce no additional momentum powers. With fixed external wavefunctions, conserved pair currents and no local four-lepton term, the exchange amplitude falls as $1/\widehat s(z)$ at large $z$. The contour integral of $\mathcal A_4(z)/z$ therefore has no contribution from infinity. Since $\widehat s(z)=s(1-z/z_+)(1-z/z_-)$, summing the two pole contributions gives
\begin{align}
  \mathcal A_4^{I_1 I_2 I_3 I_4}
  &= -\sum_{\zeta=z_+,z_-}\cfrac{N}{\zeta\,\widehat s'(\zeta)}
   = \cfrac{N}{s}.
  \label{eq:sh_four_lepton_amplitude}
\end{align}
The external particles have remained on shell throughout. At $z=0$ the exchanged momentum has the timelike virtuality $P^2=s$ of the physical experiment.

We can now compare the result with QED. At four points $\ii^4=1$, so $\mathcal A_4=\mathcal M_4^{\mathrm{out}}$. Crossing legs 1 and 2 back to the initial state turns the four bracket products in \eqref{eq:sh_four_lepton_numerator} into the Weyl components of the vector-current contraction. With the external spinors in the Dirac convention, the invariant amplitude of \eqref{eq:invariant_amplitude} is
\begin{align}
  \mathcal M &= \cfrac{q_e q_\mu}{s}
  \bigl[\bar v(p_2)\gamma^\nu u(p_1)\bigr]
  \bigl[\bar u(p_3)\gamma_\nu v(p_4)\bigr].
  \label{eq:sh_four_lepton_qed_match}
\end{align}
The masses entered as labels of the external states. The constants $q_e$ and $q_\mu$ entered independently at three particles, and this process depends only on their product. Taking $q_e=q_\mu=-e$, with $e>0$, gives the QED tree amplitude.

For a physical check, take $s\gg m_e^2,m_\mu^2$ and select $e^-_L e^+_R\to\mu^-_L\mu^+_R$, with helicities defined along each physical momentum. At leading order the surviving pairing is $\spaa{2}{3}\spbb{1}{4}$. Let $\theta$ be the angle between the incoming electron and the outgoing $\mu^-$. The positron beam points in the opposite direction, so the angle between $p_2$ and $p_3$ is $\pi-\theta$. In the massless limit each energy is $\sqrt{s}/2$. Using the physical positive-energy momenta to evaluate the bracket magnitudes gives
\begin{align}
  \lvert\spaa{2}{3}\rvert^2 &= 2p_2\cdot p_3=\cfrac{s}{2}(1+\cos\theta),
  & \lvert\spbb{1}{4}\rvert^2 &= 2p_1\cdot p_4=\cfrac{s}{2}(1+\cos\theta). 
\end{align}
Equivalently, each bracket has magnitude $\sqrt{s}\cos(\theta/2)$ by \eqref{eq:sh_angular_massless_spinors}. Inserting their product into \eqref{eq:sh_four_lepton_amplitude} gives
\begin{align}
  \lvert\mathcal M_{LR\to LR}\rvert &\longrightarrow
  \lvert q_e q_\mu\rvert(1+\cos\theta).
  \label{eq:sh_four_lepton_high_energy}
\end{align}
At backward scattering in the massless limit the outgoing muon is parallel to the incoming positron, and the outgoing antimuon is parallel to the incoming electron. Each bracket in $\spaa{2}{3}\spbb{1}{4}$ then contracts proportional spinors and vanishes. The charges set the overall normalisation, while the spinor contractions account for the zero in this helicity channel.

In reconstructing lepton scattering we assumed that there was no independent four-lepton interaction at this order. The Yang--Mills Lagrangian contains an explicit four-gluon vertex. Does it bring a new measurable coefficient into four-gluon scattering once the three-gluon coupling $g_s$ is fixed?

For four gluons, consider the coefficient $A_4(1^-,2^-,3^+,4^+)$ of the colour trace with cyclic order $(1,2,3,4)$, using the normalisation of \eqref{eq:sh_three_gluons}. An exchange channel of an ordered tree separates consecutive legs. For this ordering it can separate $1,2$ from $3,4$, or $2,3$ from $4,1$. Write $s_{ij}=(p_i+p_j)^2=\spaa{i}{j}\spbb{j}{i}$. Locality and tree factorisation then allow simple poles in $s_{12}$ and $s_{23}$. After multiplying by both factors, we must construct a local polynomial of mass dimension four. The two negative-helicity legs each require at least two angle spinors, and the two positive-helicity legs each require at least two square spinors. These eight spinors already use all four powers of mass. Antisymmetry permits only the contractions $\spaa{1}{2}^2\spbb{3}{4}^2$, so the entire kinematic freedom has reduced to a constant $C$,
\begin{align}
  s_{12}s_{23}\,A_4(1^-,2^-,3^+,4^+) &= C\,\spaa{1}{2}^2\spbb{3}{4}^2 .
  \label{eq:sh_gluon_local_numerator}
\end{align}

We can fix $C$ at the $s_{12}$ pole. Put $P=p_1+p_2$ and take the branch $\spbb{1}{2}=\spaa{3}{4}=0$, on which the left amplitude uses angle brackets and the right amplitude uses square brackets. Only one internal helicity contributes. With the same crossing phases for $-P$ as in the lepton example, \eqref{eq:sh_tree_factorisation} gives
\begin{align}
  \begin{split}
    \lim_{s_{12}\to0}s_{12} A_4 &= A_3(1^-,2^-,(-P)^+)\,A_3(P^-,3^+,4^+) \\
    &= g_s^2\,\cfrac{\spaa{1}{2}^3\spbb{3}{4}^3}  {\spaa{2}{P}\spaa{P}{1}\spbb{4}{P}\spbb{P}{3}}  = g_s^2\,\cfrac{\spaa{1}{2}^2\spbb{3}{4}^2}{s_{23}} .
  \end{split}
  \label{eq:sh_gluon_pole_match}
\end{align}
To see the cancellation, group the denominator into $\spaa{2}{P}\spbb{P}{3}=\spaa{2}{4}\spbb{3}{4}$ and $\spaa{1}{P}\spbb{P}{4}=\spaa{1}{2}\spbb{2}{4}$. These follow from $P=-p_3-p_4$ and $P=p_1+p_2$, respectively. The remaining factor is $\spaa{2}{4}\spbb{2}{4}=-s_{24}=s_{23}$ on the pole. Comparing with \eqref{eq:sh_gluon_local_numerator} fixes $C=g_s^2$. Momentum conservation now lets us express the result entirely in angle brackets,
\begin{align}
  A_4(1^-,2^-,3^+,4^+)
  &= g_s^2\,\cfrac{\spaa{1}{2}^2\spbb{3}{4}^2}{s_{12}s_{23}}
   = -g_s^2\,\cfrac{\spaa{1}{2}^4}
    {\spaa{1}{2}\spaa{2}{3}\spaa{3}{4}\spaa{4}{1}} .
  \label{eq:sh_four_gluon_parke_taylor}
\end{align}
This is the four-gluon Parke--Taylor amplitude~\cite{Parke:1986gb}. The overall phase depends on the convention for the amplitudes. The relative contributions of the two channels are fixed.

Loop integration introduces branch cuts, so multiplying the amplitude by $s_{12}s_{23}$ no longer leaves a polynomial. We can still factor out $\spaa{1}{2}^2\spbb{3}{4}^2/(s_{12}s_{23})$. This factor carries the full helicity weight on each leg, leaving $C$ invariant under all four little-group transformations. Through two loops we may write $C=g_s^2(\mu)\bigl[1+a_s F_1+a_s^2 F_2+\Order{a_s^3}\bigr]$, where $a_s=g_s^2(\mu)/(16\pi^2)$. In massless QCD, for a fixed infrared prescription, the kinematic dependence of $F_1$ and $F_2$ enters through the Lorentz-invariant ratios $s_{12}/\mu^2$ and $s_{23}/\mu^2$. Thus $C$ can vary with the scattering angle even at fixed collision energy and coupling~\cite{Bern:2002tk}.

To use this partonic result for a jet observable, we sum or average the squared matrix element over the relevant colours and spins and weight the final-state phase space with the jet definition used for the detected hadrons. An infrared-safe prediction at higher orders combines real and virtual contributions~\cite{Catani:1996vz}.

What became of the four-gluon vertex? In a calculation with fields, its contribution combines with the exchange graphs to give \eqref{eq:sh_four_gluon_parke_taylor}. An independent on-shell contact term would have to carry the same helicity weights and be polynomial even before we multiply by $s_{12}s_{23}$. Its lowest possible numerator is again $\spaa{1}{2}^2\spbb{3}{4}^2$. Since $A_4$ has mass dimension zero, adding this term requires a coefficient of mass dimension $-4$. The quartic vertex of renormalisable Yang--Mills theory therefore carries no coupling independent of $g_s$. In a gluon EFT, a dimension-eight interaction built from four field strengths can supply precisely such a coefficient. For these two negative and two positive helicities its photon counterpart is $c_s\mathcal O_s/\Lambda^4$ in \eqref{eq:qed_f4_helicity_basis}. The coefficient $c_h$ followed in Figure~\ref{fig:qed_f4_rg_flow} belongs to the all-equal-helicity channel. The local four-gluon interaction changes the four-particle amplitude while preserving the three-particle data and hence the four-particle pole residues.

There is a further constraint when we restore the colour factors. Suppose we leave the antisymmetric cubic coefficients unspecified and require the full four-particle amplitude to admit consistent reconstructions from its three-particle amplitudes, with no boundary contribution under the shifts used in the four-particle test~\cite{Benincasa:2007xk}. The products of colour factors in the three exchange channels must then obey
\begin{align}
  \sum_b\bigl(f^{a_1a_2b}f^{ba_3a_4}
       +f^{a_2a_3b}f^{ba_1a_4}
       +f^{a_3a_1b}f^{ba_2a_4}\bigr) &= 0 .
  \label{eq:sh_gluon_colour_jacobi}
\end{align}
This is the Jacobi identity. Four-particle consistency thus restricts how the different gluon species can couple. The choice of the colour group $SU(3)$ and the value of $g_s$ remain physical inputs for QCD.

The scalar bubble of Section~\ref{sec:singular_products} brings us back to loops. At a tree pole the external momenta fix the momentum of the exchanged particle. Above the two-scalar threshold $s=4m^2$, a continuum of on-shell pairs can carry the same total momentum. The optical theorem expresses the imaginary part of the forward amplitude ($t=0$) as a sum over these pairs~\cite{Cutkosky:1960sp},
\begin{align}
  2\operatorname{Im}\mathcal M^{(1)}(s,0)
  &= \cfrac{1}{2!}\int\dd\Phi_2\,\bigl\lvert\mathcal M^{(0)}_{\phi\phi\to\phi\phi}\bigr\rvert^2 . 
\end{align}
Here $\dd\Phi_2$ is the Lorentz-invariant two-particle phase-space measure, and $1/2!$ counts each pair of identical scalars once. Inserting the tree amplitude $-\lambda_Q$ and $\int\dd\Phi_2=\sqrt{1-4m^2/s}/(8\pi)$ reproduces the imaginary part in \eqref{eq:quartic_two_particle_cut}. A real local quartic subtraction has zero discontinuity at this order, so its finite part still requires a renormalisation condition. Strictly four-dimensional cuts can also miss rational terms that dimensionally regulated unitarity can recover in a specified theory~\cite{Giele:2008ve}.

Spinor-helicity variables let us see which features of scattering follow from the choice of external states. At three particles, the spin indices or helicity weights restrict the allowed structures and tell us which coefficients the interaction must supply. At four particles, factorisation fixes the exchange residues in terms of these lower-point amplitudes. At a given derivative order we can then test whether a local term can change the on-shell amplitude while preserving its residues. Each independent coefficient of this kind must be measured or matched to a more fundamental theory. Once the leading coupling of a massless helicity-two particle is fixed, which further interactions can change graviton scattering while leaving its free massless pole intact?

\section{Gravity in the quantum field theory landscape}
\label{sec:gravity}

How much of gravity can we construct before choosing a field to describe the graviton? Consider scattering about four-dimensional Minkowski spacetime. We start with a massless particle of helicities $+2$ and $-2$ and specify its leading, two-derivative self-interaction. The helicity weights fix the momentum dependence of the three-graviton amplitudes, parity relates their normalisations, and Newton's constant fixes their common strength. At a pole of the four-graviton tree amplitude, the residue is then determined by joining two of these three-graviton amplitudes and summing over the helicity of the exchanged graviton. For the Einstein interaction, the amplitude falls off under a suitable complex deformation of the external momenta, so its residues determine the full amplitude. The same construction works for any number of external gravitons. The infinite sequence of vertices obtained by expanding the Hilbert action thus describes tree-level scattering that we can predict from a single measured coupling~\cite{Benincasa:2007qj}.

What do we gain, then, by introducing the metric perturbation $h_{\mu\nu}$? Its overlap with a one-graviton state makes it an interpolating field. It also gives us a local way to write interactions and organise the counterterms required by loops. A local, perturbatively invertible change of field variables can rearrange the vertices while preserving the scattering amplitudes. Adding an independent curvature interaction can change those amplitudes. We shall see both points at work in pure gravity, where the two-loop ultraviolet divergence requires a counterterm cubic in the Riemann tensor. About flat spacetime this interaction begins at third order in $h_{\mu\nu}$, so it leaves the free graviton pole intact. Its finite coefficient nevertheless changes graviton scattering and must be fixed by measurement or matching~\cite{Abreu:2020lyk}.

To see explicitly how a tensor field represents a particle, begin with massive spin two, whose five polarisations can be counted in its rest frame. A choice of mass and spin specifies an irreducible one-particle representation, as in Section~\ref{sec:states_fields}. For the Casimir operators defined in \eqref{eq:poincare_casimirs}, the eigenvalue conditions \eqref{eq:mass_casimir} and \eqref{eq:spin_casimir} with $s=2$ give
\begin{align}
  \widehat C_1\ket{p,\sigma}&=m^2\ket{p,\sigma},
  &\widehat C_2\ket{p,\sigma}&=-6m^2\ket{p,\sigma}.
  \label{eq:gravity_massive_casimirs}
\end{align}
The factor $6=2(2+1)$ identifies a five-dimensional rotation multiplet in the rest frame, with $\sigma=-2,-1,0,1,2$. We also choose the positive-energy branch, which the two quadratic Casimirs alone do not select. At this stage we have specified the particle representation without introducing an interacting field.

To turn these abstract conditions into differential equations, choose a symmetric tensor wavefunction $h_{\mu\nu}(x)$ and denote its trace by $h=\eta^{\mu\nu}h_{\mu\nu}$. This is a covariant way to represent the states, but a general symmetric four-dimensional tensor has ten components. Under rest-frame rotations, its spatial components contain a spin-two traceless tensor and a scalar trace, its mixed time--space components form a vector, and its time--time component is another scalar. The task of the Casimir equations is to select the desired five components from this larger space. Combining the orbital action \eqref{eq:sh_orbital_generators} with the vector action \eqref{eq:sh_vector_generators} on each covariant index, as described in Section~\ref{sec:spinor_helicity}, gives
\begin{align}
  \begin{split}
    (\widehat P_\alpha h)_{\mu\nu}&=\ii\partial_\alpha h_{\mu\nu},\\
    (\widehat M_{\alpha\beta}h)_{\mu\nu} &=-\ii(x_\alpha\partial_\beta-x_\beta\partial_\alpha)h_{\mu\nu}  -\ii\bigl(\eta_{\alpha\mu}h_{\beta\nu}-\eta_{\beta\mu}h_{\alpha\nu}  +\eta_{\alpha\nu}h_{\mu\beta}-\eta_{\beta\nu}h_{\mu\alpha}\bigr).
  \end{split}
 \label{eq:gravity_tensor_generators}
\end{align}
The first term in the Lorentz generator moves the argument of the wavefunction. Each tensor index supplies one of the remaining vector-representation terms, so the transformation acts on both indices in exactly the way familiar from an ordinary rank-two tensor. The Pauli--Lubanski vector isolates its intrinsic angular momentum. Substituting \eqref{eq:gravity_tensor_generators} into the definition \eqref{eq:pauli_lubanski} from Section~\ref{sec:states_fields}, the orbital terms cancel because the antisymmetric Levi-Civita tensor contracts a symmetric product of derivatives. What remains is
\begin{align}
 (\widehat W^\alpha h)_{\mu\nu}
 &=\varepsilon^{\alpha\beta\rho\sigma}
   \left(\eta_{\rho\mu}\partial_\beta h_{\sigma\nu}
        +\eta_{\rho\nu}\partial_\beta h_{\mu\sigma}\right).
 \label{eq:gravity_tensor_pauli_lubanski}
\end{align}
Forming the two quadratic operators in \eqref{eq:poincare_casimirs} with these differential generators gives the differential form of \eqref{eq:gravity_massive_casimirs}. The first Casimir acts independently on each tensor component and imposes the mass shell. The second also mixes the tensor components and selects the spin:
\begin{align}
  -\partial_\rho\partial^\rho h_{\mu\nu} &=m^2h_{\mu\nu} \,,
  \label{eq:gravity_mass_differential}\\
    6\partial_\rho\partial^\rho h_{\mu\nu} -4\partial_\mu\partial^\rho h_{\rho\nu} -4\partial_\nu\partial^\rho h_{\rho\mu} +2\partial_\mu\partial_\nu h +2\eta_{\mu\nu}\left(\partial^\rho\partial^\sigma h_{\rho\sigma} -\partial_\rho\partial^\rho h\right)&=-6m^2h_{\mu\nu} \, .
  \label{eq:gravity_spin_differential}
\end{align}
We can read the constraints from \eqref{eq:gravity_spin_differential} without solving all ten component equations separately. Its left-hand side has identically vanishing trace and double divergence. Since $m\ne0$, the right-hand side then requires $h=0$ and $\partial^\mu\partial^\nu h_{\mu\nu}=0$. A single divergence gives
\begin{align}
  2\Box\partial^\mu h_{\mu\nu} -2\partial_\nu\partial^\rho\partial^\sigma h_{\rho\sigma} &=-6m^2\partial^\mu h_{\mu\nu}.
\end{align}
The double-divergence term vanishes, and \eqref{eq:gravity_mass_differential} replaces $\Box\partial^\mu h_{\mu\nu}$ by $-m^2\partial^\mu h_{\mu\nu}$. Thus $4m^2\partial^\mu h_{\mu\nu}=0$. The two Casimir conditions have selected a transverse, traceless wavefunction satisfying the massive wave equation.

For a plane wave the result becomes particularly transparent,
\begin{align}
  h_{\mu\nu}(x)&=\epsilon_{\mu\nu}(p)\,\ee^{-\ii p\cdot x}, &p^2&=m^2, \notag\\
  p^\mu\epsilon_{\mu\nu}&=0, &\eta^{\mu\nu}\epsilon_{\mu\nu}&=0.
 \label{eq:gravity_massive_polarisation}
\end{align}
In the rest frame $p^\mu=(m,0,0,0)$, transversality sets all $\epsilon_{0\nu}$ to zero. The remaining spatial tensor is symmetric, with six independent entries, and its trace condition removes one. These five polarisations are precisely the five states counted by the spin Casimir. A Lorentz transformation carries them to another momentum without changing their number.

We can now ask whether a local action yields exactly these equations. This is the role of the free Fierz--Pauli action~\cite{Fierz:1939ix}. It uses an unconstrained symmetric tensor as its variational variable and makes the necessary restrictions consequences of the field equations. Its Lagrangian density, up to a boundary term, is
\begin{align}
  \mathcal L_{\mathrm{FP}}&=\tfrac12\partial_\rho h_{\mu\nu}\partial^\rho h^{\mu\nu} -(\partial^\mu h_{\mu\nu})(\partial_\rho h^{\rho\nu}) +(\partial^\mu h_{\mu\nu})\partial^\nu h -\tfrac12\partial_\rho h\partial^\rho h -\tfrac12m^2(h_{\mu\nu}h^{\mu\nu}-h^2).
  \label{eq:gravity_fp}
\end{align}
The derivative terms supply the massless spin-two kinetic operator. The relative coefficient in the mass combination $h_{\mu\nu}h^{\mu\nu}-h^2$ is essential, because it will turn the trace equation into a constraint. Varying the corresponding action and integrating by parts gives
\begin{align}
 \mathcal E_{\mu\nu}+m^2(h_{\mu\nu}-\eta_{\mu\nu}h)&=0,
 \label{eq:gravity_fp_eom}
\end{align}
where the derivative part is
\begin{align}
 \mathcal E_{\mu\nu}
 &=\Box h_{\mu\nu}-\partial_\mu\partial^\rho h_{\rho\nu}
   -\partial_\nu\partial^\rho h_{\rho\mu}+\partial_\mu\partial_\nu h
   +\eta_{\mu\nu}(\partial^\rho\partial^\sigma h_{\rho\sigma}-\Box h).
 \label{eq:gravity_massless_kinetic}
\end{align}
Commutativity of partial derivatives gives the identity $\partial^\mu\mathcal E_{\mu\nu}=0$, independently of whether $h_{\mu\nu}$ satisfies an equation of motion. Taking the divergence and trace of \eqref{eq:gravity_fp_eom} therefore gives
\begin{align}
 m^2(\partial^\mu h_{\mu\nu}-\partial_\nu h)&=0, \notag\\
 2(\partial^\mu\partial^\nu h_{\mu\nu}-\Box h)-3m^2h&=0.
 \label{eq:gravity_fp_divergence_trace}
\end{align}
For $m\ne0$ the first equation implies $\partial^\mu\partial^\nu h_{\mu\nu}=\Box h$. The derivative terms in the second equation cancel, leaving $h=0$, and the first equation then becomes transversality. Substitution back into the tensor equation leaves
\begin{align}
 (\Box+m^2)h_{\mu\nu}&=0,
 &\partial^\mu h_{\mu\nu}&=0,
 &h&=0.
 \label{eq:gravity_fp_constraints}
\end{align}
Substitution into \eqref{eq:gravity_spin_differential} leaves $6\Box h_{\mu\nu}=-6m^2h_{\mu\nu}$, and \eqref{eq:gravity_mass_differential} is precisely the wave equation. We have therefore recovered the spin-two Casimir conditions \eqref{eq:gravity_massive_casimirs} from the action~\cite{Koenigstein:2015asa}. The covariant tensor description contains redundant components, but its equations propagate exactly the intended massive spin-two multiplet. The algebraic trace constraint is what prevents an additional scalar from propagating in this free model.

The massless theory requires a separate analysis of the constraints. Setting $m=0$ in the action removes the mass term, and the divergence equation in \eqref{eq:gravity_fp_divergence_trace} becomes an identity. We can no longer divide it by $m^2$ to obtain transversality. Instead, the kinetic equation acquires the gauge equivalence
\begin{align}
 h_{\mu\nu}&\mapsto h_{\mu\nu}+\partial_\mu\xi_\nu+\partial_\nu\xi_\mu.
 \label{eq:gravity_linear_gauge}
\end{align}
Indeed, inserting this variation into \eqref{eq:gravity_massless_kinetic} gives zero. Equivalently, the variation of the action reduces, after integration by parts, to the identity $\partial^\mu\mathcal E_{\mu\nu}=0$. Wavefunctions related by \eqref{eq:gravity_linear_gauge} therefore describe the same physical state.

To identify the propagating modes, introduce the trace-reversed tensor and impose de Donder gauge,
\begin{align}
 \bar h_{\mu\nu}&=h_{\mu\nu}-\tfrac12\eta_{\mu\nu}h,
 &\partial^\mu h_{\mu\nu}&=\tfrac12\partial_\nu h.
 \label{eq:gravity_trace_reverse}
\end{align}
In this gauge $\mathcal E_{\mu\nu}=\Box\bar h_{\mu\nu}$, so the field equation is a wave equation. Under \eqref{eq:gravity_linear_gauge}, the divergence of $\bar h_{\mu\nu}$ changes by $\Box\xi_\nu$. Hence transformations satisfying $\Box\xi_\nu=0$ preserve the gauge condition and still identify equivalent solutions.

For a non-zero null plane wave, the four de Donder conditions reduce the ten polarisation components to six. The four residual gauge parameters remove four further components. For momentum $p^\mu=(E,0,0,E)$, $E>0$, we may choose a representative with
\begin{align}
 \epsilon_{\mu\nu}
 &=\begin{pmatrix}
 0&0&0&0\\
 0&\epsilon_+&\epsilon_\times&0\\
 0&\epsilon_\times&-\epsilon_+&0\\
 0&0&0&0
 \end{pmatrix}.
 \label{eq:gravity_massless_polarisation}
\end{align}
Only the two transverse, traceless polarisations remain. The circular combinations have spatial tensors $e_{\pm i}e_{\pm j}$, where $\vec e_\pm=(\vec e_x\pm\ii\vec e_y)/\sqrt{2}$. A rotation about the momentum gives each circular vector one phase and its tensor square twice that phase. Thus these two states have helicities $+2$ and $-2$. On these physical states \eqref{eq:massless_helicity} reads
\begin{align}
 \widehat P^2\ket{p,h}&=0,
 &\widehat W^\mu\ket{p,h}&=h\widehat P^\mu\ket{p,h},
 &h&=\pm2.
 \label{eq:gravity_null_states}
\end{align}
Here $h$ in the ket denotes helicity. Taking $m\to0$ in the Casimir eigenvalues alone would give two zeros for every spin. The new gauge equivalence is what selects the two physical polarisations of the action at $m=0$. Consequently, setting the mass to zero in the action and taking a limit of amplitudes between the five massive polarisations are different operations. This free-field construction does not assert continuity of source-coupled massive amplitudes in that limit.

There is therefore no obstruction at the level of free one-particle states. On the transverse, traceless representatives, the massless Fierz--Pauli action has the usual positive kinetic energy for its two propagating modes. Upon canonical quantisation, the same polarisation tensors become mode functions multiplying graviton creation and annihilation operators. The physical states are obtained after the gauge redundancy has been removed. The tensor field supplies a local description of those states, while the Poincar\'e representation specifies what they are.

Having established the free states, we must specify how they interact. The particle representation determines how a state transforms under spacetime symmetries, but it does not determine the interaction between several particles. We can approach this additional information in two complementary ways. We can choose field variables and construct an invariant action, or we can work directly with the scattering amplitudes of the physical states and constrain their allowed structures.

In the Lagrangian approach, we specify the field content and symmetries, then construct the local interaction terms compatible with them. Symmetry alone generally allows infinitely many terms, involving increasing numbers of fields and derivatives. In familiar scalar, fermion and gauge theories, power-counting renormalisability supplies a further restriction. With conventional kinetic terms in four dimensions, it restricts the independent interaction operators to those of canonical mass dimension no greater than four. For fixed field content and symmetries, this usually leaves a finite set of operators. Their coefficients still require physical input, but only finitely many independent parameters are needed to specify the model. As discussed in Section~\ref{sec:theory_space}, this restriction is a useful way to obtain a predictive family of theories, rather than a requirement that every consistent interaction must satisfy.

Gravity exposes the limitations of this selection criterion. For a local, diffeomorphism-invariant action constructed solely from the metric in four dimensions, the Hilbert term is the unique nontrivial two-derivative bulk term, up to its normalisation and boundary terms. The cosmological term is also allowed, but we take it to vanish so that Minkowski spacetime is a solution. Thus the leading interaction is strongly constrained. Nevertheless, the resulting Einstein theory is perturbatively non-renormalisable: its loop corrections require independent higher-derivative counterterms that cannot all be absorbed into the parameters of the Hilbert action. The simplest gravitational action therefore does not define a family closed under perturbative renormalisation~\cite{Burgess:2003jk}.

We can enlarge the action by admitting further curvature invariants and their covariant derivatives. There are infinitely many independent possibilities once arbitrarily high derivative orders are allowed. Their coefficients contain information that the free graviton representation and diffeomorphism symmetry do not determine. This freedom is organised by the derivative expansion: at a specified order, only finitely many independent terms contribute, and their coefficients can be fixed by measurements or matching to a more complete theory. Alternatively, one can seek a particular finite higher-derivative action with improved ultraviolet behaviour. Quadratic gravity provides a renormalisable example, but its additional propagating states require a separate examination~\cite{Stelle:1976gc}. Renormalisability and an acceptable physical spectrum are distinct demands.

The amplitude approach starts from the same particles while postponing the choice of field variables. Spinor-helicity variables express their Lorentz and little-group transformation laws directly in the matrix elements. These laws determine which kinematic structures cannot occur and restrict the structures that remain. Additional assumptions then enter. At tree level, factorisation relates the residues of exchange poles to lower-point amplitudes, while locality restricts the independent contact contributions. Specifying an interaction order, such as a fixed order in momenta, makes it possible to organise the allowed contact structures and identify the coefficients that still require physical input~\cite{Cheung:2017pzi}.

This construction can also guide the choice of a Lagrangian. A local contact amplitude can be represented by local interaction operators whose on-shell matrix elements reproduce it. The reconstruction identifies an equivalence class of operators, because total derivatives and operators removable by perturbative field redefinitions do not supply independent on-shell information at the order considered~\cite{Criado:2018sdb}. Consequently, the amplitude need not select a unique off-shell expression. It identifies the physical interaction that different field descriptions must reproduce. The resulting interactions must also satisfy the consistency conditions connecting different amplitudes, so little-group covariance alone does not establish a complete interacting theory.

These two approaches allow us to examine different aspects of the same dynamical problem. The Lagrangian description makes the interaction vertices and the counterterms required by loop calculations explicit. The amplitude description displays the restrictions imposed directly on physical scattering and separates exchange contributions from independent local interaction data. We begin with the Lagrangian description, taking the Hilbert action as the leading term in the gravitational derivative expansion,
\begin{align}
 S_{\mathrm H}[g]
 &=-\cfrac{2}{\kappa^2}\int\dd^4x\sqrt{|g|}\,R[g],
 &\kappa^2&=32\pi G,
 &\mpl&=\cfrac{2}{\kappa}.
 \label{eq:gravity_hilbert_action}
\end{align}
Boundary terms are treated with the same asymptotic conditions throughout. The expansion of the Hilbert action will show both why the standard perturbative rules are complicated and why that complication depends on our choice of variables.

Varying the inverse metric, with the boundary contribution treated consistently, gives the vacuum Einstein equations,
\begin{align}
 R_{\mu\nu}-\tfrac12g_{\mu\nu}R&=0.
 \label{eq:gravity_einstein_equation}
\end{align}
Their trace implies $R=0$, and hence $R_{\mu\nu}=0$. Linearising around Minkowski spacetime gives the massless Fierz--Pauli equation, while the nonlinear terms specify graviton self-interactions. We can make this connection explicit at the level of the action.

In the usual parametrisation $g_{\mu\nu}=\eta_{\mu\nu}+\kappa h_{\mu\nu}$, the metric depends linearly on the perturbation, but the inverse metric and the volume density do not. Their first terms are
\begin{align}
  \begin{split}
    g^{\mu\nu}  &=\eta^{\mu\nu}-\kappa h^{\mu\nu} +\kappa^2h^\mu{}_\rho h^{\rho\nu}+\Order{\kappa^3}, \\
    \sqrt{|g|} &=1+\cfrac{\kappa}{2}h +\cfrac{\kappa^2}{8}\left(h^2-2h_{\mu\nu}h^{\mu\nu}\right)+\Order{\kappa^3}.
  \end{split}
 \label{eq:gravity_metric_series}
\end{align}
The inverse is a geometric series in the matrix $\kappa h^\mu{}_\nu$. The determinant supplies another series, and neither terminates for a general perturbation. The connection contains the inverse metric multiplied by derivatives of the metric, so these powers enter the curvature as well. After removing a boundary term, the resulting perturbative action has the form
\begin{align}
 S_{\mathrm H}[\eta+\kappa h]
 &=\sum_{n=2}^{\infty}\kappa^{n-2}
       \int\dd^4x\mathcal L_{\mathrm H}^{(n)}[h],
 &\mathcal L_{\mathrm H}^{(2)}&=\left.\mathcal L_{\mathrm{FP}}\right|_{m=0}.
 \label{eq:gravity_vertex_tower}
\end{align}
Here $\mathcal L_{\mathrm H}^{(n)}$ contains $n$ powers of $h_{\mu\nu}$ and two derivatives in total. The quadratic term reproduces the free theory just constructed. The cubic term couples three gravitons, the quartic term couples four, and vertices of arbitrarily high valence follow. Their coefficients are fixed by the same action and the single coupling $\kappa$. Thus an infinite number of vertices need not mean an infinite number of independently measurable parameters.

The inverse metric density provides a useful first change of variables,
\begin{align}
 \mathfrak g^{\mu\nu}
 &=\sqrt{|g|}\,g^{\mu\nu}
   =\eta^{\mu\nu}-\kappa\mathfrak h^{\mu\nu},
 &\mathfrak h^{\mu\nu}
 &=\bar h^{\mu\nu}+\Order{\kappa}.
 \label{eq:gravity_inverse_metric_density}
\end{align}
The new perturbation agrees at leading order with the trace-reversed field of \eqref{eq:gravity_trace_reverse}. Cheung and Remmen use this variable together with an auxiliary tensor to obtain a cubic pure-gravity action~\cite{Cheung:2017kzx}. The role of the auxiliary field is essential. Replacing $g_{\mu\nu}$ by $\mathfrak g^{\mu\nu}$ in the second-order action alone still leaves inverse matrices in its coefficients.

The mechanism is particularly transparent in an equivalent first-order form. Introduce an independent symmetric connection $B^\rho{}_{\mu\nu}=B^\rho{}_{\nu\mu}$ and integrate by parts the derivative terms in its Ricci tensor. The result~is
\begin{align}
  S_{\mathrm H}[\mathfrak g,B] =-\cfrac{2}{\kappa^2}\int\dd^4x\biggl[ \mathfrak g^{\mu\nu} \left(B^\rho{}_{\rho\lambda}B^\lambda{}_{\mu\nu} -B^\rho{}_{\nu\lambda}B^\lambda{}_{\mu\rho}\right) -(\partial_\rho\mathfrak g^{\mu\nu})B^\rho{}_{\mu\nu} +(\partial_\nu\mathfrak g^{\mu\nu})B^\rho{}_{\mu\rho} \biggr].
  \label{eq:gravity_cubic_action}
\end{align}
Varying $B$ gives an algebraic equation for it in terms of $\mathfrak g$ and its first derivatives. For an invertible metric this equation sets $B$ equal to the Levi-Civita connection, and substitution recovers \eqref{eq:gravity_hilbert_action}. This is the Palatini form underlying the cubic construction~\cite{Deser:1969wk,Cheung:2017kzx}. A linear trace adjustment of $B$ gives the auxiliary tensor used in the Cheung--Remmen formulation.

The benefit can be read directly from \eqref{eq:gravity_cubic_action}. It is linear in $\mathfrak g$, quadratic in $B$, and contains a derivative coupling between them. Expanding $\mathfrak g=\eta-\kappa\mathfrak h$ and $B=\kappa b$ therefore gives quadratic terms and a cubic interaction. A shift of $b$ linear in derivatives of $\mathfrak h$ removes the quadratic mixing without producing vertices of higher valence. Arbitrary graviton multiplicities are then assembled from cubic vertices and internal lines. Eliminating the auxiliary field resums these contributions into the original infinite tower. Since its equation determines it algebraically, the auxiliary field introduces no additional freely propagating particle.

Density vierbein variables retain this simplification while keeping an explicit local Lorentz frame~\cite{Latosh:2026wkh}. Let $(e_\mu)^a$ be a vierbein, $(e^\mu)_a$ its inverse, and $e=\det(e_\mu)^a=\sqrt{|g|}>0$ on the chosen orientation branch. Define
\begin{align}
 (E^\mu)_a&=\sqrt e\,(e^\mu)_a,
 &\mathfrak g^{\mu\nu}&=\eta^{ab}(E^\mu)_a(E^\nu)_b.
 \label{eq:gravity_density_vierbein}
\end{align}
Thus the density vierbein factorises the inverse metric density. Its sixteen components include six local Lorentz gauge directions, so the frame does not add six new particles. In the expansion $(E^\mu)_a=\delta^\mu_a+\kappa(\Theta^\mu)_a$, the symmetric part of $\Theta$ determines the linear metric-density perturbation, while its antisymmetric part is removed by local Lorentz gauge freedom.

An independent antisymmetric Lorentz connection $W_\mu{}^{ab}=-W_\mu{}^{ba}$ gives a polynomial first-order action,
\begin{align}
  \begin{split}
    S_{\mathrm H}[E,W] &=-\cfrac{2}{\kappa^2}\int\dd^4x (E^\mu)_a(E^\nu)_b R_{\mu\nu}{}^{ab}(W), \\
    R_{\mu\nu}{}^{ab}(W) &=\partial_\mu W_\nu{}^{ab}-\partial_\nu W_\mu{}^{ab} +W_\mu{}^a{}_cW_\nu{}^{cb}-W_\nu{}^a{}_cW_\mu{}^{cb}.
  \end{split}
  \label{eq:gravity_density_vierbein_action}
\end{align}
The two factors of $E$ multiply either a derivative of $W$ or two powers of $W$. The action therefore has at most fourth degree in the independent fields, and its expansion about a flat frame contains only cubic and quartic interactions beyond the free terms. The vacuum connection equation selects the torsion-free spin connection. Solving it brings back inverse vierbeins and hence the infinite expansion of the second-order form. The density-vierbein auxiliary construction provides another way to organise this reduction, with the algebraic constraints on its auxiliary field retained~\cite{Latosh:2026wkh}.

This finite gravitational dependence can survive some matter couplings. For example, in four dimensions $\det E=e$, so a canonical scalar has
\begin{align}
 S_\phi
 &=\int\dd^4x\left[
     \tfrac12\eta^{ab}(E^\mu)_a(E^\nu)_b
        \partial_\mu\phi\partial_\nu\phi
     -(\det E)V(\phi)\right].
 \label{eq:gravity_density_scalar}
\end{align}
Its kinetic term is quadratic and its potential term quartic in $E$, independently of the number of scalar powers in~$V$. Conventional Dirac and vector kinetic terms, with their matter variables held fixed, retain non-polynomial density-vierbein dependence. This comparison keeps the torsion-free matter theory and its conventional matter variables. Thus polynomial pure gravity does not by itself imply polynomial couplings for every matter model~\cite{Latosh:2026wkh}. It also does not imply perturbative renormalisability. The same physical high-momentum amplitudes must be recovered from any equivalent choice of variables.

We should make the meaning of this equivalence explicit. A simple example that does not enlarge the field content is the exponential metric parametrisation. For symmetric $H_{\mu\nu}$, write
\begin{align}
  g_{\mu\nu} &=\eta_{\mu\rho}\bigl(\exp[\kappa H]\bigr)^\rho{}_\nu, &H^\mu{}_\nu&=\eta^{\mu\rho}H_{\rho\nu}, &  h_{\mu\nu} &=H_{\mu\nu}+\cfrac{\kappa}{2}H_{\mu\rho}H^\rho{}_\nu   +\Order{\kappa^2}.
 \label{eq:gravity_exponential_metric}
\end{align}
Near the flat vacuum this is a local, invertible change of field coordinates, with identity as its linear part. It preserves the free particle poles and changes the individual interaction vertices. The inverse follows from the matrix logarithm on the same local branch. Classically, the chain rule maps solutions of the transformed action to solutions of the original action when the boundary conditions are transformed consistently. Agreement of free helicities alone would not establish this relation between two independently chosen interacting actions.

The quantum equivalence theorem preserves on-shell amplitudes between the same physical states~\cite{Chisholm:1961tha,Kamefuchi:1961sb}. For a local, perturbatively invertible transformation $h=F[H]$, the linear part must identify the asymptotic particles and their normalisation. All induced interactions must be retained to the order being calculated. At the level of a regulated functional integral, the change of variables takes the form
\begin{align}
 \begin{split}
 Z[J]
 &=\int\mathcal D h\,
      \exp\bigl(\ii S[h]+\ii J\mathbin{\cdot}h\bigr)\\
 &=\int\mathcal D H\,\mathcal J_F[H]\,
      \exp\bigl(\ii S[F[H]]+\ii J\mathbin{\cdot}F[H]\bigr),
 \end{split}
 \label{eq:gravity_field_redefinition_integral}
\end{align}
where $J\mathbin{\cdot}h=\int\dd^4xJ^{\mu\nu}h_{\mu\nu}$ and $\mathcal J_F$ is the functional Jacobian. Gauge fixing, ghost variables and counterterms must be treated consistently in the two descriptions. The transformed source couples to $F[H]$, so the identity preserves the correlators of the same mapped operators. It does not equate an off-shell correlator of $H$ with one of $h$. After the external pole residues are accounted for, the physical scattering amplitudes agree.

Perturbative local transformations involving derivatives can also be used in EFT, provided their inverse and all induced terms are expanded to the same accuracy~\cite{Criado:2018sdb}. Keeping only the first equation-of-motion term generated by a redefinition generally loses contributions at higher orders. The Jacobian can simplify in dimensional regularisation, but the change-of-variables identity, rather than an assumption that every Jacobian equals one, fixes what must be included. These statements apply on the invertible branch and with a common treatment of the infrared problem. They do not establish equivalence across singular transformations, different boundary conditions or different nonperturbative sectors.

Introducing an auxiliary field requires one further distinction. Its algebraic elimination proves classical equivalence to the original action. In a quantum functional integral, integration over an algebraic quadratic field also produces a determinant, and field-dependent auxiliary constraints affect the measure. Matching these factors and the gauge fixing is part of establishing quantum equivalence. The polynomial actions reorganise the interaction rules, but do not remove the ultraviolet information carried by the amplitudes. With this distinction in place, we can return to the standard metric variables and ask what their loop corrections require.

How far do the Einstein vertices suffice? A connected graph with $L$ loops, $I$ internal graviton lines and $V$ two-derivative vertices has superficial momentum degree $4L-2I+2V=2L+2$, since $L=I-V+1$. The same counting holds with the usual two-derivative gauge fixing and its ghosts. Thus the one-loop UV divergence can involve four derivatives and the two-loop divergence six. Power counting alone cannot tell whether either term survives between physical states.

\begin{figure}[tbp]
  \centering
  \includegraphics[width=0.92\linewidth]{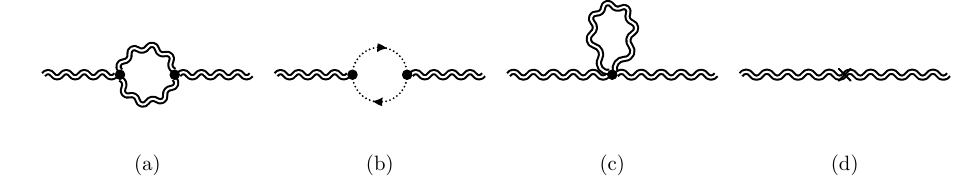}
  \caption{Representative contributions to the off-shell graviton two-point function and its local subtraction. Double wavy lines denote gravitons. The diagrams show (a) a graviton bubble, (b) a Faddeev--Popov ghost loop, (c) a graviton tadpole and (d) a curvature-squared counterterm insertion, marked by a cross. The dotted directed lines are gauge-fixing ghosts, distinct from the massive spin-two mode discussed below. The massless tadpole is scaleless and vanishes in dimensional regularisation. The external legs are off shell.}
  \label{fig:gravity_one_loop}
\end{figure}

The origin of the four-derivative terms is visible already in the off-shell graviton two-point function. Figure~\ref{fig:gravity_one_loop} shows representative one-loop graphs together with the local counterterm insertion. For non-zero off-shell external momentum, the bubble graphs contain UV poles whose local contributions are fourth order in momentum. The expansion of curvature-squared operators supplies precisely such quadratic terms in $h_{\mu\nu}$. The corresponding higher-point vertices belong to the same covariant counterterm action, although a two-point calculation alone does not determine every off-shell term in that action. Gauge-fixing ghost graphs are part of this calculation and must be included consistently with the graviton graphs.

These diagrams are also accessible to computer algebra. \texttt{FeynGrav}~\cite{Latosh:2022ydd,Latosh:2023zsi,Latosh:2024lhl,Latosh:2025vax} implements gravitational Feynman rules within \texttt{FeynCalc}~\cite{Shtabovenko:2023idz,Shtabovenko:2020gxv,Shtabovenko:2016sxi,Mertig:1990an}, including the gauge-fixing ghost interactions, and can be used to assemble and simplify the tensor expressions entering one-loop calculations. Published applications include gravitational polarisation operators and one-loop matter--gravity vertices. The loop reduction and integration use the accompanying \texttt{FeynCalc} tools. The calculation still requires a specified gauge, regularisation and subtraction prescription, together with a separation of ultraviolet and infrared singularities.

At one loop the off-shell calculation of 't~Hooft and Veltman gives a local pole proportional, in their field variables and gauge, to~\cite{tHooft:1974toh}
\begin{align}
 \cfrac{1}{\varepsilon}\int\dd^4x\sqrt{|g|}
 \left(\cfrac{1}{120}R^2+\cfrac{7}{20}R_{\mu\nu}R^{\mu\nu}\right).
 \notag
\end{align}
We suppress the common loop normalisation. In four dimensions the Euler density accounts for the remaining curvature-squared combination. Terms proportional to the vacuum Einstein equations can be removed by a local metric redefinition. Indeed $R_{\mu\nu}=0$ makes both displayed terms vanish. Pure graviton scattering about flat space is UV finite on shell at this order. Adding matter can change the answer, and the cancellation of a UV divergence leaves the separate infrared problem of massless scattering.

The on-shell one-loop cancellation does not persist at the next order. At two loops Goroff and Sagnotti found a non-zero on-shell UV divergence proportional to the matrix elements of~\cite{Goroff:1985th}
\begin{align}
 \mathcal O_6&=R_{\mu\nu}{}^{\rho\sigma}R_{\rho\sigma}{}^{\alpha\beta}
                  R_{\alpha\beta}{}^{\mu\nu}.
 \label{eq:gravity_cubic_curvature}
\end{align}
On a Ricci-flat solution the Riemann tensor reduces to its Weyl part, which can be non-zero. The two-loop counterterm can therefore contribute to on-shell scattering. Changing Newton's constant varies a two-derivative interaction. It cannot cancel this six-derivative matrix element.

We can now state the obstruction in the language of Section~\ref{sec:singular_products}. For a gravitational kernel smooth in its external variables we can apply the moderate bounds \eqref{eq:colombeau_moderate} directly. For a distribution-valued kernel the uniform bounds stated in that section give a moderate representative after local smoothing. Either representative may contain a $1/\varepsilon$ pole. Recovering a distribution requires a finite limit against every test function as $\varepsilon\to0^+$, as in~\eqref{eq:colombeau_association}~\cite{Nigsch:2019tgl}. Do the independent parameters of the Einstein action suffice to obtain that limit in the curvature-cubed sector?

Before isolating the two-loop ultraviolet pole, the lower-order subtractions must be included. A divergent one-loop subgraph inside a two-loop graph requires its own counterterm insertion. In dimensional regularisation, this also requires keeping evanescent contributions: terms whose physical matrix elements vanish in exactly four dimensions can still contribute when inserted into a dimensionally regulated loop~\cite{Bern:2015xsa}. Infrared singularities must be separated as well, because removing an ultraviolet pole does not remove the singularities due to soft gravitons. Explicit two-loop four-graviton calculations make this separation between counterterm contributions and infrared singularities concrete~\cite{Abreu:2020lyk}. The following argument concerns the remaining ultraviolet contribution in the curvature-cubed sector after these steps.

The invariant $\mathcal O_6$ in \eqref{eq:gravity_cubic_curvature} is a curvature scalar. With coupling $c_6$ it contributes the density $\sqrt{|g|}\,c_6\mathcal O_6$ to the action. The loop calculation produces vertex kernels. To identify the kernel for $n$ gravitons, expand the integral of this density in powers of the same perturbation $h_{\mu\nu}$ used in \eqref{eq:gravity_metric_series}. At unit coefficient the required term is extracted by
\begin{align}
 \mathcal V_6^{(n)\,\mu_1\nu_1\cdots\mu_n\nu_n}(x_1,\ldots,x_n)
 &=\left.
   \cfrac{\delta^n}
   {\delta h_{\mu_1\nu_1}(x_1)\cdots\delta h_{\mu_n\nu_n}(x_n)}
   \int\dd^4x\sqrt{|g|}\,\mathcal O_6[g]
   \right|_{h=0}.
 \label{eq:gravity_vertex_kernel}
\end{align}
The functional derivatives are taken with respect to the symmetric tensor $h_{\mu\nu}$. They extract its $n$th-order interaction from the functional Taylor expansion, in which this kernel multiplies $n$ fields and carries a factor $1/n!$. The subscript $6$ identifies the six-derivative interaction, while the superscript $(n)$ counts gravitons. The kernel already includes the appropriate powers of $\kappa$, since the variation is with respect to $h_{\mu\nu}$ rather than the metric itself. Restoring the coupling gives the action kernel $c_6\mathcal V_6^{(n)}$, and the corresponding Feynman rule has the additional factor $\ii$.

Each curvature begins at first order in $h_{\mu\nu}$ around flat spacetime, so \eqref{eq:gravity_vertex_kernel} vanishes for $n<3$. The interaction begins with a three-graviton vertex and supplies no quadratic kinetic term. A single curvature invariant nevertheless generates vertices at arbitrarily high multiplicity through its nonlinear metric dependence~\cite{Abreu:2020lyk}. In the following subtraction argument, we write $\mathcal V_6$ for a fixed multiplicity and suppress its tensor indices. We consider a sector that contributes to the non-zero on-shell matrix elements of the curvature-cubed interaction. Its physical contribution is assembled with the other vertices required for a complete amplitude, rather than identifying an isolated off-shell vertex with an observable.

The locality of the interaction has a simple meaning here. In position space, $\mathcal V_6$ is supported where its interaction points coincide, and derivatives can act on the corresponding delta distributions. Fourier transformation turns these derivatives into momentum factors. With all external momenta incoming and tensor indices suppressed, the transformed kernel has the form
\begin{align}
 \widetilde{\mathcal V}_6^{(n)}(p_1,\ldots,p_n)
 &=(2\pi)^4\delta^{(4)}\!\left(\sum_{i=1}^n p_i\right)
   \kappa^n\mathcal P_6^{(n)}(p_1,\ldots,p_n),
 \label{eq:gravity_vertex_fourier}\\
 \mathcal P_6^{(n)}(t p_1,\ldots,t p_n)
 &=t^6\mathcal P_6^{(n)}(p_1,\ldots,p_n).
 \label{eq:gravity_vertex_momentum_degree}
\end{align}
Here $\mathcal P_6^{(n)}$ is a tensor-valued polynomial, and the second relation displays its degree under a common dimensionless rescaling $t$ of the momenta. The integration over the interaction point gives the momentum-conserving delta distribution. The six derivatives give six powers of momenta, while the $n$ metric perturbations supply $\kappa^n$. Thus \eqref{eq:gravity_vertex_fourier} displays both the local momentum dependence and the distribution that the smoothing prescription must represent.

Denote the smooth representative of the chosen kernel by $\mathcal V_{6,\varepsilon}$. The coefficient $a_6(\mu)$ of the computed ultraviolet pole measures how much of this local structure the two-loop calculation produces. It includes the loop normalisation and the remaining powers of $\kappa$ beyond those already contained in $\mathcal V_6$.

After separating the other independent local structures, let $T_\varepsilon$ be the representative of the two-loop kernel in this sector, including the lower-order subtractions just described. Absorb the dimensional-regularisation scale factors into the coefficients of the four-dimensional external kernel. Its remaining simple pole and regular part can then be written as
\begin{align}
 T_\varepsilon
 &=\cfrac{a_6(\mu)}{\varepsilon}\mathcal V_{6,\varepsilon}+F_\varepsilon,
 &[\mathcal V_{6,\varepsilon}]&\approx\mathcal V_6,
 &[F_\varepsilon]&\approx F.
 \label{eq:gravity_shadow}
\end{align}
Here $a_6(\mu)\ne0$, and $F_\varepsilon$ contains the finite part and the remainder regular at $\varepsilon=0$ in this sector. Its association follows under the bounds on the meromorphic family and its smoothing specified above. Thus $T_\varepsilon$ is not a notation for an arbitrary unprocessed graph or for the complete perturbative series. It isolates the particular obstruction left by this independent two-loop counterterm.

We can now test whether $[T_\varepsilon]$ has an associated distribution. Since $\mathcal V_6$ is non-zero, there is a test function $\varphi$ for which $\langle\mathcal V_6,\varphi\rangle\ne0$. The test function is a smooth weight in the external variables that detects this component of the kernel. Using the two associations in \eqref{eq:gravity_shadow} gives
\begin{align}
 \langle T_\varepsilon,\varphi\rangle
 &=\cfrac{a_6(\mu)}{\varepsilon}
       \bigl(\langle\mathcal V_6,\varphi\rangle+o(1)\bigr)
       +\langle F,\varphi\rangle+o(1).
 \label{eq:gravity_association_test}
\end{align}
The coefficient in parentheses tends to a non-zero number, while the second contribution has a finite limit. The first contribution therefore has no finite limit. One such test function is sufficient to exclude association, because \eqref{eq:colombeau_association} requires convergence for every test function. Nevertheless, the growth is still allowed by moderateness. The kernel is a well-defined generalised function without an associated distribution.

Choosing another representative of the same algebra element cannot repair this failure. Such a change adds a negligible family, whose integral against a fixed test function tends to zero. It cannot cancel the non-zero $1/\varepsilon$ contribution in \eqref{eq:gravity_association_test}. The required subtraction consequently changes the algebra element by adding a counterterm contribution. This is distinct from the freedom to represent one element of $\mathcal G$ by different negligible-equivalent families.

Why can we not supply this contribution by a sufficiently elaborate renormalisation of Newton's constant or of the graviton field? In the interpretation developed around \eqref{eq:colombeau_bare_coupling}, their bare coefficients may themselves be generalised numbers, specified order by order. They need not possess ordinary limits. However, changing a coefficient does not create a new independent momentum and tensor structure. At the perturbative order in question, parameter and field-normalisation counterterms from the restricted Einstein action remain tied to its existing interactions. Allowing more general moderate dependence on $\varepsilon$ in those coefficients does not supply the missing curvature-cubed vertex.

The distinction can be seen both in derivative counting and in physical matrix elements. The Einstein interaction has two derivatives, while $\mathcal O_6$ has six. A momentum-independent adjustment of an Einstein parameter cannot reproduce this additional dependence for general external kinematics. Derivative-dependent local field redefinitions can generate higher-derivative terms, but the terms they remove are redundant under the equivalence theorem's assumptions. The curvature-cubed counterterm has a non-zero on-shell matrix element and represents an independent interaction, rather than a term removable through the vacuum Einstein equations~\cite{Goroff:1985th,Criado:2018sdb}. Even after the lower-order redundant and evanescent terms have been handled, this new physical structure remains. The limitation lies in the restricted operator basis, not in the permissible regulator dependence of its coefficients.

Enlarging the action by $c_6\int\dd^4x\sqrt{|g|}\mathcal O_6$ supplies exactly the missing structure. The new interaction generates the same kernel $\mathcal V_6$ whose coefficient diverges in the loop result. For this subtraction, count $c_6$ at the perturbative order at which the two-loop pole occurs, so its tree insertion contributes at that order. In the external-kernel normalisation of \eqref{eq:gravity_shadow}, choose its regulator-dependent coefficient as
\begin{align}
 c_{6,\varepsilon}
 &=c_6(\mu)-\cfrac{a_6(\mu)}{\varepsilon}.
 \label{eq:gravity_generalised_coupling}
\end{align}
The singular coefficient is fixed by cancellation, while $c_6(\mu)$ is finite. Both $a_6$ and $c_6$ have mass dimension $-2$ in this normalisation. At fixed $\mu$, $c_{6,\varepsilon}$ represents a moderate generalised number even though its non-zero pole prevents an associated ordinary number.

The relevant limit belongs to the sum of the contributions. Using the same representative of the local vertex in the loop pole and its subtraction, we find
\begin{align}
 \begin{split}
 T^{\mathrm{ren}}_\varepsilon
 &=T_\varepsilon+c_{6,\varepsilon}\mathcal V_{6,\varepsilon}\\
 &=\cfrac{a_6(\mu)}{\varepsilon}\mathcal V_{6,\varepsilon}
   +F_\varepsilon
   +\left(c_6(\mu)-\cfrac{a_6(\mu)}{\varepsilon}\right)\mathcal V_{6,\varepsilon}\\
 &=F_\varepsilon+c_6(\mu)\mathcal V_{6,\varepsilon},
 \end{split}
 \label{eq:gravity_association_restored}\\
 [T^{\mathrm{ren}}_\varepsilon]&\approx F+c_6(\mu)\mathcal V_6.
 \notag
\end{align}
The inverse powers cancel before taking an associated distribution. We have not required separate finite limits for the loop pole and the bare interaction coefficient. Their combination has the limit needed for the renormalised kernel. The same mechanism appeared in \eqref{eq:colombeau_delta_square_subtraction}: a singular coefficient multiplying an embedded local distribution cancels the singular part of another generalised function. Here the loop calculation and covariance identify the required local interaction as $\mathcal O_6$.

Restoring association does not determine the finite coefficient $c_6(\mu)$. At fixed subtraction prescription, changing it changes the renormalised kernel by a multiple of $\mathcal V_6$ and changes amplitudes in which that interaction contributes. Its physical value therefore needs a matching or normalisation condition. One may impose $c_6(\mu_0)=0$ at a chosen reference scale and in a chosen prescription, but that is an additional condition, not a consequence of cancelling the pole. The new interaction coefficient is the extra physical input absent from the restricted Einstein model.

A change of subtraction prescription must be distinguished from such a change of theory. If the finite loop contribution is shifted by $b_6\mathcal V_6$, the same renormalised result is recovered by shifting the coefficient in the opposite direction,
\begin{align}
 F&\mapsto F+b_6\mathcal V_6,
 &c_6(\mu)&\mapsto c_6(\mu)-b_6.
 \label{eq:gravity_finite_prescription}
\end{align}
The combination in \eqref{eq:gravity_association_restored} is unchanged. The numerical value assigned to a coupling depends on the prescription, whereas the matched physical prediction does not. This compensation does not eliminate the need to fix the independent interaction experimentally or through a more complete theory.

Association also retains less information than the full algebra element. The remainder in a representative can tend to zero without being negligible, as in Section~\ref{sec:singular_products}. For example, a term proportional to $\varepsilon$ can contribute a finite term when multiplied by a subsequent $1/\varepsilon$ pole. Replacing the kernel by its associated distribution before further products and loop insertions can therefore lose information. The construction must retain the regulator dependence to the order needed by the subsequent calculation, using a consistent embedding and subtraction prescription.

At higher orders the $\mathcal R$-operation of \eqref{eq:colombeau_r_operation} treats nested and overlapping ultraviolet subdivergences. Power counting bounds the momentum degree of each local subtraction, and gauge symmetry constrains its form. The gravitational EFT must supply the independent operators required at the derivative order in question. For the evaluated kernels and compatible embeddings of Section~\ref{sec:singular_products}, \eqref{eq:colombeau_r_association} then gives the associated renormalised kernel order by order. Starting from separately embedded propagators still requires the integration estimates for each graph and its subtractions.

This gives the concrete EFT response to the obstruction. At a fixed finite perturbative and derivative order, only finitely many independent coefficients are needed. After they have been supplied, associated kernels and infrared-safe predictions can be obtained to that accuracy~\cite{Donoghue:1994dn,Burgess:2003jk}. Raising the requested accuracy generally requires further interaction coefficients. Einstein non-renormalisability means that its original finite parameter set does not suffice for this programme at all orders. It does not prevent controlled calculations with a specified finite amount of additional low-energy input.

One could instead retain $[T_\varepsilon]$ without the subtraction in \eqref{eq:gravity_generalised_coupling} and seek physical information by a different extraction prescription, as discussed in Section~\ref{sec:theory_space}. Such a prescription would have to replace the distributional-limit criterion by a specified rule relating these generalised quantities to measurements. It would also have to control the regulator dependence and identify the physical input fixing its remaining freedom. Membership of the algebra makes the expression available for that investigation, but does not itself supply this additional rule. We do not pursue that possibility here.

Before turning to quadratic gravity, we should distinguish the counterterm calculation from the determination of a physical spectrum. The word \emph{pole} enters these questions in two different senses. A pole in $\varepsilon$ describes the behaviour of a regularised kernel as the regulator is removed. A pole in $p^2$ describes its momentum dependence and can identify a propagating state when the residue and the physical state space satisfy the conditions discussed in Section~\ref{sec:states_fields}. Cancelling the former does not automatically introduce the latter. In the Colombeau description, restoring an associated distribution supplies a renormalised kernel, but does not establish that its particle contributions have positive spectral weights.

The counterterm calculation identifies the required local interaction and fixes the divergent part of its coefficient. Its finite part still requires physical input, as in \eqref{eq:gravity_generalised_coupling}. Neither step prescribes treating the interaction as part of an exact free kinetic operator. The curvature-cubed term makes this distinction particularly transparent. Its kernel in \eqref{eq:gravity_vertex_kernel} obeys, with tensor indices suppressed,
\begin{align}
 \mathcal V_6^{(2)}&=0
 \qquad\text{around flat spacetime}.
 \label{eq:gravity_cubic_second_variation}
\end{align}
Thus this necessary counterterm changes interaction vertices without changing the quadratic action about that background. Its vertices can contribute to two-point functions through loops at higher orders, but the counterterm itself adds no free-particle pole. Counting independent subtraction terms consequently does not count additional particles.

Curvature-squared terms do have quadratic contributions. In the gravitational EFT, these can be treated as perturbative insertions, retaining only the contributions required by the chosen derivative and loop orders~\cite{Burgess:2003jk}. To see the distinction before restoring the tensor structure, consider a spin-two quadratic coefficient parameterised by a finite scale $M_2>0$. Suppress its tensor projector and the common propagator factor $\ii$. For $\lvert p^2\rvert\ll M_2^2$, the coefficient and the expansion of its inverse are
\begin{align}
  K_2(p^2)&=p^2\left(1-\cfrac{p^2}{M_2^2}\right),
  \label{eq:gravity_eft_spin_two_kernel}\\
  K_2(p^2)^{-1}&=\cfrac{1}{p^2}+\cfrac{1}{M_2^2} +\Order{p^2/M_2^4}.
  \label{eq:gravity_eft_spin_two_expansion}
\end{align}
Here the $p^4$ correction is a two-point insertion between leading propagators. Its displayed contribution to their momentum coefficient is constant, rather than a new particle pole. The scale $M_2$ parametrises a finite higher-derivative coefficient, whose relation to the quadratic-gravity couplings will be given in \eqref{eq:gravity_pole_masses}. It is not a mass assigned to an isolated divergent counterterm. Counterterm insertions must first be combined with the loop contributions they renormalise.

If instead we invert the same polynomial exactly, with pole prescriptions suppressed, we obtain
\begin{align}
 D_2(p^2)&=\cfrac{1}{p^2(1-p^2/M_2^2)}
          =\cfrac{1}{p^2}-\cfrac{1}{p^2-M_2^2}.
 \label{eq:gravity_spin_two_poles}
\end{align}
The additional pole occurs at $p^2/M_2^2=1$, where the expansion in \eqref{eq:gravity_eft_spin_two_expansion} is no longer controlled. At that momentum the two retained terms in the kinetic coefficient cancel, and omitted terms need not be small. Exact inversion has summed arbitrarily many insertions of one correction without supplying the other terms needed at those orders. A finite derivative expansion alone therefore does not establish this pole as a new state. Further terms can shift or remove it, as the scalar example in \eqref{eq:infinite_derivative_kernel}--\eqref{eq:derivative_expansion_propagator} demonstrates~\cite{Platania:2020knd}.

This limitation concerns the use of an approximation. Rearranging the free and interaction terms of a fixed theory, while retaining all contributions consistently to all orders, does not change its exact predictions. Adopting a finite four-derivative action as the defining classical action is a further physical assumption, because its complete kinetic operator is then used beyond the low-energy expansion. In that model all its tree-level poles and residues must be examined. An unwanted pole cannot be discarded merely because the same local operator can appear as a counterterm in a different perturbative organisation. Quadratic gravity makes this choice explicit: its four-derivative kinetic operator improves ultraviolet power counting, but also produces a massive spin-two ghost in the conventional quantisation~\cite{Stelle:1976gc,Salvio:2018crh}.

The distinction also does not imply that radiative corrections leave particle properties unchanged. They can shift masses and residues and generate multiparticle thresholds. Determining the interacting spectrum requires the momentum dependence of renormalised two-point functions in physical channels, or the corresponding singularities of scattering amplitudes, with gauge constraints taken into account. The local ultraviolet subtraction terms supply only part of this information. In particular, neither their cancellation nor their exact inclusion in a truncated propagator establishes the spectrum of an unknown ultraviolet completion. We can now examine the more specific question of what free spectrum and ultraviolet behaviour follow when the four-derivative action itself defines the model.

A concrete model that makes this question accessible is quadratic gravity. Take the pure gravitational action~\cite{Stelle:1976gc,Buccio:2024hys},
\begin{align}
  S&=\int\dd^4x\sqrt{|g|}\left[-\cfrac{\mpl^2}{2}R -\cfrac{1}{2\lambda}\, C_{\mu\nu\rho\sigma}C^{\mu\nu\rho\sigma} -\cfrac{1}{\xi}R^2\right].
 \label{eq:gravity_quadratic_action}
\end{align}
The cosmological term is tuned for the flat background. In four dimensions $C^2=E_4+2R_{\mu\nu}R^{\mu\nu}-2R^2/3$, where $E_4$ is the Euler density. Thus the two dynamical four-derivative terms give independent coefficients for Ricci-tensor-squared and scalar-curvature-squared terms. With the appropriate gauge fixing and the lower-derivative and topological counterterms included, the theory is perturbatively renormalisable~\cite{Stelle:1976gc}. To see the price paid for this property, we need the full propagator of $h_{\mu\nu}$.

The Barnes--Rivers spin-projection operators~\cite{Barnes:1965ylk,Rivers:1964nfl} separate the tensor components before we invert the kinetic operator. Following the treatment of tensor Lagrangians by van Nieuwenhuizen~\cite{VanNieuwenhuizen:1973fi}, for $p^2\ne0$ define
\begin{align}
  \begin{split}
    \theta_{\mu\nu}&=\eta_{\mu\nu}-\cfrac{p_\mu p_\nu}{p^2}, \\
    P^{(2)}_{\mu\nu,\rho\sigma} &=\tfrac12\left(\theta_{\mu\rho}\theta_{\nu\sigma} +\theta_{\mu\sigma}\theta_{\nu\rho}\right) -\tfrac13\theta_{\mu\nu}\theta_{\rho\sigma}, \\
    P^{(0)}_{\mu\nu,\rho\sigma}&=\tfrac13\theta_{\mu\nu}\theta_{\rho\sigma}.
  \end{split}
  \label{eq:gravity_spin_projectors}
\end{align}
They project a symmetric transverse tensor onto its traceless and trace parts. In particular, $P^{(2)}P^{(0)}=0$ and each projector squares to itself, so these sectors can be inverted independently. Choose the transverse gauge $\partial^\mu h_{\mu\nu}=0$, understood as the limit in which the gauge-fixing weight enforces this condition. The longitudinal gauge terms then drop out of the propagator. For the same canonically normalised perturbation used in \eqref{eq:gravity_metric_series}, the two transverse coefficients of the quadratic kinetic operator and their mass parameters are
\begin{align}
  K_{\perp}(p) &=p^2\left(1-\cfrac{p^2}{M_2^2}\right)P^{(2)} -2p^2\left(1-\cfrac{p^2}{M_0^2}\right)P^{(0)},
  \label{eq:gravity_quadratic_kernel}\\
  M_2^2&=\cfrac{\lambda\mpl^2}{2}, \qquad M_0^2=-\cfrac{\xi\mpl^2}{12}. \label{eq:gravity_pole_masses}
\end{align}
These are tree-level masses about the flat vacuum~\cite{Salvio:2018crh}. They are both positive for $\lambda>0$ and $\xi<0$.

Inverting \eqref{eq:gravity_quadratic_kernel} gives the momentum-space time-ordered propagator with all three poles explicit,
\begin{align}
 \begin{split}
 D_{\mu\nu,\rho\sigma}(p)
 &=\ii\left[
    \cfrac{P^{(2)}}{p^2(1-p^2/M_2^2)}
   -\cfrac{P^{(0)}}{2p^2(1-p^2/M_0^2)}
   \right]_{\mu\nu,\rho\sigma}\\
 &=\ii\left[
    \cfrac{P^{(2)}-\tfrac12P^{(0)}}{p^2}
   -\cfrac{P^{(2)}}{p^2-M_2^2}
   +\cfrac{P^{(0)}}{2(p^2-M_0^2)}
   \right]_{\mu\nu,\rho\sigma}.
 \end{split}
 \label{eq:gravity_three_pole_propagator}
\end{align}
Pole prescriptions are suppressed in these algebraic identities. Other gauges add longitudinal terms that vanish between conserved sources. Although \eqref{eq:gravity_spin_projectors} is defined away from $p^2=0$, its conserved-source contraction has a well-defined massless pole. The factors of $1/p^2$ inside $\theta_{\mu\nu}$ do not represent additional particles. The massless numerator describes the two Einstein helicities after gauge equivalence is taken into account. The other residues identify a massive spin-two multiplet with five polarisations and one massive scalar.

The spin-two coefficient in \eqref{eq:gravity_three_pole_propagator} is precisely \eqref{eq:gravity_spin_two_poles}, now with $M_2$ fixed by \eqref{eq:gravity_pole_masses}. The leading $1/p^2$ terms cancel at large momentum. The same cancellation that yields $1/p^4$ also fixes the relative minus sign of the massive residue. For two separately conserved sources $T_{\mu\nu}$ and $T'_{\mu\nu}$, let $X=T_{\mu\nu}T'^{\mu\nu}$ and $Y=T^\mu{}_\mu T'^\nu{}_\nu$. Their contraction with \eqref{eq:gravity_three_pole_propagator} gives, up to the common coupling and phase,
\begin{align}
 \mathcal A_{\mathrm{exch}}&\propto
 \cfrac{X-Y/2}{p^2}-\cfrac{X-Y/3}{p^2-M_2^2}+\cfrac{Y/6}{p^2-M_0^2}.
 \label{eq:gravity_source_exchange}
\end{align}
Traceless sources isolate \eqref{eq:gravity_spin_two_poles}, whereas the scalar couples to the traces. This also shows why the $P^{(0)}$ term at the massless pole must be read together with $P^{(2)}$ as the Einstein exchange tensor.

The same degrees of freedom can be made explicit through an auxiliary-field formulation and a nonlinear change of variables~\cite{Hindawi:1995an}. Introduce a scalar $\chi$ and a symmetric tensor $\pi_{\mu\nu}$, both of mass dimension two, and write $\pi=g^{\mu\nu}\pi_{\mu\nu}$ and $G_{\mu\nu}=R_{\mu\nu}-g_{\mu\nu}R/2$. Up to the Euler term, an equivalent action is
\begin{align}
 S_{\mathrm{aux}}&=\int\dd^4x\sqrt{|g|}\biggl[
 -\cfrac{\mpl^2}{2}R+\chi R+\cfrac{\xi}{4}\chi^2
 +\pi^{\mu\nu}G_{\mu\nu}
 +\cfrac{\lambda}{4}\left(\pi_{\mu\nu}\pi^{\mu\nu}-\pi^2\right)
 \biggr].
 \label{eq:gravity_auxiliary_action}
\end{align}
Their algebraic equations are
\begin{align}
 \chi&=-\cfrac{2R}{\xi},
 &\pi_{\mu\nu}&=-\cfrac{2}{\lambda}
          \left(R_{\mu\nu}-\tfrac16g_{\mu\nu}R\right).
 \label{eq:gravity_auxiliary_equations}
\end{align}
Substitution recovers the curvature-squared terms. The full action can also be written in variables that separate its three particle sectors~\cite{Hindawi:1995an}. Introduce an Einstein metric $\bar g_{\mu\nu}$, a symmetric tensor $f_{\mu\nu}$, and a scalar $\varphi$, with both $f_{\mu\nu}$ and $\varphi$ of mass dimension one. Define
\begin{align}
  f&=\bar g^{\mu\nu}f_{\mu\nu}, &\Delta&=(\det A)^{-1/2}, &  A_\mu{}^\nu &=\left(1+\cfrac{f}{\mpl}\right)\delta_\mu{}^\nu -\cfrac{2f_\mu{}^\nu}{\mpl}.
  \label{eq:gravity_canonical_tensor_matrix}
\end{align}
The algebraically determined metric and the connection difference are
\begin{align}
 \tilde g_{\mu\nu}&=\Delta A_\mu{}^\rho\bar g_{\rho\nu},
 &\mathcal C^\rho{}_{\mu\nu}
 &=\Gamma^\rho{}_{\mu\nu}(\tilde g)
   -\Gamma^\rho{}_{\mu\nu}(\bar g).
 \label{eq:gravity_canonical_connection}
\end{align}
Here all indices on $f_{\mu\nu}$ are raised with $\bar g^{\mu\nu}$, and $\tilde g_{\mu\nu}$ is not an independent variable. Using the covariant derivative compatible with $\bar g_{\mu\nu}$, the connection difference can be written explicitly as
\begin{align}
 \mathcal C^\rho{}_{\mu\nu}
 &=\cfrac12(\tilde g^{-1})^{\rho\sigma}
   \left(
    \bar\nabla_\mu\tilde g_{\nu\sigma}
    +\bar\nabla_\nu\tilde g_{\mu\sigma}
    -\bar\nabla_\sigma\tilde g_{\mu\nu}
   \right),
 \label{eq:gravity_connection_difference_explicit}
\end{align}
where $(\tilde g^{-1})^{\rho\sigma}$ denotes the inverse of $\tilde g_{\rho\sigma}$. Since $\tilde g_{\mu\nu}$ is determined by $\bar g_{\mu\nu}$ and $f_{\mu\nu}$, this expression has no explicit dependence on $\varphi$. Up to the Euler term and boundary terms, the action becomes
\begin{align}
  \begin{split}
    S=\int\dd^4x\sqrt{|\bar g|}\,\biggl[& -\cfrac{\mpl^2}{2}\bar R  +\cfrac{\mpl^2}{2}\bar g^{\mu\nu}  \left( \mathcal C^\lambda{}_{\mu\rho}\mathcal C^\rho{}_{\nu\lambda} -\mathcal C^\lambda{}_{\mu\nu}\mathcal C^\rho{}_{\rho\lambda}  \right)\\
      & +\cfrac12(A^{-1})_\mu{}^\nu \bar\nabla^\mu\varphi\,\bar\nabla_\nu\varphi  -\Delta V(\varphi) +\cfrac{M_2^2}{2}\Delta  \left(f_{\mu\nu}f^{\mu\nu}-f^2\right)  \biggr],
  \end{split}
  \label{eq:gravity_full_second_order_action}\\
  V(\varphi)&=\cfrac34\mpl^2M_0^2  \left(1-\ee^{-\sqrt{2/3}\,\varphi/\mpl}\right)^2, \qquad M_2^2 =\cfrac{\lambda\mpl^2}{2}, \qquad M_0^2=-\cfrac{\xi\mpl^2}{12}.
  \label{eq:gravity_canonical_scalar_potential}
\end{align}
This expression includes all interactions, with the same masses as in \eqref{eq:gravity_pole_masses}. On the nonsingular branch connected to the flat vacuum, its quadratic expansion with $\bar g_{\mu\nu}=\eta_{\mu\nu}+2\gamma_{\mu\nu}/\mpl$ has diagonal, canonically normalised kinetic terms: $\gamma_{\mu\nu}$ carries the two massless graviton helicities, $f_{\mu\nu}$ carries five massive spin-two polarisations of mass $M_2$, and $\varphi$ carries one spin-zero mode of mass $M_0$. For $\lambda>0$ and $\xi<0$, both masses are real. The massive tensor retains the negative Fierz--Pauli kinetic sign, whereas the graviton and scalar have positive kinetic energy.

This establishes local classical equivalence on the invertible branch, rather than a removal of the extra states~\cite{Hindawi:1995an}. The quantum comparison requires the measure, gauge fixing and external-state identification described around \eqref{eq:gravity_field_redefinition_integral}. A nonsingular redefinition cannot change the relative sign of physical pole residues. In particular, discarding the massive tensor after this change of variables would change the theory.

The massive spin-two excitation is a propagating mode with the wrong kinetic sign, in the same sense as the scalar ghost in Section~\ref{sec:states_fields}. In canonical language a positive-norm oscillator with this sign has negative energy. Assigning it positive excitation energy by reversing the creation and annihilation prescription gives negative-norm states. The residue in \eqref{eq:gravity_spin_two_poles} tests the corresponding failure of positive spectral weight in the physical source channel. A tachyon is diagnosed separately by a pole at spacelike momentum. Neither test follows from the spin eigenvalue in \eqref{eq:gravity_massive_casimirs}. What would justify excluding the ghost from an asymptotic spectrum?

To decide whether such a pole could be a truncation artefact, we need a model with an independently known spectrum. On suitable proportional flat backgrounds of ghost-free bimetric gravity the two linear combinations of metric perturbations carry a healthy massless and a healthy massive spin-two representation. Eliminating one metric gives a single-metric expansion whose first corrections to the Einstein action contain four derivatives~\cite{Hassan:2013pca,Gording:2018not}. The mechanism can already be seen for a source coupled to a linear combination of the two modes. In the transverse spin-two channel write $z=p^2$ and absorb the overlaps into positive constants $a,b$. The exact tree exchange and the expansion of its inverse at $z=0$ are
\begin{align}
 D(z)&=\cfrac{a}{z}+\cfrac{b}{z-M^2},
 &D(z)^{-1}&=\cfrac{z}{a}+\cfrac{b z^2}{a^2 M^2}+\Order{z^3/M^4}.
 \notag
\end{align}
If we invert just the two displayed terms of the expansion, we get $a/z-a/(z+aM^2/b)$. The apparent second mode has the wrong residue and even the wrong mass squared. The exact function has positive residue $b$ at $M^2$. In this example the inverse has a singularity at $z=aM^2/(a+b)$, so the spurious pole lies outside the radius of the expansion that produced it. This linearised comparison explains how the four-derivative truncation can misidentify the massive sector of the bimetric parent. It does not furnish a UV completion of an arbitrary quantum quadratic-gravity model.

String theory gives another reason to examine the physical state space before interpreting an indefinite covariant description. As discussed in Section~\ref{sec:states_fields}, under the hypotheses of the critical flat-space string no-ghost theorem the physical subspace modulo null states has positive norm~\cite{Goddard:1972iy,Brower:1972wj}. The constraints and quotient supply an explicit mechanism, and a massless graviton belongs to the closed-string physical spectrum. This gives a benchmark for what a unitary account of the spin-two pole would have to establish. In quadratic gravity diffeomorphism gauge freedom already removes longitudinal metric components. The extra pole in \eqref{eq:gravity_spin_two_poles} survives contraction with conserved transverse traceless sources, so that gauge freedom alone cannot remove it.

\begin{figure}[tbp]
  \centering
  \includegraphics[width=0.69\linewidth]{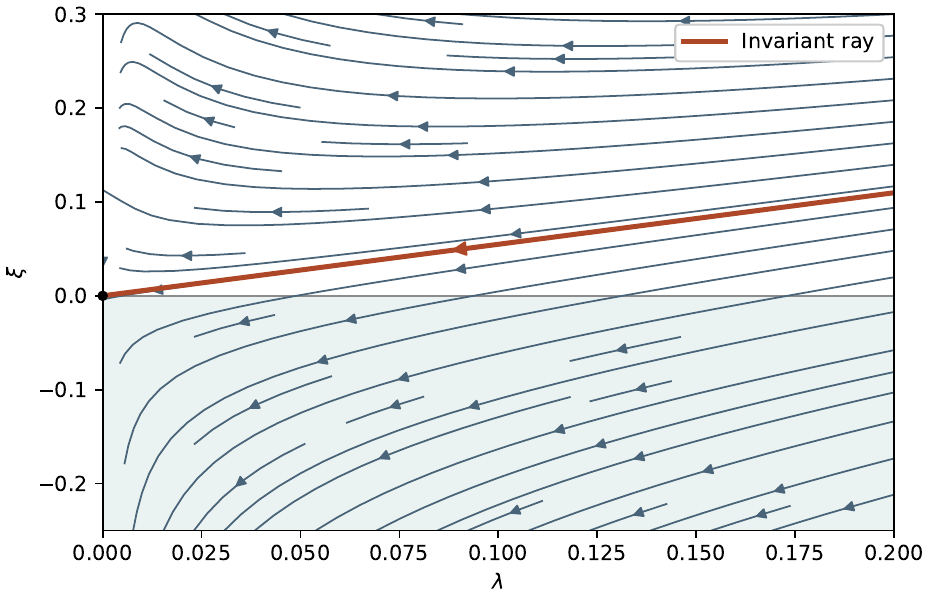}
  \caption{One-loop subtraction-scale flow of pure quadratic gravity in the weak-coupling window shown, using \eqref{eq:gravity_mu_beta}. Arrows point towards increasing $\mu$. The dot is the Gaussian point. The coloured line is the invariant ray with the smaller positive $\xi/\lambda$. Shading identifies the region with positive tree-level masses squared for both massive modes. The Einstein and cosmological couplings are outside this projection.}
  \label{fig:gravity_rg}
\end{figure}

Can the RG flow supply the missing mechanism? For the normalisation in \eqref{eq:gravity_quadratic_action} the conventional pure-gravity one-loop subtraction-scale functions in a mass-independent scheme are~\cite{Avramidi:1985ki,Buccio:2024hys}
\begin{align}
 (4\pi)^2\mu\cfrac{\dd\lambda}{\dd\mu}&=-\cfrac{133}{10}\lambda^2,
 &(4\pi)^2\mu\cfrac{\dd\xi}{\dd\mu}&=-\cfrac{5}{36}(72\lambda^2-36\lambda\xi+\xi^2).
 \label{eq:gravity_mu_beta}
\end{align}
Figure~\ref{fig:gravity_rg} projects this flow onto the two dimensionless couplings. Along a ray $\xi=r\lambda$, the condition $\beta_\xi=r\beta_\lambda$ reduces to $5r^2/36-18.3r+10=0$. On the smaller positive root both couplings decrease towards zero as $\mu$ increases. This trajectory lies on the side with a tree-level scalar tachyon. For $\lambda>0$ and $\xi<0$, by contrast, $\beta_\xi<0$ and increasing $\mu$ initially drives $\xi$ further below zero. Continuing the perturbative arrows into strong coupling would exceed the approximation.

As in Section~\ref{sec:theory_space}, varying the subtraction scale at fixed physics and changing an external momentum probe different dependencies. At fixed mass, a term $\ln(p_{\mathrm E}^2/\mu^2)$ responds to both derivatives, whereas $\ln(M^2/\mu^2)$ survives $\mu$-differentiation and drops out of differentiation with respect to the Euclidean momentum magnitude $p_{\mathrm E}$. Massive propagators and tadpoles provide precisely this possibility. Buccio et al.\ extracted high-momentum logarithms from quadratic-gravity form factors and found a flow differing from \eqref{eq:gravity_mu_beta}~\cite{Buccio:2024hys}. A subsequent calculation found explicit gauge dependence in the momentum running extracted from off-shell curvature-squared operators~\cite{Buccio:2025tci}. To establish a physical energy dependence one must specify a physical amplitude and the kinematics in which it is compared. In particular the weakening of a subtraction-scale coupling gives no calculation of the dressed spin-two pole or its residue. Holdom and Ren propose that strong dynamics could change the particle interpretation of the perturbative propagator~\cite{Holdom:2015kbf}. Establishing such a spectrum requires information beyond the one-loop flow.

So far, we have followed the Lagrangian approach: we selected an action and examined the theory that it defines. Its quadratic terms determined the perturbative spectrum, while its interactions determined the counterterms and renormalisation-group flow. This allowed us to identify concrete difficulties, including the failure of the Hilbert action to close under renormalisation and the additional ghost pole of quadratic gravity. The starting point throughout was a proposed action whose physical consequences had to be established.

We now return to the complementary approach introduced earlier in this section. We begin with the physical particle states and constrain their scattering amplitudes before choosing field variables or an off-shell action. Lorentz symmetry and little-group covariance restrict the allowed momentum dependence. At tree level, locality and factorisation impose further conditions, relating exchange-pole residues to lower-point amplitudes while leaving independent local interactions to be specified. These are constraints that any Lagrangian description of the same scattering processes must reproduce.

We begin at the leading, two-derivative order of the gravitational derivative expansion, with the massless helicities $+2$ and $-2$ as external states and gravitons as the exchanged particles. This specifies the spectrum and interaction order under consideration without assuming a complete ultraviolet theory. The spinor-helicity construction can then determine the allowed three-particle structures and relate them to higher-point scattering.

For three complex on-shell momenta take the angle branch and assign helicities $(-2,-2,+2)$. Each weight is twice the corresponding gluon helicity weight in the exponent of the little-group scaling factor. Consequently the kinematic factor in \eqref{eq:sh_three_gluons} is squared. In the sewing convention of \eqref{eq:sh_tree_factorisation}, the three-particle amplitudes obey $\mathcal M_3^{\mathrm{out}}=\ii\mathcal A_3$. The leading Einstein amplitude and its parity partner are
\begin{align}
 \mathcal A_3(1^{-2},2^{-2},3^{+2})
 &=\cfrac{\kappa}{2}\cfrac{\spaa{1}{2}^{6}}{\spaa{2}{3}^{2}\spaa{3}{1}^{2}},
 &
 \mathcal A_3(1^{+2},2^{+2},3^{-2})
 &=\cfrac{\kappa}{2}\cfrac{\spbb{1}{2}^{6}}{\spbb{2}{3}^{2}\spbb{3}{1}^{2}} .
 \label{eq:gravity_three_point}
\end{align}
The bracket quotient has dimension two. The coupling $\kappa$ has dimension minus one, as required for the dimension-one three-particle amplitude. Little-group weights determine the bracket powers on this branch. Choosing the two-derivative interaction specifies which helicity structures enter at leading order.

There is a further restriction when these gravitons interact with other species. Let a graviton of momentum $q$ become soft in a scattering process with hard momenta $p_i$, and provisionally assign the coupling $\kappa_i$ to species $i$. The pole from emission by an external leg supplies $1/(p_i\cdot q)$. For invariant amplitudes in the convention of \eqref{eq:invariant_amplitude}, the leading soft factor multiplying the hard amplitude is~\cite{Weinberg:1964ew}
\begin{align}
 S(q)&=\sum_i\eta_i\,\cfrac{\kappa_i}{2}
       \cfrac{p_i^\mu p_i^\nu e_{\mu\nu}(q)}{p_i\cdot q},
 \label{eq:gravity_soft}
\end{align}
where $\eta_i$ equals $+1$ for an outgoing and $-1$ for an incoming hard momentum. A polarisation shift $e_{\mu\nu}\mapsto e_{\mu\nu}+q_\mu a_\nu+q_\nu a_\mu$ must decouple. The denominators cancel in the variation, leaving $\sum_i\eta_i\kappa_i p_i^\mu=0$ for generic hard kinematics. Momentum conservation already enforces $\sum_i\eta_i p_i^\mu=0$. For species that exchange arbitrary momentum in connected scattering processes, the two relations are compatible only for a common coupling. The soft theorem fixes the universality of the leading coupling, including graviton self-coupling, and leaves its strength to measurement. For the photon the corresponding soft variation gives charge conservation and admits different charges.

The four-gluon calculation now gives us a useful starting point for constructing four-graviton scattering. We keep the external helicities $1^{-2},2^{-2},3^{+2},4^{+2}$ and the leading two-derivative interaction. Unlike a colour-ordered gluon amplitude, a graviton amplitude has no preferred cyclic ordering. Any pair of external particles can form an exchange channel. With all momenta outgoing, the three channels are described by
\begin{align}
 s&=s_{12}=s_{34},
 &t&=s_{13}=s_{24},
 &u&=s_{14}=s_{23},
 &s+t+u&=0.
 \label{eq:gravity_four_point_channels}
\end{align}
At four points $\mathcal A_4=\mathcal M_4^{\mathrm{out}}$, so we write the Einstein result as an invariant amplitude. At tree level the only exchanged states in this construction are the two massless graviton helicities. The amplitude must therefore have the corresponding simple poles, and their residues must reproduce products of the three-particle amplitudes in \eqref{eq:gravity_three_point}. These requirements supplement the little-group weights of the four external legs.

To use the previous calculation, first remove the gauge coupling from the colour-ordered gluon amplitude and suppress the helicity superscripts in the resulting function $a$:
\begin{align}
 a(1,2,3,4)&=\cfrac{A_4(1^-,2^-,3^+,4^+)}{g_s^2},
 &d_{ijkl}&=\spaa{i}{j}\spaa{j}{k}\spaa{k}{l}\spaa{l}{i}.
 \label{eq:gravity_stripped_gluon_amplitudes}
\end{align}
The second ordering needed below interchanges the two positive-helicity particles. Using \eqref{eq:sh_four_gluon_parke_taylor} and its relabelling gives
\begin{align}
 a(1,2,3,4)&=-\cfrac{\spaa{1}{2}^4}{d_{1234}}
             =\cfrac{\spaa{1}{2}^2\spbb{3}{4}^2}{su},
 \notag\\
 a(1,2,4,3)&=-\cfrac{\spaa{1}{2}^4}{d_{1243}}
             =\cfrac{\spaa{1}{2}^2\spbb{3}{4}^2}{st}.
 \label{eq:gravity_two_gluon_orderings}
\end{align}
The first ordering has the $s$ and $u$ channels, while the second has the $s$ and $t$ channels. The colour factors are absent from these expressions. We use their momentum dependence as ingredients in a relation between amplitudes, without introducing gluons into the gravitational spectrum.

The field-theory limit of the four-point Kawai--Lewellen--Tye relation combines these two ordered amplitudes into the graviton amplitude~\cite{Kawai:1985xq,Broedel:2009nsh}:
\begin{align}
  \mathcal M_4^{\mathrm{Einstein}} =-\left(\cfrac{\kappa}{2}\right)^2s\,a(1,2,3,4)a(1,2,4,3) =-\left(\cfrac{\kappa}{2}\right)^2 \cfrac{s\spaa{1}{2}^8}{d_{1234}d_{1243}} \, .
  \label{eq:gravity_four_point}
\end{align}
Each gluon factor carries the spin-one little-group weights. Their product carries the spin-two weights required for every graviton leg. The factor $s$ is little-group invariant and supplies two powers of mass, which compensate the mass dimension $-2$ of $\kappa^2$. The four-particle amplitude is consequently dimensionless. These checks explain why the expression is compatible with the external states, but we must still examine its poles to see why it describes the required interaction.

Both ordered factors contain an $s$-channel pole. Their product alone would therefore have a double pole, incompatible with the assumed exchange of one massless particle. The explicit factor $s$ removes one power. More precisely, on the non-vanishing factorisation branch $\spbb{1}{2}=\spaa{3}{4}=0$, the earlier gluon calculation gives
\begin{align}
 r&=\lim_{s\to0}s\,a(1,2,3,4)
   =\left.\cfrac{\spaa{1}{2}^2\spbb{3}{4}^2}{u}\right|_{s=0},
 &\lim_{s\to0}s\,a(1,2,4,3)&=-r.
 \label{eq:gravity_gluon_residues}
\end{align}
The relative sign follows directly from $t=-u$ at the pole. Equivalently, interchanging $3$ and $4$ reverses the ordered three-gluon amplitude on one side of the cut. With $P=p_1+p_2$, the gravitational residue is therefore
\begin{align}
  \lim_{s\to0}s\,\mathcal M_4^{\mathrm{Einstein}} =\left(\cfrac{\kappa}{2}\right)^2r^2 =\mathcal A_3(1^{-2},2^{-2},(-P)^{+2})\, \mathcal A_3(P^{-2},3^{+2},4^{+2}).
  \label{eq:gravity_four_point_residue}
\end{align}
Only the displayed intermediate helicity contributes on this branch. The last equality uses the squared gluon kinematic factors in \eqref{eq:gravity_three_point}, with the same crossing phases as in Section~\ref{sec:spinor_helicity}. Thus the momentum factor in the KLT relation supplies both the correct pole order and the required residue.

Substituting the invariant forms of both gluon amplitudes makes all three channels visible at once:
\begin{align}
 \mathcal M_4^{\mathrm{Einstein}}
 &=-\left(\cfrac{\kappa}{2}\right)^2
   \cfrac{\spaa{1}{2}^4\spbb{3}{4}^4}{stu}.
 \label{eq:gravity_four_point_invariants}
\end{align}
Relabelling the factorisation argument checks the $t$ and $u$ residues. There is also a direct way to see how restrictive this result is~\cite{Cheung:2017pzi}. Multiplication by $stu$ removes the allowed exchange poles. After factoring out $\kappa^2$, the remaining local numerator must have mass dimension eight. Each negative-helicity graviton requires at least four angle spinors, and each positive-helicity graviton requires at least four square spinors. These sixteen spinors already use all eight powers of mass. Their only non-zero contractions at this degree give $\spaa{1}{2}^4\spbb{3}{4}^4$. Factorisation then fixes its coefficient as in \eqref{eq:gravity_four_point_residue}.

An independent local four-graviton contact amplitude at the same two-derivative order would instead need a polynomial of mass dimension two after $\kappa^2$ is removed. The same helicity weights require dimension at least eight, so no such independent polynomial exists. In a Lagrangian calculation the Einstein four-graviton vertex still contributes, but its contribution combines with the exchange diagrams to produce \eqref{eq:gravity_four_point_invariants}. The on-shell construction fixes their sum. This is the practical benefit of starting from particle states: we obtain the physical interaction without calculating each gauge-dependent vertex separately.

The four-particle result is the first example of a much broader construction. For Einstein gravity about four-dimensional Minkowski spacetime, every tree-level graviton amplitude at generic on-shell kinematics can be reconstructed for any number of external particles and any helicity assignment~\cite{Benincasa:2007qj}. The statement concerns the two-derivative Einstein interaction with its specified spectrum. It does not require choosing a separate higher-point coupling whenever another external graviton is added.

The simplest infinite family consists of amplitudes with two negative helicities and all other helicities positive:
\begin{align}
 \mathcal M_n^{\mathrm{MHV}}
 &=\mathcal M_n(1^{-2},2^{-2},3^{+2},\ldots,n^{+2}),
 &n&\geq4.
 \label{eq:gravity_mhv_family}
\end{align}
These are called maximally helicity-violating (MHV) amplitudes. Hodges gives a compact determinant formula for the entire family~\cite{Hodges:2012ym}. Its ingredients are angle and square brackets, arranged into an $n\times n$ matrix with off-diagonal entries $\spbb{i}{j}/\spaa{i}{j}$. A reduced determinant removes three rows and three columns and includes the corresponding bracket normalisation. One formula therefore replaces the growing collection of Einstein vertices and exchange diagrams for all amplitudes in \eqref{eq:gravity_mhv_family}. Parity gives the family with two positive helicities instead.

MHV does not exhaust graviton scattering. At generic kinematics, Einstein tree amplitudes with all helicities equal or with only one helicity different vanish for $n\geq4$.\footnote{This statement concerns the ordinary rational amplitudes at generic momenta. Guevara et al.\ find nonzero single-minus tree amplitudes supported on special half-collinear configurations in split signature or complexified kinematics~\cite{Guevara:2026qwa}. These distributional contributions require separate treatment and do not give a nonzero single-minus rational amplitude at generic Lorentzian scattering kinematics.} Thus at five points every generically nonzero helicity assignment belongs to the MHV family or its parity conjugate. At six points there is already a new sector, represented by $\mathcal M_6(1^{-2},2^{-2},3^{-2},4^{+2},5^{+2},6^{+2})$, called next-to-MHV (NMHV). More generally, a sector with $k+2$ negative helicities is denoted $\mathrm{N}^k\mathrm{MHV}$. The general construction includes all these sectors, although their explicit expressions need not be as compact as the MHV determinant.

Britto, Cachazo, Feng and Witten (BCFW) gave a direct derivation of tree-level recursion in Yang--Mills theory~\cite{Britto:2005fq}. The same argument applies to gravity once the behaviour at large complex momentum has been established. One deforms two external spinors by a complex parameter $z$, preserving momentum conservation and the mass-shell conditions. A tree amplitude becomes a rational function of $z$. Its finite poles occur when an internal momentum becomes null, and their residues are products of lower-point on-shell amplitudes summed over the intermediate helicities. The remaining question is whether a contribution survives at $z=\infty$. For Einstein gravity, Benincasa, Boucher-Veronneau and Cachazo proved that a suitable deformation makes this boundary contribution vanish~\cite{Benincasa:2007qj}. Cauchy's theorem then reconstructs the amplitude from the factorisation residues, and repeated recursion reduces it to the three-particle data in \eqref{eq:gravity_three_point}. The large-$z$ behaviour is an essential dynamical ingredient. Little-group covariance alone would not establish it, and an arbitrary higher-derivative interaction need not preserve it.

Cachazo and Skinner proposed a single formula in terms of rational curves in twistor space for the complete tree-level $S$-matrix of $\mathcal N=8$ supergravity~\cite{Cachazo:2012kg}. Cachazo, Mason and Skinner subsequently proved the formula by recursion and gave its Grassmannian representation~\cite{Cachazo:2012pz}. Selecting the components with only external gravitons reproduces the Einstein tree amplitudes. The extra fields of that supergravity multiplet can consistently be set to zero in the classical pure-gravity sector, so they do not add tree exchange channels to these amplitudes. This identification must not be extended to loops, where additional species can circulate internally even when every external particle is a graviton.

The usefulness of helicity variables is nevertheless not confined to tree level. Table~\ref{tab:gravity_loop_amplitudes} gives representative loop results for Einstein graviton scattering. It distinguishes formulas valid for arbitrary multiplicity in selected helicity sectors from calculations covering every helicity assignment at a fixed multiplicity. In particular, the all-plus and single-minus sectors, which vanish at generic tree kinematics, acquire nonzero one-loop amplitudes.
\begin{table}[tbp]
 \centering
 \renewcommand{\arraystretch}{1.15}
 \begin{tabular}{@{}p{0.29\linewidth}p{0.66\linewidth}@{}}
  \hline
  Amplitudes & Available results \\
  \hline
  \raggedright One-loop four-graviton & Analytic expressions for all independent helicity assignments, also supplied with the two-loop calculation~\cite{Abreu:2020lyk}. \\
  \raggedright One-loop $n$-graviton, all plus & An arbitrary-multiplicity formula inferred from explicit lower-point results and soft and collinear limits. The construction also accounts for minimally coupled massless matter~\cite{Bern:1998sv}. \\
  \raggedright One-loop $n$-graviton, single minus & An arbitrary-multiplicity expression obtained using augmented recursion~\cite{Alston:2015gea}. \\
  \raggedright Two-loop four-graviton & Analytic amplitudes for all independent helicity assignments, including ultraviolet counterterms and infrared-subtracted finite remainders~\cite{Abreu:2020lyk}. \\
  \hline
 \end{tabular}
 \caption{Representative loop amplitudes with massless external gravitons. ``All plus'' means that every external helicity is $+2$, and ``single minus'' means that exactly one is $-2$, with all momenta outgoing. Unless additional matter is specified, the internal physical states are those of pure Einstein gravity. These examples do not assert a general formula for arbitrary multiplicity and helicity at every loop order.}
 \label{tab:gravity_loop_amplitudes}
\end{table}

At loop level the spinor factors still carry the external helicity weights, but their coefficients can contain logarithms and other functions of momentum invariants. Integration and regularisation remain necessary. The two-loop four-graviton result is particularly instructive because it gives the finite momentum dependence as well as the subtraction terms~\cite{Abreu:2020lyk}. It is therefore more information than the ultraviolet pole alone, while still requiring the curvature counterterms discussed earlier in this section. Infrared subtraction separates the finite remainder from universal soft singularities. It does not by itself turn a fixed-multiplicity amplitude into an infrared-safe observable.

These results sharpen the role of the on-shell description. The leading gravitational interaction has a complete tree-level construction, and selected quantum corrections are explicitly calculable in the same external-state variables. Neither statement supplies an ultraviolet completion. The tree formulas are functions of the full external kinematics, but their use as controlled approximations to physical scattering still depends on the loop and derivative expansions. To see where independent interaction data enter, we must now relax the two-derivative restriction.

Return to the curvature-cubed interaction \eqref{eq:gravity_cubic_curvature}. Each curvature begins with a term linear in $h_{\mu\nu}$ containing two derivatives and one factor of $\kappa$. Its cubic product therefore supplies a three-graviton interaction with six derivatives and coefficient proportional to $c_6\kappa^3$. On the Ricci-flat external states, the relevant curvature tensors reduce to their Weyl parts.

The corresponding helicity structure can be obtained without expanding all the tensor contractions. For three positive-helicity gravitons on the square-bracket branch, write a local monomial $\spbb{1}{2}^{n_{12}}\spbb{2}{3}^{n_{23}}\spbb{3}{1}^{n_{31}}$. Each leg must have little-group weight $t_i^{-4}$, which requires
\begin{align}
 n_{12}+n_{31}&=4,
 &n_{12}+n_{23}&=4,
 &n_{23}+n_{31}&=4.
\end{align}
The solution is $n_{12}=n_{23}=n_{31}=2$. Thus the curvature-cubed interaction has the local amplitude~\cite{Cheung:2017pzi}
\begin{align}
 \Delta\mathcal A_3(1^{+2},2^{+2},3^{+2})
 &\propto c_6\kappa^3\,\spbb{1}{2}^2\spbb{2}{3}^2\spbb{3}{1}^2,
 \label{eq:gravity_cubic_helicity}
\end{align}
and parity supplies the angle-bracket expression for three negative helicities. The six brackets have mass dimension six. Together with the mass dimensions $-2$ of $c_6$ and $-3$ of $\kappa^3$, they give the required dimension-one three-particle amplitude. The overall numerical factor depends on the normalisation of the curvature invariant. Little-group covariance fixes the displayed kinematic structure, but does not determine the finite renormalised coefficient $c_6(\mu)$ introduced in \eqref{eq:gravity_generalised_coupling}.

These all-equal-helicity structures are absent from the two-derivative Einstein interaction. Although nontrivial three-particle massless kinematics requires complex momenta, the resulting vertices enter factorisation channels of higher-point amplitudes and thereby affect physical scattering. This connects the on-shell construction directly to the renormalisation discussion: the new subtraction coefficient multiplies an independent physical interaction. At the same time, three curvatures start at third order in the perturbation about flat space, so this counterterm adds no quadratic kinetic term and no free-particle pole. Its higher-order loop effects on two-point functions are a separate question. The distinction between additional interaction data and additional particles is therefore visible in the amplitudes themselves.

We can now ask what extra information a microscopic candidate supplies. The EFT calculation leaves coefficients such as $c_6$ to measurements or matching. A more complete theory can relate its low-energy coefficients and predict the spectrum responsible for their values. String theory provides a concrete comparison using the same four external gravitons, with both the low-energy expansion and the unexpanded amplitude available.

Consider type-II closed superstring theory about flat ten-dimensional spacetime. At genus zero, the worldsheet is a sphere, and the four-graviton amplitude equals its two-derivative supergravity limit multiplied by a scalar function of $s,t,u$~\cite{Kawai:1985xq,Broedel:2009nsh,Green:2013bza}. To compare with the spinor-helicity formula, take the momenta and transverse traceless polarisations in a common four-dimensional subspace. For the chosen helicities, the supergravity amplitude then has the kinematic factor of \eqref{eq:gravity_four_point_invariants}, with the appropriate gravitational normalisation. This compares momentum and polarisation dependence without identifying the ten-dimensional Newton constant with a four-dimensional one. Using $\alpha'$ from Section~\ref{sec:states_fields}, the scalar factor is
\begin{align}
 \cfrac{\mathcal M_4^{\mathrm{string}}}{\mathcal M_4^{\mathrm{sugra}}}
 &=\prod_{v=s,t,u}\cfrac{\Gamma(1-\alpha' v/4)}{\Gamma(1+\alpha' v/4)}
 \equiv F(s,t,u).
 \label{eq:gravity_string_factor}
\end{align}
The denominator is the tree-level supergravity amplitude for the same external states and normalisation. In particular, it already contains the massless exchange poles. Since $F$ is little-group invariant, multiplying by it preserves all external helicity weights. Its detailed momentum dependence is additional dynamical information supplied by string theory.

To extract low-energy predictions, expand at $|\alpha's|,|\alpha't|,|\alpha'u|\ll1$. It is useful first to expand $\ln F$, because the product of gamma functions becomes a sum. The terms linear in the invariants are proportional to $s+t+u$ and cancel. The remaining convergent series near the origin is
\begin{align}
 \ln F
 &=2\sum_{n=1}^{\infty}\cfrac{\zeta(2n+1)}{2n+1}
   \left(\cfrac{\alpha'}{4}\right)^{2n+1}
   \left(s^{2n+1}+t^{2n+1}+u^{2n+1}\right).
 \label{eq:gravity_string_log_expansion}
\end{align}
Here $\zeta$ is the Riemann zeta function. Using $s^3+t^3+u^3=3stu$ and exponentiating gives, at fixed external invariants,
\begin{align}
 F(s,t,u)
 &=1+2\zeta(3)\left(\cfrac{\alpha'}{4}\right)^3stu
   +\Order{\alpha'^5}.
 \label{eq:gravity_string_low_energy}
\end{align}
The leading term recovers the massless supergravity amplitude. The first correction multiplies it by $stu$, cancelling its three exchange denominators. Its four-dimensional helicity dependence is therefore the local polynomial $\spaa{1}{2}^4\spbb{3}{4}^4$. This polynomial contains eight powers of momentum, as expected from a product of four linearised curvatures. It is the four-graviton matrix element of the type-II $\alpha'^3 R^4$ interaction, with the specific curvature contractions and supersymmetric completion fixed by the string calculation~\cite{Broedel:2009nsh}.

At this genus its coefficient relative to the leading gravitational interaction is predicted once $\alpha'$ is specified. Higher terms in \eqref{eq:gravity_string_log_expansion} similarly determine further derivative corrections. This is a concrete example of matching an EFT to a microscopic theory. It is not a cancellation of the pure-Einstein two-loop curvature-cubed divergence: the type-II spectrum and supersymmetry differ from those of the four-dimensional theory considered in \eqref{eq:gravity_cubic_curvature}. We are comparing the kind of information supplied by the two descriptions, while keeping their particle content distinct.

The unexpanded expression contains information that no finite low-energy Taylor polynomial can reproduce. For generic $t$, the numerator gamma function has massive poles at
\begin{align}
 s&=\cfrac{4n}{\alpha'},
 &n&=1,2,\ldots,
 \label{eq:gravity_string_massive_poles}
\end{align}
and the other two channels have the corresponding poles. The first lies at mass squared $4/\alpha'$. These are additional poles of the full scattering amplitude, beyond the massless poles already present in $\mathcal M_4^{\mathrm{sugra}}$. As explained around \eqref{eq:string_amplitude_pole}, their residues factorise into lower-point amplitudes summed over the allowed physical string states at that mass level. The spectrum and its couplings therefore determine the residues as well as the locations.

This gives a precise distinction between a genuine massive state and an artefact of a derivative truncation. A finite number of terms in \eqref{eq:gravity_string_low_energy} supplies local interactions among the light states, valid below the first massive threshold. The massive poles reappear when the full function and its physical factorisation channels are retained. Conversely, a pole obtained by exactly inverting a truncated derivative expansion need not occur in the original amplitude, as the bimetric example showed. The sign of a single helicity-dependent residue is not by itself a norm test. Positivity concerns the physical intermediate-state space entering factorisation, which is constrained by the string no-ghost theorem discussed in Section~\ref{sec:states_fields}.

These examples allow us to state the remaining problem more precisely. Quantum field theory already provides a controlled low-energy quantum description of gravity: physical graviton states, the complete Einstein tree amplitudes, and loop corrections organised by EFT power counting~\cite{Donoghue:1994dn,Burgess:2003jk,Benincasa:2007qj}. Its domain of validity is limited by the derivative and loop expansions, rather than by an immediate inconsistency of helicity-two particles. We must distinguish constructing a consistent quantum-gravitational model from establishing which ultraviolet dynamics describes gravity in our Universe. String theory supplies concrete mechanisms addressing the first question in specified settings. Understanding their scope also makes the second question more precise.

The first difficulty is the amount of independent physical information required beyond the low-energy regime. A generic gravitational EFT admits infinitely many interaction coefficients. Power counting makes only finitely many relevant to a fixed low-energy accuracy, but this hierarchy cannot be assumed to persist when successive derivative orders compete. In the language of Section~\ref{sec:singular_products}, defining regularised Colombeau elements and constructing associated renormalised distributions does not determine the finite coefficients of these interactions. Predictive ultraviolet dynamics must supply additional relations, for example through matching to a microscopic theory or through a physically admissible UV fixed point with a finite-dimensional UV critical surface, as discussed in Section~\ref{sec:theory_space}. The string amplitude provides an explicit matching example: the coefficients generated by \eqref{eq:gravity_string_log_expansion} belong to one function and cannot be varied independently. In a compactified model their values also depend on its background and moduli, the scalar fields describing continuous deformations of the compactification. String theory consequently relates EFT data within a specified construction, while leaving the choice and physical determination of that construction to be addressed.

Predictive relations must also be compatible with a physical state space. Quadratic gravity illustrates why renormalisability alone does not settle this requirement: conventional quantisation of its massive spin-two mode encounters the negative kinetic sign discussed after \eqref{eq:gravity_spin_two_poles}. Neither subtraction-scale running nor the exact inversion of a truncated EFT kinetic operator determines whether such a pole belongs to the spectrum of an ultraviolet completion. String theory supplies an explicit alternative. Under the hypotheses of the no-ghost theorem, the constraints and quotient by null states give a physical state space with positive norm, or equivalently a BRST cohomology in the covariant formulation discussed in Section~\ref{sec:states_fields}. The consistency results extend beyond the free spectrum. Sen proves perturbative unitarity for heterotic and type-II string field theories, including compactifications, by showing that unphysical contributions cancel from cut diagrams and that only physical states remain in the intermediate-state sum~\cite{Sen:2016uzq}. The argument incorporates mass and wave-function renormalisation and appropriate perturbative shifts of the vacuum. Infrared-safe observables still require separate treatment in four dimensions. Positive norm and perturbative unitarity must also be distinguished from stability of the chosen vacuum, which can fail for independent reasons such as a tachyonic mode.

Control of the spectrum is distinct from control of ultraviolet loop integration. Superstring perturbation theory changes the full amplitude, including its intermediate states and interaction structure, rather than merely changing the regulator of Einstein gravity~\cite{Sen:2015cxs}. At one loop, modular identifications remove the independent short-proper-time integration region familiar from point-particle diagrams. The boundaries of worldsheet moduli space instead describe degenerations with long-distance string propagation. These regions can produce infrared singularities, and tadpoles or mass shifts can require a corrected vacuum or corrected asymptotic particle data. Such effects must be separated from ultraviolet divergences. An explicit higher-order result is the type-II genus-two four-graviton amplitude, whose low-energy expansion has no genus-two correction to the $R^4$ coefficient~\cite{DHoker:2005vch}. This is a statement about one interaction at a specified loop order, not the vanishing of the complete genus-two amplitude. Ultraviolet finiteness of perturbative coefficients, where established under the appropriate background and infrared assumptions, does not by itself imply convergence of the sum over all genera or determine contributions beyond that expansion.

The amplitude results make this limitation particularly transparent. Einstein tree constructibility determines the complete leading tree scattering structure once its spectrum and two-derivative interaction are specified. It does not determine every higher-derivative coefficient or a new high-energy spectrum. The unexpanded string amplitude supplies more information: \eqref{eq:gravity_string_factor} retains all its $\alpha'$-dependence at genus zero, including both the derivative coefficients and the massive poles in \eqref{eq:gravity_string_massive_poles}. The $\alpha'$ expansion resolves momenta relative to the string scale, while the string-coupling expansion sums worldsheets with increasing numbers of handles. A function exact in the former dependence at a fixed genus is therefore still only one term in the latter expansion. Near a massive pole, loop corrections can shift its position and give an unstable excitation a width~\cite{Sen:2016gqt}. Neither the availability of a closed tree formula nor the absence of ultraviolet divergences guarantees that a finite number of perturbative orders controls a regime where quantum corrections become large.

String theory also offers descriptions that go beyond a genus expansion. In the familiar AdS/CFT example, four-dimensional $\mathcal N=4$ supersymmetric Yang--Mills theory is proposed to be dual to type-IIB string theory with asymptotic geometry $\mathrm{AdS}_5\times S^5$~\cite{Maldacena:1997re}. Assuming the duality, the boundary quantum theory supplies a nonperturbative definition of the bulk theory, and its correlation functions encode bulk gravitational observables. The definition is not restricted to a finite number of string loops, even when extracting particular bulk predictions remains difficult. This provides a setting in which ultraviolet gravitational dynamics is specified through another quantum description. Its boundary conditions and observables are part of the construction, however. It does not automatically define scattering in every other asymptotic geometry or provide a description of realistic cosmological evolution. The construction of this bulk quantum theory and its extension to other backgrounds are consequently distinct problems.

The remaining identification with observed gravity requires further physical input. A string construction must specify and control its background and compactification, determine the resulting light spectrum and couplings, and address moduli stabilisation and the relevant pattern of supersymmetry breaking~\cite{Douglas:2006es}. The effective description must reproduce the measured gravitational and matter interactions, with approximations whose errors can be assessed. Different backgrounds can give different spectra and interaction coefficients, so predictions within one specified vacuum and the selection of a vacuum appropriate to our Universe are separate questions. An individual construction can therefore make definite predictions. The open question is which ultraviolet dynamics describes gravity in our Universe and what observation could distinguish it from other constructions with the same low-energy limit.

\section{Discussion}
\label{sec:discussion}

Which choices in constructing a QFT can change the outcome of an experiment? The two scalar examples in Section~\ref{sec:states_fields} let us answer this question while holding the particle mass and spin fixed. Varying the parameter in a local, perturbatively invertible field redefinition changes individual vertices. With all induced terms included, their contributions cancel in the on-shell amplitude, as in \eqref{eq:field_redefinition_cancellation}. Varying the quartic coupling at the same mass changes the amplitude already at tree level. One-particle kinematics can thus be specified independently of the field coordinates, while the strength of an interaction requires further physical input. Where scattering states exist, amplitudes allow us to compare the predictions of different field descriptions directly.

A related distinction appears in renormalisation. In the scalar bubble calculation, a finite change in the subtraction is compensated by a change in the quartic coupling, as in \eqref{eq:quartic_finite_prescription_change}. Both descriptions then give the same four-point function to the calculated order. In the Colombeau construction the regularised products are well defined before this comparison is made. On the class of kernels and embeddings studied in Section~\ref{sec:singular_products}, the usual local subtractions yield associated distributions order by order. Several finite choices can yield such a distribution. A physical normalisation or matching condition selects the prediction. In gravity a change of subtraction accompanied by the shift in \eqref{eq:gravity_finite_prescription} likewise preserves the amplitudes. At a fixed prescription, varying the finite coefficient $c_6(\mu)$ changes the three-graviton helicity amplitude \eqref{eq:gravity_cubic_helicity} and hence the pole residues to which it contributes in higher-point graviton scattering. Does this interaction also introduce a particle? About flat spacetime the curvature-cubed term begins at third order in $h_{\mu\nu}$. Its quadratic kernel therefore vanishes, as in \eqref{eq:gravity_cubic_second_variation}, leaving the free graviton propagator and its poles intact.

How many such coefficients must be measured? In a perturbatively renormalisable family the same independent parameters suffice as the loop order increases. A generic effective action admits infinitely many interactions, yet controlled power counting selects finitely many at any specified low-energy accuracy. Spinor-helicity variables help identify what a new coefficient can affect. For example, the leading four-gluon amplitude in \eqref{eq:sh_four_gluon_parke_taylor} is fixed by its helicities, derivative order and factorisation into known three-gluon interactions. At dimension eight a local four-gluon interaction can change that same helicity amplitude while leaving its pole residues intact. The external-state analysis identifies the allowed scattering structure, and EFT power counting tells us at what accuracy its coefficient enters.

For gravity, once the leading coupling is specified, the two graviton helicities determine the allowed cubic structures at two-derivative order. Factorisation on those helicities and the fall-off under a suitable complex momentum shift then reconstruct every higher-point Einstein tree amplitude. The gravitational EFT also organises low-energy loop corrections. Extending these predictions into a regime where the derivative expansion loses its hierarchy requires a physical high-energy spectrum and relations among its interactions. A physically admissible ultraviolet fixed point can relate couplings by restricting the flow to a finite-dimensional critical surface. Matching to a microscopic amplitude provides another way to obtain such relations. In the string four-graviton example, the massive poles and a sequence of low-energy coefficients follow from the same function. A discriminating prediction for gravity would relate such a coefficient or a new physical pole to quantities already fixed by measurement.

\section*{Acknowledgements}
The work was supported by the Foundation for the Advancement of Theoretical Physics and Mathematics ``BASIS''.

The author used OpenAI Codex (GPT-6 for the final revision) to assist with drafting and revising passages, locating references, checking derivations and writing plotting code. The prompts specified the physical arguments, examples and notation, requested checks of signs and normalisations, and identified the equations and flow directions to plot. The author reviewed and edited the output and takes responsibility for the content of this review.

\bibliographystyle{unsrturl}
\bibliography{LoAQFT}

\end{document}